\documentclass[10pt,prd,aps,preprintnumbers,showpacs,twocolumn,nofootinbib,floatfix,
superscriptaddress,notitlepage]{revtex4-1}
\usepackage[T1]{fontenc}
\usepackage{amsmath}
\usepackage{graphicx,booktabs,array,longtable}
\usepackage{xcolor,tikz}
\usepackage[hidelinks]{hyperref}

\allowdisplaybreaks[4]
\definecolor{gradA}{RGB}{210,52,42}
\definecolor{gradB}{RGB}{68,138,62}
\definecolor{gradC}{RGB}{40,92,168}
\newlength{\flavorwordwidth}
\newsavebox{\flavorwordbox}
\newcommand{\drawflavorword}{%
\begingroup\fontfamily{ptm}\fontsize{84}{84}\selectfont
\settowidth{\flavorwordwidth}{flavorSU(3)}%
\begin{tikzpicture}[x=\flavorwordwidth,y=1cm,baseline=(flavorword-0.base)]
\foreach \i in {0,...,39}{%
\pgfmathsetmacro{\ta}{\i/80-0.5}%
\pgfmathsetmacro{\tb}{(\i+1)/80-0.5}%
\pgfmathtruncatemacro{\p}{100-200*(\i+0.5)/80}%
\begin{scope}\clip (\ta,-2) rectangle (\tb,2);
\node[inner sep=0pt,text=gradA!\p!gradB] (flavorword-\i) at (0,0) {flavorSU(3)};
\end{scope}}
\foreach \i in {40,...,79}{%
\pgfmathsetmacro{\ta}{\i/80-0.5}%
\pgfmathsetmacro{\tb}{(\i+1)/80-0.5}%
\pgfmathtruncatemacro{\p}{200-200*(\i+0.5)/80}%
\begin{scope}\clip (\ta,-2) rectangle (\tb,2);
\node[inner sep=0pt,text=gradB!\p!gradC] at (0,0) {flavorSU(3)};
\end{scope}}
\end{tikzpicture}\endgroup}
\AtBeginDocument{\sbox{\flavorwordbox}{\drawflavorword}}
\DeclareRobustCommand{\flavorSU}{\texorpdfstring{\resizebox{4.8em}{!}{\usebox{\flavorwordbox}}}{flavorSU(3)}}
\hypersetup{pdftitle={flavorSU(3): AI agent for flavor SU(3) analysis}}

\makeatletter
\g@addto@macro\frontmatter@title@below{%
  \vspace{0.6em}%
  \noindent\hbox to\hsize{\hfil\includegraphics[width=0.2\textwidth]{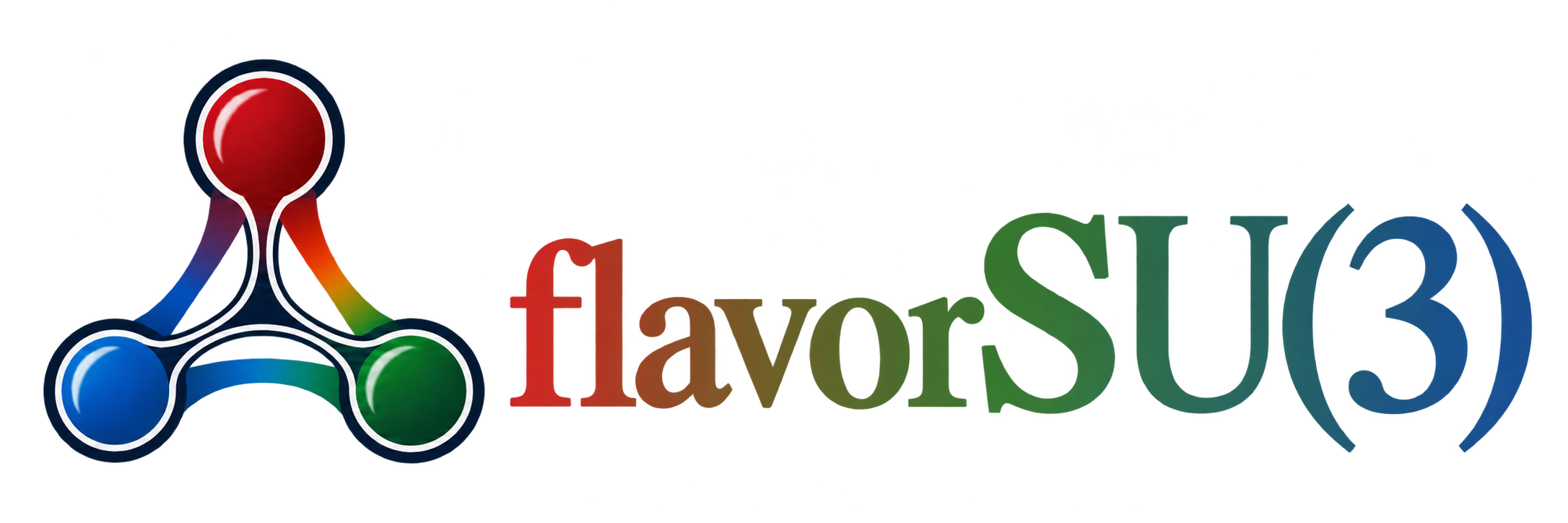}\hfil}%
  \par\vspace{0.5em}%
}
\makeatother

\begin{document}
\raggedbottom
\title{\flavorSU: AI agent for flavor SU(3) analysis of heavy hadron weak decays}

\author{Mu-Hua Zhang}
\email{muhuazhang@sjtu.edu.cn}
\affiliation{State Key Laboratory of Dark Matter Physics, Key Laboratory for Particle Astrophysics and Cosmology (MOE), Shanghai Key Laboratory for Particle Physics and Cosmology, Tsung-Dao Lee Institute and School of Physics and Astronomy, Shanghai Jiao Tong University, Shanghai 200240, China}

\author{Wei Wang}
\email[Corresponding author: ]{wei.wang@sjtu.edu.cn}
\affiliation{State Key Laboratory of Dark Matter Physics, Key Laboratory for Particle Astrophysics and Cosmology (MOE), Shanghai Key Laboratory for Particle Physics and Cosmology, Tsung-Dao Lee Institute and School of Physics and Astronomy, Shanghai Jiao Tong University, Shanghai 200240, China}
\affiliation{Southern Center for Nuclear-Science Theory (SCNT), Institute of Modern Physics, Chinese Academy of Sciences, Huizhou 516000, Guangdong Province, China}

\author{Ji Xu}
\email[Corresponding author: ]{xuji@lzu.edu.cn}
\affiliation{Frontiers Science Center for RareIsotopes, and School of Nuclear Science and Technology, Lanzhou University, Lanzhou 730000, China}

\begin{abstract}
Flavor SU(3) symmetry relates different  heavy hadron weak decays through a finite set of irreducible amplitudes, providing a useful description of nonperturbative strong-interaction contributions. Implementing this analysis becomes increasingly laborious for multibody final states, where many tensor contractions, redundant structures, and normalization conventions must be checked. We present \flavorSU, a dedicated agent that translates a natural-language request of heavy hadron decay into a reviewed physical plan, deterministic tensor calculations, and a structured report. We validate the workflow by reproducing established meson and doubly heavy baryon results. Utilizing this agent, we then study the charmless three-body decays $T_{b\overline3}\to B_8 P_8 P_8$, where the final states contain a light baryon octet and two pseudoscalar octet mesons. We obtain five, six, and nine independent structures associated with $H_3$, $H_{\overline6}$, and $H_{15}$, respectively, and give the amplitudes for all 144 channels as well as 7 relations of decay widths. The resulting decay width relations connect experimentally studied modes to specific partner channels and provide useful targets for future measurements. We also examine the capability of this agent to compute nonleptonic four-body decays. Results show that  this agent reduces repetitive implementation and checking work while leaving the choice of physical questions and the interpretation of results to physicists.
\end{abstract}
\maketitle

\section{Introduction}
\label{sec:introduction}

Nonleptonic weak decays of heavy hadrons provide an important probe of weak interactions and nonperturbative quantum chromodynamics (QCD). Short-distance weak interactions can be described by effective operators, but the associated hadronic matrix elements are generally difficult to calculate. Flavor SU(3) symmetry provides a complementary approach \cite{Savage:1989ub,Zeppenfeld:1986na,Savage:1989qr,Gronau:1995hm,Neubert:1998jq}. It organizes the light quarks $u,d,s$ into symmetry multiplets and expresses the amplitudes of a specified class of decays through a smaller set of reduced hadronic quantities. Relations among different channels then follow without requiring specific knowledge of all these quantities.

This approach has been widely applied to heavy meson and heavy baryon decays. Examples include the two-body decays of $D$ and $B$ mesons, singly heavy baryon decays, and the weak decays of doubly and triply heavy baryons  (for an incomplete list please see Refs.~\cite{Chiang:2003pm,BurgosMarcos:2025xja,Fang:2026fhl,He:2018php,He:2018joe,Berthiaume:2023kmp,Grossman:2012ry,Hiller:2012xm,Muller:2015lua,Wang:2017azm,Shi:2017dto,Wang:2018utj,Li:2021rfj,Jung:2012mp,Cheng:2010ry,Huang:2021jxt,Geng:2025wfi,Cheng:2024lsn,Lu:2016ogy,Wang:2020gmn,Sun:2024mmk}). Applications also extend to productions and decays of tetraquarks and pentaquarks \cite{Xing:2018bqt,Huang:2022zsy,Xing:2019hjg,Xing:2021yid}. Within each specified class, the corresponding reduced amplitudes relate its different channels. These relations can support data fits, constrain unknown hadronic contributions, and guide searches for associated modes. For example, SU(3) irreducible amplitudes have been fitted to branching fractions and charge-parity (CP) asymmetries in $B\to PP$ decays, where $P$ denotes a light pseudoscalar meson \cite{Huber:2021cgk}.

The underlying symmetry method is well established, but its implementation remains demanding. One first assigns the hadrons and weak operators to multiplets, constructs all invariant contractions, and expands the resulting expression into various physical channels. Moreover, each additional final state containing a light quark significantly increases the number of allowed index contractions. A small error in a common definition can affect entire amplitude table. Therefore, the practical obstacle lies in repeated implementation and verification rather than in the difficulty of any single expansion.

Recent scientific agents offer a way to connect domain knowledge with executable tools. Applications in high-energy physics include lattice data analysis, collider phenomenology, and electroweak phase transitions, etc. Here we list some of these works~\cite{Tan:2026ier,Miao:2025sms,Kang:2026trt,Qiu:2026iby,Gao:2026cpd,Jian:2026ugp,IdeaSearch:2025uqx,Qiu:2026vrx,Fang:2025fmv,Wang:2026jjn, Menzo:2026qrl, Xiao:2026gal, Guo:2026ifi, Desai:2026nmx, Gendreau-Distler:2025fsj, He:2026jjb, Electron-PositronAlliance:2026uja, Hill:2026naa, Lugato:2026osi, Faroughy:2026dkj,Wang:2026nvh,Unwin:2026feh}. These studies emphasize different tasks, but share a useful direction: perform calculations and provide results that researchers can check, rather than only giving text answers. For instance, \texttt{LQCDMaster} combines physical planning, domain-specific knowledge, and deterministic contraction tools~\cite{Gao:2026cpd}.

In this work, we develop \flavorSU\ agent for flavor SU(3) analysis, which mainly contains three parts: Planner, Executor, and Reporter. The Planner prepares a calculation request specified by the researchers into a physical specification. The Executor performs and checks the tensor contractions. The Reporter presents the fixed results. The end-to-end workflow goes from a natural-language decay specification to validated SU(3) amplitudes and a structured report.

Using this agent, we also perform a systematic flavor SU(3) analysis of antitriplet bottom baryon decays into a light octet baryon and two light octet mesons
\begin{equation*}
T_{b\overline3}\to B_8 P_8 P_8,
\end{equation*}
where $T_{b\overline3}$ contains ($\Lambda_b^0,\Xi_b^0,\Xi_b^-$). This process help to study weak interactions and nonperturbative QCD, and LHCb measurements motivate a unified description of their amplitudes~\cite{LHCb:2016rja,LHCb:2016hha}. Flavor SU(3) symmetry connects studied and unobserved channels without requiring an experimental fit first. \flavorSU\ automatically constructs independent contractions, outputs the complete channel amplitudes, and searches for pairs of channels that yield decay width relations. Thus this agent reduces the burden of laborious calculations and allowing researchers to focus on the physical interpretation of results.

This paper is organized as follows. Section~\ref{sec:framework} introduces the theoretical framework of flavor SU(3) analysis. Section~\ref{sec:workflow} describes the agent workflow. Section~\ref{sec:results} presents comparison with published results and further tests of this agent. Section~\ref{sec:application} shows the new bottom baryon decay analysis conducted by \flavorSU. Section~\ref{sec:conclusion} gives our conclusions and outlook. Appendix~\ref{sec:hamiltonian-comparison} compares the Hamiltonians with published expressions. Appendix~\ref{sec:full-amplitude-tables} collects the complete SU(3) amplitude tables. Appendix~\ref{app:benchmark_tasks} records the detailed further tests of this agent.

\section{Theoretical framework of flavor SU(3) analysis}
\label{sec:framework}

Flavor SU(3) analyses of weak decays of heavy hadrons adopt three formulations: irreducible amplitudes (IRA) \cite{Wang:2017azm,Shi:2017dto,Li:2021rfj}, topological decomposition analysis (TDA) \cite{Cheng:2024lsn,Muller:2015lua,BurgosMarcos:2025xja}, and reduced matrix elements (RME) \cite{Berthiaume:2023kmp,Hiller:2012xm,Jung:2012mp}. It has been demonstrated \cite{Shi:2025eyp} that these formulations are equivalent, with a one-to-one correspondence among the decay amplitudes. We will show that the IRA framework is most advantageous for autonomous AI analysis.

\subsection{Multiplets and tensor conventions}
\label{sec:multiplets}

We use the decay of antitriplet bottom baryons into a light octet baryon and two light octet mesons to illustrate the theoretical framework of flavor SU(3) analysis. Light flavor indices $i,j,k=1,2,3$ refer to $u,d,s$. The heavy quarks are singlets under this light flavor symmetry. Upper indices transform as $\mathbf3$, and lower indices as $\overline{\mathbf3}$. The initial antitriplet is
\begin{equation}
T_i=(\Xi_b^-,-\Xi_b^0,\Lambda_b^0).
\label{eq:initial}
\end{equation}
The conventional octet matrices for the baryon and pseudoscalar octets are
\begin{align}
B_{8}&=\begin{pmatrix}
\frac{\Sigma^0}{\sqrt2}+\frac{\Lambda}{\sqrt6}&\Sigma^+&p\\
\Sigma^-&-\frac{\Sigma^0}{\sqrt2}+\frac{\Lambda}{\sqrt6}&n\\
\Xi^-&\Xi^0&-\frac{2\Lambda}{\sqrt6}
\end{pmatrix},\label{eq:baryon-matrix}\\
P_{8}&=\begin{pmatrix}
\frac{\pi^0}{\sqrt2}+\frac{\eta_8}{\sqrt6}&\pi^+&K^+\\
\pi^-&-\frac{\pi^0}{\sqrt2}+\frac{\eta_8}{\sqrt6}&K^0\\
K^-&\overline K^0&-\frac{2\eta_8}{\sqrt6}
\end{pmatrix}.\label{eq:meson-matrix}
\end{align}
In the contractions below, $B^i{}_j$ and $P^i{}_j$ are outgoing dual tensors. The field $\eta_8$ is the pure octet component, not the physical $\eta$ or $\eta'$, the present analysis avoids the mixing problem that would otherwise arise.

\subsection{Weak tensors and CKM factors}
\label{sec:weak}

The effective weak Hamiltonian for $b\to q$, with $q=d,s$, contains current-current and QCD-penguin operators. A convenient starting form is
\begin{align}
\mathcal H_{\rm weak}^{(q)}=\frac{G_F}{\sqrt2}\bigg[&\sum_{p=u,c}\lambda_p^{(q)}
\big(C_1O_1^{p,q}+C_2O_2^{p,q}\big)\nonumber\\
&-\lambda_t^{(q)}\sum_{r=3}^{6}C_rO_r^{q}\bigg]+\mathrm{h.c.},
\label{eq:quark-hamiltonian}
\end{align}
where $G_F$ is the Fermi constant, $C_r$ are Wilson coefficients, and $\lambda_p^{(q)}=V_{pb}V_{pq}^{*}$. Using CKM unitarity, we write $\lambda_c^{(q)}=-\lambda_u^{(q)}-\lambda_t^{(q)}$. The amplitudes then depend on two independent CKM factors:
\begin{equation}
\lambda_u^{(q)}=V_{ub}V_{uq}^{*},\qquad
\lambda_t^{(q)}=V_{tb}V_{tq}^{*}.
\label{eq:ckm}
\end{equation}
The flavor part of the tree operators contributes to $\mathbf3$, $\overline{\mathbf6}$, and $\mathbf{15}$, where these labels refer to the SU(3) representations of the Hamiltonian tensors. The QCD-penguin contribution is a triplet. Charm-current contractions are also triplets under light-flavor SU(3) and can be included in the triplet reduced amplitudes when organizing the two CKM sectors. These assignments follow the tensor method used in heavy hadron analyses~\cite{Wang:2017azm,He:2018joe}.

We therefore introduce $(H_3)^i$, $(H_{\overline6})^{ij}{}_k$, and $(H_{15})^{ij}{}_k$. The latter two are antisymmetric and symmetric, respectively, in their upper indices, and have vanishing upper--lower traces. For $b\to d$, their nonzero components are
\begin{align}
&(H_3)^2=1,\nonumber\\
&(H_{\overline6})^{12}{}_1=-(H_{\overline6})^{21}{}_1=1,\nonumber\\
&(H_{\overline6})^{23}{}_3=-(H_{\overline6})^{32}{}_3=1,\nonumber\\
&(H_{15})^{12}{}_1=(H_{15})^{21}{}_1=3,\nonumber\\
&(H_{15})^{22}{}_2=-2,\nonumber\\
&(H_{15})^{23}{}_3=(H_{15})^{32}{}_3=-1.
\label{eq:weak-components}
\end{align}
The $b\to s$ components follow by exchanging indices $2\leftrightarrow3$ everywhere. All other components vanish.

Throughout the amplitude tables, $\mathcal A_f(a,b,c)$ denotes the CKM free flavor expression for channel $f$. To distinguish it from a physical decay matrix element, we use $\mathcal M_f$ for the latter:
\begin{align}
\mathcal M_f^{(q)} = \frac{G_F}{\sqrt2}\big[&\lambda_u^{(q)}
\mathcal A_f(a^T,b^T,c^T) +\lambda_t^{(q)}\mathcal A_f(a^P,0,0)\big].
\label{eq:physical-amplitude}
\end{align}
The conventional penguin minus sign is absorbed into $a^P$. The two sets of triplet coefficients are independent. The absence of electroweak penguins removes penguin coefficients in the other representations.

\subsection{Invariant construction and normalization}
\label{sec:construction}

We form the hadron-level SU(3) Hamiltonian scalars by contracting all upper and lower indices of the prescribed tensors. Channel amplitudes are obtained after writhing down the Hamiltonian scalars. Let $C_f$ be the coefficient of the corresponding monomial and let $S_f$ be the product of factorials for repeated final particles. For the two mesons,
\begin{equation}
\mathcal A_f=S_f C_f,\qquad
S_f=\begin{cases}2!,&\text{identical mesons},\\1,&\text{different mesons}.
\end{cases}
\label{eq:external-factor}
\end{equation}
For different mesons, the coefficient already collects both assignments of their fields. The decay width has a separate divisor,
\begin{equation}
\Gamma_f \propto \frac{1}{S_f}\int d\Phi_3\,
\overline{|\mathcal M_f|^2} .
\label{eq:width}
\end{equation}
We obtain pairwise width relations by squaring proportional amplitudes and including $S_f$. We neglect SU(3) breaking and differences between the corresponding phase-space integrals, so that the common integrals cancel in a width ratio. This is the approximation used for the width relations below. The role of phase-space and symmetry breaking has been discussed in multibody and triply heavy baryon studies~\cite{Shi:2017dto,Wang:2018utj}.

\section{The \flavorSU\ agent workflow}
\label{sec:workflow}

\subsection{Overall architecture and task specification}

\begin{figure*}[t]
\centering
\includegraphics[width=\textwidth]{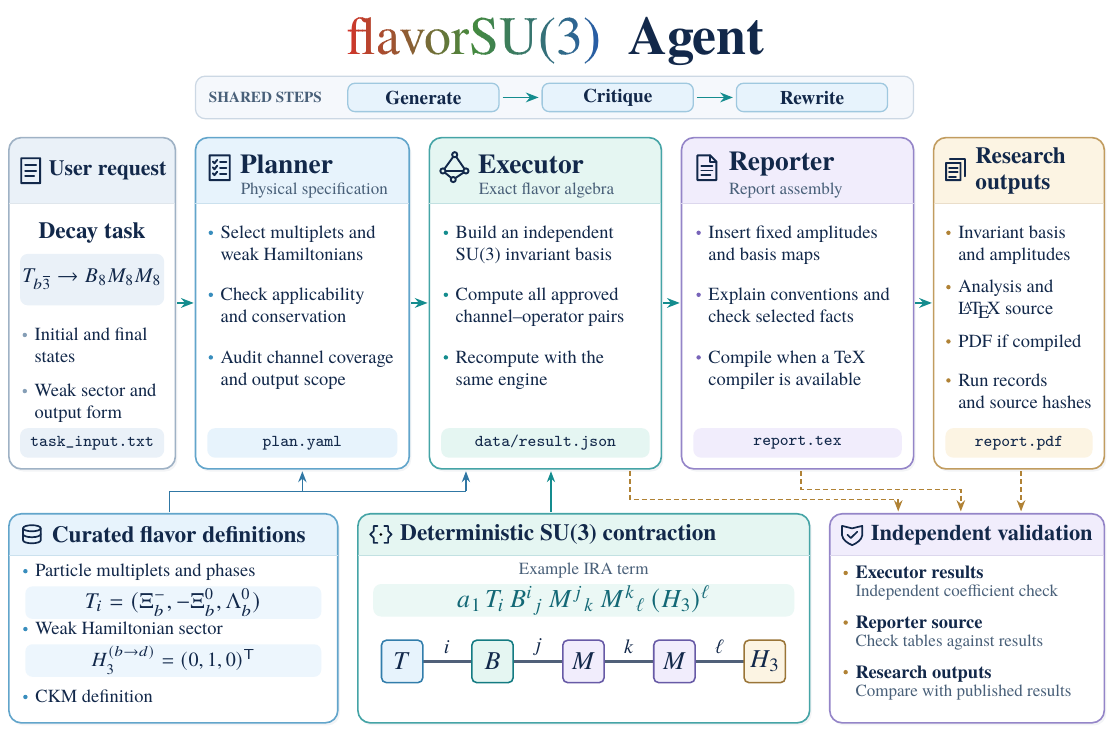}
\caption{Workflow of \flavorSU. The Planner prepares and reviews the calculation plan; the Executor calculates and checks invariant structures and channel amplitudes; the Reporter presents the fixed results. Shared common definitions and deterministic tools support the stages. At each review point, the model examines the output and the software checks that it meets the requirements.}
\label{fig:architecture}
\end{figure*}

The previous section introduced the theoretical framework for flavor SU(3) amplitude analysis. Although this framework is well established, constructing invariant contractions, identifying independent structures, and calculating amplitudes for individual decay channels can be laborious and repetitive. We have therefore developed the \flavorSU\ agent to automate these calculations and the associated consistency checks. Figure~\ref{fig:architecture} summarizes the workflow of this agent. The central design principle is to treat the specification of the physical problem, the deterministic algebraic calculation, and the presentation of results as three separate stages. A natural-language request should identify the supported initial and final states.

The \flavorSU\ agent reads the user's request from \texttt{task\_input.txt} and is launched by running \texttt{python run.py}. Planner, Executor, and Reporter run sequentially, each with generate-critique-rewrite steps and bounded repair loops. Each stage must pass the required checks before its output is sent to the next stage. The Executor performs the calculations, while the Reporter prepares the report without changing the calculated results. The workflow proceeds automatically without requiring human approval between stages.

The run saves the validated plan as \texttt{plan.yaml}, the verified calculation and analysis as \texttt{data/result.json} and \texttt{analysis.md}, and the accepted report as \texttt{report.tex}. Model exchanges, tool evidence, source manifests, acceptance records, and a terminal summary are retained. Invalid outputs receive structured feedback within configured limits; unsupported tasks, exhausted budgets, and fatal errors terminate the run rather than silently narrowing its physics scope. An interrupted run can resume from a saved checkpoint only if the code and saved files match their recorded versions. The program also repeats the saved calculations to verify the results.

\subsection{Planner: from a request to a reviewed plan}

The Planner translates the request into a structured specification of the initial and final multiplets, weak sectors, conventions, channel scope, and requested output. It uses predefined particle and Hamiltonian definitions and checks which calculations the program can perform. The model critique reviews the interpreted scope. For a decay-family request, the program enumerates the channels from the registered particle and operator definitions once the scope has been approved. For a single-channel request, the plan specifies the requested channel explicitly. Deterministic request and plan audits check operator applicability, charge and baryon number conservations, and completeness of the channel and operator coverage. The final validated specification is written to \texttt{plan.yaml}.

These checks establish consistency with the registry and the reviewed scope; natural-language interpretation still involves model judgment. Researchers can inspect the saved plan, but the standard pipeline proceeds automatically to the Executor.

\subsection{Executor: construction of Hamiltonian and calculation of amplitudes}

The Executor uses three registered tools, \texttt{executor\_\allowbreak{}compute\_\allowbreak{}contractions}, \texttt{executor\_\allowbreak{}inspect\_\allowbreak{}result}, and \texttt{executor\_\allowbreak{}verify\_\allowbreak{}result}, to calculate amplitudes for the selected decay channels and weak operators, inspect saved results, and repeat the calculations from scratch rather than reuse previous results. All algebra is performed by project code; model-generated programs are not executed. The backend builds each SU(3) representation from its Dynkin labels and finds its invariant tensors by solving exact linear equations with SymPy. It checks the number of independent invariants against a separate calculation based on SU(3) characters. The registered particle data then maps these invariants to the actual physical states and the printed tensor contractions.

The program calculates the amplitude for each decay channel and each operator assigned to it in the plan, including cases with no allowed invariant structures. Before accepting the results, it repeats the calculations from scratch with the same code and checks that both runs agree. By default, the output keeps the positions of the final-state particles distinct. If the user requests symmetry under the exchange of selected identical particles, the program derives the symmetric result from the full ordered calculation and saves both versions.

For a decay-family calculation, the agent automatically searches the verified amplitude table for channels with exactly proportional coefficients. It includes the identical-particle phase-space factors and any applicable CKM factors, and reports the resulting partial-width ratios under the stated mass, spin, and kinematic assumptions.

\subsection{Reporter: from computed coefficients to a report}

The Reporter receives the approved plan, computed amplitude table, and validation record. It explains the SU(3) setup, presents the hadron-level effective Hamiltonian and channel tables, and states the assumptions behind the relations. The irreducible SU(3) coefficients are fixed calculation outputs. Editing the explanation or layout must not change them.

The Reporter uses registered compilation and diagnostic tools to assemble the report around an exact-results placeholder. Project code inserts the contractions, parameter definitions, and coefficient tables from the accepted calculation. Automated checks verify the numerical values and convention statements, while the general prose is reviewed only by the model itself. The accepted source and PDF are tied to their compilation record by identifiers and hashes.

Compilation and repair are bounded. If a TeX compiler is unavailable, the pipeline can deliver source only with an explicit skipped compilation status. A successful compilation does not guarantee that the layout looks right, because the current agent does not check the rendered pages automatically. The agent reruns the same code and checks the report as part of its internal review, its acceptance of the report should not be regarded as independent scientific validation. In the end, it always requires confirmation from the researchers.

Therefore, the generated report is a research artifact for inspection, not a manuscript that can be submitted without author review. Physical interpretation and the responsibility for the final scientific claims remain with the researchers.

\subsection{Domain knowledge and reproducible records}

Domain knowledge supports the choice of multiplets, weak representations, and approximations. Fixed particle and operator data define the conventions, while algebraic tools perform the exact contractions.

The tensor registry has three YAML sources: \texttt{tensor\_hadrons.yaml} for hadrons and embeddings, \texttt{tensor\_Hamiltonians.yaml} for weak operators and applicability, and \texttt{tensor\_rules.yaml} for representations, maps, and display conventions. The corresponding Markdown references are generated from these sources.

Stage-specific instructions guide the model: \texttt{plan-scope} and \texttt{exchange-output} support planning; \texttt{flavor-interpretation} supports execution and reporting; \texttt{report-latex} guides assembly; and \texttt{evidence-review} supplies critique criteria. Exchange-output instructions are also loaded downstream when symmetric output is requested. The selected instruction content is recorded with hashes. These instructions guide model behavior, deterministic tools perform the algebra.

\section{Benchmark Studies of  \flavorSU }
\label{sec:results}

\subsection{Validation against published results}
\label{sec:benchmarks}

Using \flavorSU, we reproduced four published flavor SU(3) analyses using decay specifications as input, without supplying their contraction formulas or decay amplitudes. The archived examples for the three processes record the API model identifier \texttt{deepseek-v4-flash}. Appendix~\ref{sec:hamiltonian-comparison} gives the convention and parameter maps used to compare the agent-generated expressions with the published results.

Our first test reproduces the nonleptonic decay amplitudes for $B_{\overline3}\to P_8 P_8$ studied in Ref.\,\cite{He:2018php}. This test checks the meson matrices, SU(3) contractions, and amplitude normalization. We include only octet mesons, so singlet meson contributions in the reference are excluded from the comparison. The corresponding hadron-level effective Hamiltonians are compared in Appendix~\ref{sec:benchmark-bpp}.

The second test is a doubly bottom baryon decays into an antitriplet bottom baryon and one light octet meson $\mathcal B_{bb}\to T_{b\overline3} P_8$, corresponding to Eq.\,(76) and the antitriplet columns of Tables~17 and 18 in Ref.\,\cite{Wang:2017azm}. The third test is a doubly charmed baryon decays into an antitriplet charmed baryon and two light octet mesons $\mathcal B_{cc}\to T_{c\overline3} P_8 P_8$, corresponding to Eq.\,(17) and Tables~6 and 7 of Ref.\,\cite{Shi:2017dto}. The fourth test considers a four-body final state decay, one of the most complex classes of SU(3) amplitude analyses published to date: a doubly charmed baryon decays into an octet light baryon together with a charmed meson and two light octet mesons $\mathcal B_{cc}\to B_8 D_{\overline 3} P_8 P_8$, corresponding to Eq.\,(10) of Ref.\,\cite{Li:2021rfj}.

After aligning the tensor and normalization conventions, we found that the agent reproduced the reference channel amplitudes and the applicable amplitude and partial-width relations across all four decay families. Appendix~\ref{sec:hamiltonian-comparison} gives the Hamiltonian comparisons and parameter maps.

The results also show that the agent can remove redundant contractions present in published Hamiltonians. In the four-body example, the 96 contractions listed in the reference span only 35 independent structures after projection onto the exchange-symmetric flavor sector of the two light mesons, and the agent directly constructs a 35-term basis that reproduces the reference amplitudes in the same convention.

The test results are summarized in Table~\ref{tab:benchmarks}, each process has been run 10 times for testing. It is pleasure to see the \flavorSU\ passed most of these tests, achieving a total accuracy of 97.5\% (39/40). The single failure occurred in the fourth class of processes, for which the effective Hamiltonian yields more than 500 decay channels. In one test, the \texttt{deepseek-v4-flash} model erroneously terminated the enumeration of these channels.

\begin{table*}[t]
\centering\small
\caption{Summary of the comparison between \flavorSU\ results with \texttt{DeepSeek-V4-flash} as the backbone model and the published results in literature.}
\label{tab:benchmarks}
\begin{tabular}{@{}lrrrr@{}}\toprule
\quad Process \quad & \quad Tasks \quad & \quad Matched \quad & \quad Failed \quad & \quad Success Rate \quad \\\midrule
\quad$B_{\overline3}\to P_8 P_8$\quad           & \quad10\quad & \quad10\quad & \quad0\quad & \quad100\%\quad  \\
\quad$\mathcal B_{bb}\to T_{b\overline3} P_8$\quad      & \quad10\quad & \quad10\quad & \quad0\quad & \quad100\%\quad \\
\quad$\mathcal B_{cc}\to T_{c\overline3} P_8 P_8$\quad   & \quad10\quad & \quad10\quad & \quad0\quad & \quad100\%\quad
\\
\quad$\mathcal B_{cc}\to B_8 D_{\overline 3} P_8 P_8$\quad   & \quad10\quad & \quad9\quad & \quad1\quad & \quad90\%\quad
\\\midrule
\quad Overall \quad   & \quad40\quad & \quad39\quad & \quad1\quad & \quad97.5\%\quad
\\\bottomrule
\end{tabular}
\end{table*}

\subsection{Further examinations: Test of agent functional benchmark}

Alongside the comparisons with published results, we designed a benchmark of 60 tasks, organized into four rounds of 15 tasks each, to evaluate the \flavorSU{} across a typical flavor SU(3) analysis workflow. The tasks cover meson and baryon decays with two-, three-, and four-body final states. Each task has a written instruction and a predefined expected outcome, so the evaluation can check both how the agent interprets the request and how it carries out the analysis.

The Round I tests basic single-channel analysis. Given a specific decay, the agent must identify the particles and the relevant Hamiltonian, respect the requested order of the final state particles, and calculate the amplitude. The cases span several meson and baryon families and include a four-body decay. One example is $\Lambda_b^0\to p\pi^-$, a channel in the
$T_{b\overline{3}}\to B_8P_8$ family.

The Round II tests complete decay-family enumeration and the handling of special requirements. Examples include the $D \to PP$, $D\to P V$, $T_{b\overline 3}\to B_8 P_8 P_8$ decays. The agent must find the channels within the requested scope and apply restrictions on the particle multiplets, weak transitions, or exchange symmetry. These tests also check that allowed channels even with zero amplitude are included in the results. They also check that different orderings of the same final-state particles count as one physical decay channel.

The Round III extends the evaluation to less routine analyses. It includes charge-conjugate decays, doubly heavy baryons, and processes driven by weak, strong, or electromagnetic interactions. Selected cases check whether the calculated amplitudes and decay width relations agree with published results.

The Round IV tests how the agent handles invalid requests, unsupported specifications, and calculations that exceed resource limits. For instance, one request asks for the amplitude of $B^-\to\pi^0\pi^0$, which violates charge conservation. One kind of four-body family is tested in both the second and fourth rounds using the same instruction. This checks that the analysis can finish with a higher resource limit and stop with a clear explanation under the standard limit.

The overall pass rate was 96.7\%. Table~\ref{tab:four_round tests} summarizes the results by round. Appendix~\ref{app:benchmark_tasks} gives the details: the input instruction, expected outcome, and observed result for each task. Together, the four rounds cover the main steps of a practical analysis, from a decay instruction to checked amplitudes, width relations where applicable, and a final report.

\begin{table*}[htbp]
\centering
\caption{Results from four rounds of testing \flavorSU\ with \texttt{deepseek-v4-flash}.}
\label{tab:four_round tests}
\begin{tabular}{@{}llrrrr@{}}
\toprule
\quad Scope \quad && \quad Tasks \quad & \quad Passed \quad & \quad Failed \quad & \quad Pass Rate \quad \\
\midrule
\quad Round I. & Basic single-channel analysis \quad & \quad 15 \quad & \quad 15 \quad & \quad 0 \quad & \quad 100.0\% \quad \\
\quad Round II. & Enumeration and special requirements \quad & \quad 15 \quad & \quad 14 \quad & \quad 1 \quad & \quad 93.3\% \quad \\
\quad Round III. & Advanced functions \quad & \quad 15 \quad & \quad 14 \quad & \quad 1 \quad & \quad 93.3\% \quad \\
\quad Round IV. & Boundary cases \quad & \quad 15 \quad & \quad 15 \quad & \quad 0 \quad & \quad 100.0\% \quad \\
\midrule
\quad Overall \quad && \quad 60 \quad & \quad 58 \quad & \quad 2 \quad & \quad 96.7\% \quad \\
\bottomrule
\end{tabular}
\end{table*}

\section{New Applications of \flavorSU: $T_{b\overline{3}}\to B_8 P_8 P_8$}
\label{sec:application}

\subsection{Discussion and motivation}

In this section, as a new physical application, we apply \flavorSU\ to a class of decays for which, to our knowledge, no systematic SU(3) amplitude analysis has been reported, i.e., the charmless three-body decays of $\Lambda_b^0$, $\Xi_b^0$, and $\Xi_b^-$. Earlier U-spin work related amplitudes and CP asymmetries in bottom baryon three-body decays~\cite{Wang:2024rwf}, while isospin analyses derived extensive two- and three-body amplitude relations~\cite{Fu:2025wwx}. Our aim is complementary: construct the independent SU(3) invariant Hamiltonian for \(T_{b\overline3}\to B_8 P_8 P_8\), and calculate the amplitudes for all allowed channels, including those containing neutral pseudoscalar mesons.

The calculation run records the API model identifier \texttt{deepseek-v4-flash}. We gave \flavorSU\ only a one-sentence instruction:

\begin{center}
  \texttt{T\_b3bar -> B8 P8 P8. Use exchange-symmetric reduced output for the two final pseudoscalar mesons.}
\end{center}

Following the workflow described in the previous section, the \flavorSU\ returned an exchange-symmetric flavor basis with $5+6+9=20$ independent structures and 144 canonical decay channels, as well as 7 decay width relations.

\subsection{Hadron-level effective Hamiltonian}

In the tensor conventions introduced above, the exchange-symmetric hadron-level effective Hamiltonian is
\begin{equation}
\mathcal H_{\rm had}=\mathcal H_3+\mathcal H_{\overline6}+\mathcal H_{15}.
\label{eq:hadron-hamiltonian}
\end{equation}
The three pieces contain $5$, $6$, and $9$ independent contraction terms, respectively
\begin{widetext}
\begingroup
\allowdisplaybreaks[0]
\begin{align}
\mathcal H_3={}&a_1T_iB^i{}_jP^j{}_kP^k{}_l(H_3)^l
+a_2T_iB^i{}_lP^j{}_kP^k{}_j(H_3)^l
+a_3T_jB^i{}_kP^j{}_iP^k{}_l(H_3)^l\nonumber\\
&+a_4T_kB^i{}_jP^j{}_iP^k{}_l(H_3)^l
+a_5T_kB^i{}_lP^j{}_iP^k{}_j(H_3)^l,\label{eq:hamiltonian3}\\\nonumber\\
\mathcal H_{\overline6}={}&b_1T_iB^i{}_jP^j{}_lP^k{}_m(H_{\overline6})^{lm}{}_k
+b_2T_jB^i{}_lP^j{}_iP^k{}_m(H_{\overline6})^{lm}{}_k
+b_3T_lB^i{}_jP^j{}_iP^k{}_m(H_{\overline6})^{lm}{}_k\nonumber\\
&+b_4T_lB^i{}_mP^j{}_iP^k{}_j(H_{\overline6})^{lm}{}_k
+b_5T_kB^i{}_lP^j{}_iP^k{}_m(H_{\overline6})^{lm}{}_j
+b_6T_jB^i{}_kP^j{}_lP^k{}_m(H_{\overline6})^{lm}{}_i,\label{eq:hamiltonian6} \\\nonumber\\
\mathcal H_{15}={}&c_1T_iB^i{}_jP^j{}_lP^k{}_m(H_{15})^{lm}{}_k
+c_2T_iB^i{}_lP^j{}_mP^k{}_j(H_{15})^{lm}{}_k
+c_3T_jB^i{}_lP^j{}_iP^k{}_m(H_{15})^{lm}{}_k\nonumber\\
&+c_4T_lB^i{}_jP^j{}_iP^k{}_m(H_{15})^{lm}{}_k
+c_5T_lB^i{}_mP^j{}_iP^k{}_j(H_{15})^{lm}{}_k
+c_6T_kB^i{}_lP^j{}_iP^k{}_m(H_{15})^{lm}{}_j\nonumber\\
&+c_7T_lB^i{}_kP^j{}_iP^k{}_m(H_{15})^{lm}{}_j
+c_8T_jB^i{}_kP^j{}_lP^k{}_m(H_{15})^{lm}{}_i
+c_9T_jB^i{}_lP^j{}_kP^k{}_m(H_{15})^{lm}{}_i.
\label{eq:hamiltonian15}
\end{align}
\endgroup
\end{widetext}
Here the $a_{1,\ldots,5}$, $b_{1,\ldots,6}$, and $c_{1,\ldots,9}$ are SU(3) irreducible nonperturbative coefficients. \flavorSU\ then expand this effective Hamiltonian to obtain the SU(3) amplitude for each decay channel.

\subsection{SU(3) amplitudes for each decay channel}

Tables~\ref{tab:b-to-d} and \ref{tab:b-to-s} in Appendix~\ref{sec:full-amplitude-tables} give all 144 decay amplitudes, with 72 channels in each weak sector ($b\to d$ and $b\to s$). Within each table we group channels by the initial baryon, no CKM factor is included in the table expressions. Several simple examples reveal the physical content of the tables. For $b\to d$,
\begin{equation*}
\mathcal A(\Lambda_b^0\to p\pi^0\pi^-)=4\sqrt2\,c_1 .
\end{equation*}
The triplet $\mathcal H_3$ and antisymmetric-tensor $\mathcal H_{\overline6}$ contributions vanish in this flavor construction, leaving only one $\mathcal H_{15}$ contribution term.

An example in the $b\to s$ sector is
\begin{equation*}
\begin{aligned}
\mathcal A(\Lambda_b^0\to\Sigma^+\pi^0\pi^-)
&=\mathcal A(\Lambda_b^0\to\Sigma^-\pi^+\pi^0)\\
&=\sqrt2(-b_3+2c_4+2c_7) .
\end{aligned}
\end{equation*}
The two channels depend on the same parameter combination. Their widths are therefore equal in the SU(3) symmetry limit, without the need to fit those parameters first.

Identical particles provide another useful illustration. The flavor amplitudes of $\Lambda_b^0\to\Lambda\pi^+\pi^-$ and $\Lambda_b^0\to\Lambda\pi^0\pi^0$ are equal, but only the second width carries the extra $1/2!$. Hence amplitude equality does not automatically imply equal widths.

\subsection{Pairwise width relations and experimental proposals}
\label{sec:relations}

Within each weak sector, \flavorSU\ searches the amplitude table for
pairs of channels with exactly proportional coefficients. Under the
phase-space approximation of Section~\ref{sec:construction}, it obtains each width ratio
from the squared magnitude of the proportionality factor and the
identical-particle factors in Eq.\,(\ref{eq:width}). For $b\to d$, the search yields
\begin{subequations}
\begin{align}
\Gamma(\Xi_b^-\to\Sigma^+\pi^-\pi^-)
&=2\Gamma(\Xi_b^-\to p\pi^-K^-),\label{eq:width-d1}\\
\Gamma(\Xi_b^-\to\Xi^-\pi^0K^0)
&=3\Gamma(\Xi_b^-\to\Xi^-K^0\eta_8).
\label{eq:width-d2}
\end{align}
\end{subequations}
For $b\to s$, it gives
\begin{subequations}
\begin{align}
\Gamma(\Lambda_b^0\to\Sigma^+\pi^0\pi^-)
&=\Gamma(\Lambda_b^0\to\Sigma^-\pi^+\pi^0),\label{eq:width-s1}\\
\Gamma(\Lambda_b^0\to\Lambda\pi^+\pi^-)
&=2\Gamma(\Lambda_b^0\to\Lambda\pi^0\pi^0),\label{eq:width-s2}\\
\Gamma(\Xi_b^0\to\Xi^-\pi^+\pi^0)
&=\Gamma(\Xi_b^-\to\Xi^0\pi^0\pi^-),\label{eq:width-s3}\\
\Gamma(\Xi_b^-\to pK^-K^-)
&=2\Gamma(\Xi_b^-\to\Sigma^+\pi^-K^-),\label{eq:width-s4}\\
\Gamma(\Xi_b^-\to\Sigma^-\pi^0\overline K^0)
&=3\Gamma(\Xi_b^-\to\Sigma^-\overline K^0\eta_8).
\label{eq:width-s5}
\end{align}
\end{subequations}
It is worth noting that three of these relations connect directly to experimentally studied channels in the PDG listings~\cite{ParticleDataGroup:2024cfk}: $\Xi_b^-\to p\pi^-K^-$, $\Lambda_b^0\to\Lambda\pi^+\pi^-$, and $\Xi_b^-\to pK^-K^-$. Their associated channels are, respectively, $\Xi_b^-\to\Sigma^+\pi^-\pi^-$, $\Lambda_b^0\to\Lambda\pi^0\pi^0$, and $\Xi_b^-\to\Sigma^+\pi^-K^-$. Eqs.\,\eqref{eq:width-d1}, \eqref{eq:width-s2}, and \eqref{eq:width-s4} give partner widths of twice, one-half, and one-half of the corresponding reference widths. Existing measurements and the SU(3) analysis thus provide concrete suggestions for further searches. Measurements of the associated channels can in turn test the flavor relations. This is a direct experimental use of the SU(3) analysis, without a global fit or an absolute calculation of the hadronic parameters.

\subsection{Independent checks and implementation efficiency}
\label{sec:discussion}

We independently implemented the same physical calculation in \texttt{Python}. That program starts from its own tensor definitions and contraction construction. The hadron-level Hamiltonian, the 144 channel amplitudes, and the seven decay width relations agree after the conventions are aligned. This supports the reliability of the agent for the processes studied here.

Traditional manual work includes selecting definitions, writing contractions, implementing and debugging program, and preparing readable tables. The agent connects these stages and reduces repeated transfer and correction of intermediate results. Table~\ref{tab:timing} compares the authors' estimate of approximately 20\,h for manual implementation, with the measured \flavorSU\ end-to-end runtime of 499.19\,s (about 8\,min\,19\,s). Using \texttt{deepseek-v4-flash}, the agent completed the calculation for $T_{b\overline3}\to B_8 P_8 P_8$, delivered 20 exchange-symmetric independent structures, 144 canonical channel rows, and a 51-page PDF. It is clear that the agent substantially improves efficiency: the ratio of the two times reaches about 144. This saves researchers from spending considerable time on tedious implementations.

\begin{table}[htpb]
\centering\small
\caption{Measured timing for the $T_{b\overline3}\to B_8 P_8 P_8$ calculation. The estimated expert time and measured agent runtime are shown.}
\label{tab:timing}
\begin{tabular}{@{}lr@{}}
\toprule
\quad Workflow \quad & \quad Time \quad \\
\midrule
\quad Manual implementation \quad & \quad $\sim$20\,h \quad \\
\quad Agent implementation \quad & \quad 499.19\,s \quad \\
\quad Estimated time ratio \quad & \quad $\sim$144 \quad \\
\bottomrule
\end{tabular}
\end{table}

Reducing this implementation burden has a useful physical consequence. Physicists can devote less effort to repeated index manipulation and long-table preparation, and more to choosing processes, interpreting amplitude relations, and designing meaningful tests.

\section{Conclusion and outlook}
\label{sec:conclusion}

We have presented \flavorSU, a dedicated agent for constructing and checking flavor SU(3) decay amplitudes. Its Planner, Executor, and Reporter separate physical specification, deterministic algebra, and scientific presentation. Literature reproduction and comparison with an independent \texttt{Python} calculation provide complementary checks of the workflow.

With the help of \flavorSU, we have studied the process $T_{b\overline3}\to B_8 P_8 P_8$. The hadron-level effective Hamiltonian contains $5+6+9=20$ independent structures, and the complete amplitude tables contain 144 channels. The resulting decay width relations are also presented, which link experimentally studied decays to specific associated modes. In particular, the relations involving $\Xi_b^-\to\Sigma^+\pi^-\pi^-$, $\Lambda_b^0\to\Lambda\pi^0\pi^0$, and $\Xi_b^-\to\Sigma^+\pi^-K^-$ give concrete directions for further measurements.

The present application neglects SU(3) breaking effect and does not introduce a detailed resonance model or an experimental fit. Future physical studies can extend the analysis to these effects or apply the existing workflow to other multiplets. The purpose of the agent is to reduce repetitive work while keeping research questions, assumptions, and physical interpretation under the control of physicists.

\textbf{Code and data availability.}
The source code for \flavorSU\ is publicly available at
\url{https://github.com/Papaya-Z/flavorSU-3-Agent/}.
The version accompanying this article is \texttt{v1.0.0}
(commit \href{https://github.com/Papaya-Z/flavorSU-3-Agent/commit/603c171f2e50f15deeec769862a97bff1471176e}{\texttt{603c171}}).

\section*{Acknowledgements}
This work was supported in part by the National Natural Science Foundation of China under Grant Nos. 12675117, 12125503, 12335003, 12475098. J.X was supported in part by the Key Laboratory for Particle Astrophysics and Cosmology, Ministry of Education (MoE).

\clearpage

\onecolumngrid
\appendix

\section{Hadron-level effective Hamiltonians and equivalence to published results}
\label{sec:hamiltonian-comparison}

This appendix compares the agent-generated hadron-level effective Hamiltonians with the published results. Since there is some freedom in the choice of basis when constructing the Hamiltonian, and the bases listed in the literature may be redundant (which does not affect the determination of the decay width relations), the parameters obtained by the agent need to be matched to their counterparts in the literature. Owing to space limitations, we present only the Hamiltonians and their parameter correspondences, without repeating the channel expansions and width relations here.

We use $P^i{}_j$ for the outgoing pseudoscalar octet, $B_i$ for the
initial bottom meson antitriplet, and $(\mathcal B_{QQ})^i$ for the
initial doubly heavy baryon triplet ($Q=b,c$). For a singly heavy
baryon in a final state antitriplet, $(T_Q)_{ij}=-(T_Q)_{ji}$ denotes
the outgoing tensor in the two-index realization. Its one-index form
is
\begin{equation}
(T_Q)^a=\tfrac12\epsilon^{aij}(T_Q)_{ij},\qquad
(T_Q)_{ij}=\epsilon_{ija}(T_Q)^a .
\label{eq:appendix-tq-dual}
\end{equation}

We label the weak tensors by their flavor representations. The
traceless tensors $(H_{\overline6})^{ij}{}_{k}$ and $(H_{15})^{ij}{}_{k}$
are antisymmetric and symmetric in $i,j$, respectively. For the
$\overline{\mathbf6}$ we also use the symmetric two-index realization
\begin{equation}
\begin{aligned}
(S_{\overline6})_{ak}
 &=\tfrac12\epsilon_{aij}(H_{\overline6})^{ij}{}_{k}
 =(S_{\overline6})_{ka},\\
(H_{\overline6})^{ij}{}_{k}&=\epsilon^{ija}(S_{\overline6})_{ak},
\end{aligned}
\label{eq:appendix-h6-dual}
\end{equation}
with $\epsilon_{123}=\epsilon^{123}=1$. The index $6$ on agent couplings such as $g_{6,k}$
labels this same $\overline{\mathbf6}$ sector. Overall weak prefactors are suppressed in the
flavor-tensor comparison.

In the agent's results, a superscript $(r)$ gives the position of a
particle in the final state, starting at $1$, in the order shown for each decay. To compare a term in the reference Hamiltonian $\mathcal H_{\mathrm{ref}}$ with the agent's
result $\mathcal H_{\mathrm{agent}}$, we use $X_{r,s}$ represents the term assigning its two meson factors to positions $r$ and $s$, then the agent uses the exchange average $\mathsf S_{r,s}X_{r,s}=\tfrac12\bigl(X_{r,s}+X_{s,r}\bigr)$.
The superscript
$(+)$ on $g^{(+)}$ labels coefficients in the exchange-averaged basis.

\subsection{\texorpdfstring{$B_{\overline3}\to P_8 P_8$}{B to two pseudoscalar octets}}
\label{sec:benchmark-bpp}

The independent contractions in the exchange-symmetric agent basis give
\begin{align}
\mathcal H_{1,\mathrm{agent}}={}
&g^{(+)}_{3,1} \mathsf S_{1,2}\!\left[(B){}_{i}(H_{3})^{i}(P^{(1)})^{k}{}_{j}(P^{(2)})^{j}{}_{k}\right]
+g^{(+)}_{3,2} \mathsf S_{1,2}\!\left[(B){}_{i}(H_{3})^{k}(P^{(1)})^{i}{}_{j}(P^{(2)})^{j}{}_{k}\right] \nonumber\\
&+g^{(+)}_{6,1} \mathsf S_{1,2}\!\left[(B){}_{k}(S_{\overline6}){}_{lj}(P^{(1)})^{i}{}_{m}(P^{(2)})^{j}{}_{i}\epsilon^{klm}\right] \nonumber\\
&+g^{(+)}_{15,1} \mathsf S_{1,2}\!\left[(B){}_{i}(H_{15})^{il}{}_{j}(P^{(1)})^{j}{}_{k}(P^{(2)})^{k}{}_{l}\right]
+g^{(+)}_{15,2} \mathsf S_{1,2}\!\left[(B){}_{i}(H_{15})^{kl}{}_{j}(P^{(1)})^{i}{}_{k}(P^{(2)})^{j}{}_{l}\right] .
\label{eq:benchmark-bpp-agent}
\end{align}
For reference, Eq.\,(5) of Ref.\,\cite{He:2018php} allows a meson matrix with a singlet component. We write the
expression in our notation, with the reference labels
$H_{\overline3}$, $H_6$, and $H_{\overline{15}}$ denoted by
$H_3$, $H_{\overline6}$, and $H_{15}$, respectively. After aligning representation labels, its tree field expression is
\begin{align}
\mathcal H_{1,\mathrm{ref}}={}&
A_3^T B_i(H_3)^iP^j{}_kP^k{}_j
+C_3^T B_iP^i{}_jP^j{}_k(H_3)^k
+B_3^T B_i(H_3)^iP^k{}_kP^j{}_j
+D_3^T B_iP^i{}_j(H_3)^jP^k{}_k\nonumber\\
&+A_6^T B_i(H_{\overline6})^{ij}{}_kP^l{}_jP^k{}_l
+C_6^T B_iP^i{}_j(H_{\overline6})^{jk}{}_lP^l{}_k
+B_6^T B_i(H_{\overline6})^{ij}{}_kP^k{}_jP^l{}_l\nonumber\\
&+A_{15}^T B_i(H_{15})^{ij}{}_kP^l{}_jP^k{}_l
+C_{15}^T B_iP^i{}_j(H_{15})^{jk}{}_lP^l{}_k
+B_{15}^T B_i(H_{15})^{ij}{}_kP^k{}_jP^l{}_l.
\label{eq:benchmark-bpp-reference}
\end{align}
The displayed terms multiplying $B_3^T,D_3^T,B_6^T,B_{15}^T$
contain a factor of $\operatorname{tr}P$ and vanish for the octet.
After exchange averaging, the $\overline{\mathbf6}$ contractions
contribute through $C_6^{T\prime}=C_6^T-A_6^T$, as in Eq.\,(6)
of the reference.
In the calculation of channel-amplitude summarized in Tables~1 and~2, the
parameter map is
\begin{align}
&g^{(+)}_{3,1} = 2\,A_{3}^{T} ,\qquad
g^{(+)}_{3,2} = 2\,C_{3}^{T} \nonumber\\
&g^{(+)}_{6,1} = -2\,A_{6}^{T}+2\,C_{6}^{T} \nonumber\\
&g^{(+)}_{15,1} = 2\,A_{15}^{T} ,\qquad
g^{(+)}_{15,2} = 2\,C_{15}^{T}.
\label{eq:benchmark-bpp-map}
\end{align}
The two-permutation sum in those tables and the averaged agent basis
give
\begin{equation}
\mathcal H_{1,\mathrm{agent}}\bigl(g^{(+)}\bigr)
= 2\mathsf S_{1,2} \mathcal H_{1,\mathrm{ref}}(A_i,B_i,C_i,D_i)|_{\operatorname{tr}P=0} .
\label{eq:benchmark-bpp-equality}
\end{equation}

\subsection{\texorpdfstring{$\mathcal B_{bb}\to T_{b\overline3} P_8$}{Doubly bottom to singly bottom antitriplet and one meson}}
\label{sec:benchmark-bb}

The agent uses the one-index form of the outgoing bottom
antitriplet in Eq.\,\eqref{eq:appendix-tq-dual}. Its independent
contractions are
\begin{align}
\mathcal H_{2,\mathrm{agent}}={}
&g_{3,1} (\mathcal B_{bb})^{j}(H_{3})^{k}(T_b^{(1)})^{i}(P^{(2)})^{l}{}_{i}\epsilon_{jkl}
+g_{3,2} (\mathcal B_{bb})^{j}(H_{3})^{i}(T_b^{(1)})^{k}(P^{(2)})^{l}{}_{i}\epsilon_{jkl} \nonumber\\
&+g_{6,1} (\mathcal B_{bb})^{i}(S_{\overline6})_{ij}(T_b^{(1)})^{k}(P^{(2)})^{j}{}_{k}
+g_{6,2} (\mathcal B_{bb})^{k}(S_{\overline6})_{ij}(T_b^{(1)})^{i}(P^{(2)})^{j}{}_{k} \nonumber\\
&+g_{15,1} (\mathcal B_{bb})^{k}(H_{15})^{lj}{}_{i}(T_b^{(1)})^{m}(P^{(2)})^{i}{}_{j}\epsilon_{klm}
+g_{15,2} (\mathcal B_{bb})^{k}(H_{15})^{lj}{}_{i}(T_b^{(1)})^{i}(P^{(2)})^{m}{}_{j}\epsilon_{klm} .
\label{eq:benchmark-bb-agent}
\end{align}
In the same field notation, Eq.\,(76) of
Ref.\,\cite{Wang:2017azm} uses the two-index form $(T_b)_{ij}$ and
reads
\begin{equation}
\begin{aligned}
\mathcal H_{2,\mathrm{ref}}={}&
c_1 (\mathcal B_{bb})^i(T_b)_{ij}P^j{}_l(H_3)^l
+c_2 (\mathcal B_{bb})^i(T_b)_{jl}P^j{}_i(H_3)^l + c_3 (\mathcal B_{bb})^i(T_b)_{ij}P^k{}_l(H_{\overline6})^{jl}{}_k + c_4 (\mathcal B_{bb})^i(T_b)_{jl}P^k{}_i(H_{\overline6})^{jl}{}_k\\
&+c_5 (\mathcal B_{bb})^i(T_b)_{jk}P^k{}_l(H_{\overline6})^{jl}{}_i + c_6 (\mathcal B_{bb})^i(T_b)_{ij}P^k{}_l(H_{15})^{jl}{}_k + c_7 (\mathcal B_{bb})^i(T_b)_{jk}P^k{}_l(H_{15})^{jl}{}_i.
\end{aligned}
\label{eq:benchmark-bb-reference}
\end{equation}
The three tensor structures multiplying $c_3$, $c_4$, and $c_5$ are linearly dependent, so only two are independent,
\begin{equation}
2(\mathcal B_{bb})^i(T_b)_{ij}P^k{}_l(H_{\overline6})^{jl}{}_k + (\mathcal B_{bb})^i(T_b)_{jl}P^k{}_i(H_{\overline6})^{jl}{}_k + 2 (\mathcal B_{bb})^i(T_b)_{jk}P^k{}_l(H_{\overline6})^{jl}{}_i = 0 .
\label{eq:benchmark-bb-redundancy}
\end{equation}
The seven reference terms therefore span six independent directions. Their coordinates in Eq.\,\eqref{eq:benchmark-bb-agent} are
\begin{align}
g_{3,1} = -c_{2} ,\qquad&
g_{3,2} = -c_{1}+c_{2}\\
g_{6,1} = c_{3}-c_{5} ,\qquad&
g_{6,2} = -c_{3}+2\,c_{4}\\
g_{15,1} = c_{6}-c_{7} ,\qquad&
g_{15,2} = c_{7}.
\label{eq:benchmark-bb-map}
\end{align}
With the outgoing tensors related by
Eq.\,\eqref{eq:appendix-tq-dual}, the parameter map gives a direct
identity of the two ordered flavor expressions,
\begin{equation}
\mathcal H_{2,\mathrm{agent}}\bigl(g\bigr)
= \mathcal H_{2,\mathrm{ref}}(c_i) .
\label{eq:benchmark-bb-equality}
\end{equation}

\subsection{\texorpdfstring{$\mathcal B_{cc}\to T_{c\overline3} P_8 P_8$}{Doubly charmed to singly charmed antitriplet and two mesons}}
\label{sec:benchmark-cc}

We use $(T_c)_{ij}$ and $(T_c)^a$ as in
Eq.\,\eqref{eq:appendix-tq-dual}. The leading charm transitions in
Ref.\,\cite{Shi:2017dto} give the $\overline{\mathbf6}$ and $\mathbf{15}$
contributions in this benchmark.

The hadron-level Hamiltonian given by the agent is
\begin{align}
\mathcal H_{3,\mathrm{agent}}={}
&g^{(+)}_{6,1} \mathsf S_{2,3}\!\left[(\mathcal B_{cc})^{i}(S_{\overline6})_{ij}(T_c^{(1)})^{j}(P^{(2)})^{l}{}_{k}(P^{(3)})^{k}{}_{l}\right] \nonumber\\
&+g^{(+)}_{6,2} \mathsf S_{2,3}\!\left[(\mathcal B_{cc})^{i}(S_{\overline6})_{ij}(T_c^{(1)})^{l}(P^{(2)})^{j}{}_{k}(P^{(3)})^{k}{}_{l}\right] \nonumber\\
&+g^{(+)}_{6,3} \mathsf S_{2,3}\!\left[(\mathcal B_{cc})^{l}(S_{\overline6})_{ij}(T_c^{(1)})^{i}(P^{(2)})^{j}{}_{k}(P^{(3)})^{k}{}_{l}\right] \nonumber\\
&+g^{(+)}_{6,4} \mathsf S_{2,3}\!\left[(\mathcal B_{cc})^{k}(S_{\overline6})_{ij}(T_c^{(1)})^{l}(P^{(2)})^{i}{}_{k}(P^{(3)})^{j}{}_{l}\right] \nonumber\\
&+g^{(+)}_{15,1} \mathsf S_{2,3}\!\left[(\mathcal B_{cc})^{l}(H_{15})^{mk}{}_{i}(T_c^{(1)})^{n}(P^{(2)})^{i}{}_{j}(P^{(3)})^{j}{}_{k}\epsilon_{lmn}\right] \nonumber\\
&+g^{(+)}_{15,2} \mathsf S_{2,3}\!\left[(\mathcal B_{cc})^{l}(H_{15})^{mk}{}_{i}(T_c^{(1)})^{i}(P^{(2)})^{n}{}_{j}(P^{(3)})^{j}{}_{k}\epsilon_{lmn}\right] \nonumber\\
&+g^{(+)}_{15,3} \mathsf S_{2,3}\!\left[(\mathcal B_{cc})^{l}(H_{15})^{mj}{}_{i}(T_c^{(1)})^{k}(P^{(2)})^{n}{}_{j}(P^{(3)})^{i}{}_{k}\epsilon_{lmn}\right] \nonumber\\
&+g^{(+)}_{15,4} \mathsf S_{2,3}\!\left[(\mathcal B_{cc})^{l}(H_{15})^{jk}{}_{i}(T_c^{(1)})^{m}(P^{(2)})^{n}{}_{j}(P^{(3)})^{i}{}_{k}\epsilon_{lmn}\right] ,
\label{eq:benchmark-cc-agent}
\end{align}
The literature expression, Eq.\,(17) of Ref.\,\cite{Shi:2017dto}, is
\begin{align}
\mathcal H_{3,\mathrm{ref}}={}&
b_1 (\mathcal B_{cc})^i(T_c)_{ij}P^j{}_kP^m{}_l(H_{\overline6})^{kl}{}_m
+b_2 (\mathcal B_{cc})^i(T_c)_{jk}P^j{}_iP^m{}_l(H_{\overline6})^{kl}{}_m\nonumber\\
&+b_3 (\mathcal B_{cc})^i(T_c)_{lm}P^j{}_iP^k{}_j(H_{\overline6})^{lm}{}_k
+b_4 (\mathcal B_{cc})^i(T_c)_{lm}P^j{}_iP^m{}_k(H_{\overline6})^{kl}{}_j\nonumber\\
&+b_5 (\mathcal B_{cc})^i(T_c)_{jk}P^l{}_mP^m{}_l(H_{\overline6})^{jk}{}_i
+b_6 (\mathcal B_{cc})^i(T_c)_{jl}P^l{}_mP^m{}_k(H_{\overline6})^{jk}{}_i\nonumber\\
&+b_7 (\mathcal B_{cc})^i(T_c)_{lm}P^l{}_jP^m{}_k(H_{\overline6})^{jk}{}_i
+b_8 (\mathcal B_{cc})^i(T_c)_{ij}P^j{}_kP^l{}_m(H_{15})^{km}{}_l\nonumber\\
&+b_9 (\mathcal B_{cc})^i(T_c)_{ij}P^l{}_mP^m{}_k(H_{15})^{jk}{}_l
+b_{10} (\mathcal B_{cc})^i(T_c)_{jk}P^j{}_iP^m{}_l(H_{15})^{kl}{}_m\nonumber\\
&+b_{11} (\mathcal B_{cc})^i(T_c)_{lm}P^j{}_iP^m{}_k(H_{15})^{kl}{}_j
+b_{12} (\mathcal B_{cc})^i(T_c)_{jl}P^l{}_mP^m{}_k(H_{15})^{jk}{}_i\nonumber\\
&+\overline b_1 (\mathcal B_{cc})^i(T_c)_{ij}P^l{}_mP^m{}_k(H_{\overline6})^{jk}{}_l.
\label{eq:benchmark-cc-reference}
\end{align}
After applying $\mathsf S_{2,3}$, the contraction multiplying
$\bar b_1$ is the negative of the one multiplying $b_1$. With the
common Cabibbo factors stripped, the normalization of Tables~6
and~7 of Ref.\,\cite{Shi:2017dto} gives the parameter map
\begin{align}
g^{(+)}_{6,1} = 4\,b_{5}+2\,b_{6}-2\,b_{7} ,\qquad&
g^{(+)}_{6,2} = -2\,b_{1}-2\,b_{6}+4\,b_{7}+2\,\bar b_1 \\
g^{(+)}_{6,3} = 2\,b_{1}-2\,b_{2}+4\,b_{3}-2\,\bar b_1 ,\qquad&
g^{(+)}_{6,4} = 2\,b_{2}+2\,b_{4}\\
g^{(+)}_{15,1} = 2\,b_{9}+2\,b_{10}-2\,b_{11}-2\,b_{12} ,\qquad&
g^{(+)}_{15,2} = -2\,b_{10}+2\,b_{12} \\
g^{(+)}_{15,3} = -2\,b_{10}+2\,b_{11} ,\qquad&
g^{(+)}_{15,4} = -2\,b_{8}+2\,b_{10}-2\,b_{11} .
\label{eq:benchmark-cc-map}
\end{align}
In this normalization,
\begin{equation}
\mathcal H_{3,\mathrm{agent}}\bigl(g^{(+)}\bigr)
= 2\mathsf S_{2,3} \mathcal H_{3,\mathrm{ref}}(b_i).
\label{eq:benchmark-cc-equality}
\end{equation}
For an identity in the averaged tensor normalization, the
right-hand sides of the map are divided by two. The projected
reference and agent bases both span four directions in each of
$\overline{\mathbf6}$ and $\mathbf{15}$.

\subsection{\texorpdfstring{$\mathcal B_{cc}\to B_8D_{\overline3} P_8 P_8$}{Doubly charmed to a light baryon, a charmed meson, and two light mesons}}
\label{sec:benchmark-fourfinalstates}

The outgoing light baryon octet is the mixed tensor
$(B_8)^i{}_j$. The charmed meson multiplet has components
$D_i=(D^0,D^+,D_s^+)$ and its outgoing dual enters the contractions
as $\overline D^{\,i}$. In the reference notation $T_{cc}$ denotes
$\mathcal B_{cc}$ and $T_8$ denotes the octet written as $B_8$.
The two light mesons occupy slots $P^{(3)}$ and $P^{(4)}$.

The hadron-level Hamiltonian given by the agent is
\begin{align}
\mathcal H_{4,\mathrm{agent}}={}
&g^{(+)}_{6,1} \mathsf S_{3,4}\!\left[(\mathcal B_{cc})^{i}(S_{\overline6}){}_{ij}(B_8^{(1)})^{j}{}_{k}(\overline D^{(2)})^{k}(P^{(3)})^{m}{}_{l}(P^{(4)})^{l}{}_{m}\right] \nonumber\\
&+g^{(+)}_{6,2} \mathsf S_{3,4}\!\left[(\mathcal B_{cc})^{i}(S_{\overline6}){}_{ij}(B_8^{(1)})^{j}{}_{k}(\overline D^{(2)})^{m}(P^{(3)})^{k}{}_{l}(P^{(4)})^{l}{}_{m}\right] \nonumber\\
&+g^{(+)}_{6,3} \mathsf S_{3,4}\!\left[(\mathcal B_{cc})^{i}(S_{\overline6}){}_{ij}(B_8^{(1)})^{m}{}_{k}(\overline D^{(2)})^{j}(P^{(3)})^{k}{}_{l}(P^{(4)})^{l}{}_{m}\right] \nonumber\\
&+g^{(+)}_{6,4} \mathsf S_{3,4}\!\left[(\mathcal B_{cc})^{i}(S_{\overline6}){}_{ij}(B_8^{(1)})^{m}{}_{k}(\overline D^{(2)})^{k}(P^{(3)})^{j}{}_{l}(P^{(4)})^{l}{}_{m}\right] \nonumber\\
&+g^{(+)}_{6,5} \mathsf S_{3,4}\!\left[(\mathcal B_{cc})^{i}(S_{\overline6}){}_{ij}(B_8^{(1)})^{l}{}_{k}(\overline D^{(2)})^{m}(P^{(3)})^{j}{}_{l}(P^{(4)})^{k}{}_{m}\right] \nonumber\\
&+g^{(+)}_{6,6} \mathsf S_{3,4}\!\left[(\mathcal B_{cc})^{k}(S_{\overline6}){}_{ij}(B_8^{(1)})^{i}{}_{k}(\overline D^{(2)})^{j}(P^{(3)})^{m}{}_{l}(P^{(4)})^{l}{}_{m}\right] \nonumber\\
&+g^{(+)}_{6,7} \mathsf S_{3,4}\!\left[(\mathcal B_{cc})^{m}(S_{\overline6}){}_{ij}(B_8^{(1)})^{i}{}_{k}(\overline D^{(2)})^{j}(P^{(3)})^{k}{}_{l}(P^{(4)})^{l}{}_{m}\right] \nonumber\\
&+g^{(+)}_{6,8} \mathsf S_{3,4}\!\left[(\mathcal B_{cc})^{k}(S_{\overline6}){}_{ij}(B_8^{(1)})^{i}{}_{k}(\overline D^{(2)})^{m}(P^{(3)})^{j}{}_{l}(P^{(4)})^{l}{}_{m}\right] \nonumber\\
&+g^{(+)}_{6,9} \mathsf S_{3,4}\!\left[(\mathcal B_{cc})^{m}(S_{\overline6}){}_{ij}(B_8^{(1)})^{i}{}_{k}(\overline D^{(2)})^{k}(P^{(3)})^{j}{}_{l}(P^{(4)})^{l}{}_{m}\right] \nonumber\\
&+g^{(+)}_{6,10} \mathsf S_{3,4}\!\left[(\mathcal B_{cc})^{l}(S_{\overline6}){}_{ij}(B_8^{(1)})^{i}{}_{k}(\overline D^{(2)})^{m}(P^{(3)})^{j}{}_{l}(P^{(4)})^{k}{}_{m}\right] \nonumber\\
&+g^{(+)}_{6,11} \mathsf S_{3,4}\!\left[(\mathcal B_{cc})^{k}(S_{\overline6}){}_{ij}(B_8^{(1)})^{m}{}_{k}(\overline D^{(2)})^{i}(P^{(3)})^{j}{}_{l}(P^{(4)})^{l}{}_{m}\right] \nonumber\\
&+g^{(+)}_{6,12} \mathsf S_{3,4}\!\left[(\mathcal B_{cc})^{l}(S_{\overline6}){}_{ij}(B_8^{(1)})^{m}{}_{k}(\overline D^{(2)})^{i}(P^{(3)})^{j}{}_{l}(P^{(4)})^{k}{}_{m}\right] \nonumber\\
&+g^{(+)}_{6,13} \mathsf S_{3,4}\!\left[(\mathcal B_{cc})^{k}(S_{\overline6}){}_{ij}(B_8^{(1)})^{l}{}_{k}(\overline D^{(2)})^{m}(P^{(3)})^{i}{}_{l}(P^{(4)})^{j}{}_{m}\right] \nonumber\\
&+g^{(+)}_{6,14} \mathsf S_{3,4}\!\left[(\mathcal B_{cc})^{l}(S_{\overline6}){}_{ij}(B_8^{(1)})^{m}{}_{k}(\overline D^{(2)})^{k}(P^{(3)})^{i}{}_{l}(P^{(4)})^{j}{}_{m}\right] \nonumber\\
&+g^{(+)}_{15,1} \mathsf S_{3,4}\!\left[(\mathcal B_{cc})^{m}(H_{15})^{nj}{}_{i}(B_8^{(1)})^{p}{}_{j}(\overline D^{(2)})^{i}(P^{(3)})^{l}{}_{k}(P^{(4)})^{k}{}_{l}\epsilon_{mnp}\right] \nonumber\\
&+g^{(+)}_{15,2} \mathsf S_{3,4}\!\left[(\mathcal B_{cc})^{m}(H_{15})^{nl}{}_{i}(B_8^{(1)})^{p}{}_{j}(\overline D^{(2)})^{i}(P^{(3)})^{j}{}_{k}(P^{(4)})^{k}{}_{l}\epsilon_{mnp}\right] \nonumber\\
&+g^{(+)}_{15,3} \mathsf S_{3,4}\!\left[(\mathcal B_{cc})^{m}(H_{15})^{nj}{}_{i}(B_8^{(1)})^{p}{}_{j}(\overline D^{(2)})^{l}(P^{(3)})^{i}{}_{k}(P^{(4)})^{k}{}_{l}\epsilon_{mnp}\right] \nonumber\\
&+g^{(+)}_{15,4} \mathsf S_{3,4}\!\left[(\mathcal B_{cc})^{m}(H_{15})^{nl}{}_{i}(B_8^{(1)})^{p}{}_{j}(\overline D^{(2)})^{j}(P^{(3)})^{i}{}_{k}(P^{(4)})^{k}{}_{l}\epsilon_{mnp}\right] \nonumber\\
&+g^{(+)}_{15,5} \mathsf S_{3,4}\!\left[(\mathcal B_{cc})^{m}(H_{15})^{nk}{}_{i}(B_8^{(1)})^{p}{}_{j}(\overline D^{(2)})^{l}(P^{(3)})^{i}{}_{k}(P^{(4)})^{j}{}_{l}\epsilon_{mnp}\right] \nonumber\\
&+g^{(+)}_{15,6} \mathsf S_{3,4}\!\left[(\mathcal B_{cc})^{m}(H_{15})^{nj}{}_{i}(B_8^{(1)})^{i}{}_{j}(\overline D^{(2)})^{p}(P^{(3)})^{l}{}_{k}(P^{(4)})^{k}{}_{l}\epsilon_{mnp}\right] \nonumber\\
&+g^{(+)}_{15,7} \mathsf S_{3,4}\!\left[(\mathcal B_{cc})^{m}(H_{15})^{nl}{}_{i}(B_8^{(1)})^{i}{}_{j}(\overline D^{(2)})^{p}(P^{(3)})^{j}{}_{k}(P^{(4)})^{k}{}_{l}\epsilon_{mnp}\right] \nonumber\\
&+g^{(+)}_{15,8} \mathsf S_{3,4}\!\left[(\mathcal B_{cc})^{m}(H_{15})^{nj}{}_{i}(B_8^{(1)})^{l}{}_{j}(\overline D^{(2)})^{p}(P^{(3)})^{i}{}_{k}(P^{(4)})^{k}{}_{l}\epsilon_{mnp}\right] \nonumber\\
&+g^{(+)}_{15,9} \mathsf S_{3,4}\!\left[(\mathcal B_{cc})^{m}(H_{15})^{nk}{}_{i}(B_8^{(1)})^{l}{}_{j}(\overline D^{(2)})^{p}(P^{(3)})^{i}{}_{k}(P^{(4)})^{j}{}_{l}\epsilon_{mnp}\right] \nonumber\\
&+g^{(+)}_{15,10} \mathsf S_{3,4}\!\left[(\mathcal B_{cc})^{m}(H_{15})^{nj}{}_{i}(B_8^{(1)})^{i}{}_{j}(\overline D^{(2)})^{l}(P^{(3)})^{p}{}_{k}(P^{(4)})^{k}{}_{l}\epsilon_{mnp}\right] \nonumber\\
&+g^{(+)}_{15,11} \mathsf S_{3,4}\!\left[(\mathcal B_{cc})^{m}(H_{15})^{nl}{}_{i}(B_8^{(1)})^{i}{}_{j}(\overline D^{(2)})^{j}(P^{(3)})^{p}{}_{k}(P^{(4)})^{k}{}_{l}\epsilon_{mnp}\right] \nonumber\\
&+g^{(+)}_{15,12} \mathsf S_{3,4}\!\left[(\mathcal B_{cc})^{m}(H_{15})^{nk}{}_{i}(B_8^{(1)})^{i}{}_{j}(\overline D^{(2)})^{l}(P^{(3)})^{p}{}_{k}(P^{(4)})^{j}{}_{l}\epsilon_{mnp}\right] \nonumber\\
&+g^{(+)}_{15,13} \mathsf S_{3,4}\!\left[(\mathcal B_{cc})^{m}(H_{15})^{nk}{}_{i}(B_8^{(1)})^{l}{}_{j}(\overline D^{(2)})^{i}(P^{(3)})^{p}{}_{k}(P^{(4)})^{j}{}_{l}\epsilon_{mnp}\right] \nonumber\\
&+g^{(+)}_{15,14} \mathsf S_{3,4}\!\left[(\mathcal B_{cc})^{m}(H_{15})^{nj}{}_{i}(B_8^{(1)})^{k}{}_{j}(\overline D^{(2)})^{l}(P^{(3)})^{p}{}_{k}(P^{(4)})^{i}{}_{l}\epsilon_{mnp}\right] \nonumber\\
&+g^{(+)}_{15,15} \mathsf S_{3,4}\!\left[(\mathcal B_{cc})^{m}(H_{15})^{nk}{}_{i}(B_8^{(1)})^{l}{}_{j}(\overline D^{(2)})^{j}(P^{(3)})^{p}{}_{k}(P^{(4)})^{i}{}_{l}\epsilon_{mnp}\right] \nonumber\\
&+g^{(+)}_{15,16} \mathsf S_{3,4}\!\left[(\mathcal B_{cc})^{m}(H_{15})^{jl}{}_{i}(B_8^{(1)})^{n}{}_{j}(\overline D^{(2)})^{p}(P^{(3)})^{i}{}_{k}(P^{(4)})^{k}{}_{l}\epsilon_{mnp}\right] \nonumber\\
&+g^{(+)}_{15,17} \mathsf S_{3,4}\!\left[(\mathcal B_{cc})^{m}(H_{15})^{kl}{}_{i}(B_8^{(1)})^{n}{}_{j}(\overline D^{(2)})^{p}(P^{(3)})^{i}{}_{k}(P^{(4)})^{j}{}_{l}\epsilon_{mnp}\right] \nonumber\\
&+g^{(+)}_{15,18} \mathsf S_{3,4}\!\left[(\mathcal B_{cc})^{m}(H_{15})^{jl}{}_{i}(B_8^{(1)})^{n}{}_{j}(\overline D^{(2)})^{i}(P^{(3)})^{p}{}_{k}(P^{(4)})^{k}{}_{l}\epsilon_{mnp}\right] \nonumber\\
&+g^{(+)}_{15,19} \mathsf S_{3,4}\!\left[(\mathcal B_{cc})^{m}(H_{15})^{kl}{}_{i}(B_8^{(1)})^{n}{}_{j}(\overline D^{(2)})^{i}(P^{(3)})^{p}{}_{k}(P^{(4)})^{j}{}_{l}\epsilon_{mnp}\right] \nonumber\\
&+g^{(+)}_{15,20} \mathsf S_{3,4}\!\left[(\mathcal B_{cc})^{m}(H_{15})^{jk}{}_{i}(B_8^{(1)})^{n}{}_{j}(\overline D^{(2)})^{l}(P^{(3)})^{p}{}_{k}(P^{(4)})^{i}{}_{l}\epsilon_{mnp}\right] \nonumber\\
&+g^{(+)}_{15,21} \mathsf S_{3,4}\!\left[(\mathcal B_{cc})^{m}(H_{15})^{kl}{}_{i}(B_8^{(1)})^{n}{}_{j}(\overline D^{(2)})^{j}(P^{(3)})^{p}{}_{k}(P^{(4)})^{i}{}_{l}\epsilon_{mnp}\right] ,
\label{eq:benchmark-fourbody-agent}
\end{align}

For comparison, Eq.\,(10) of Ref.\,\cite{Li:2021rfj}
is
\begin{align}
\mathcal H_{4,\mathrm{ref}}={}&c_1  (T_{cc})^i  \epsilon_{ijk} (T_8)^{k}_{l}  \overline D^j   P^{l}_{m}  P^{r}_{n}  (H_{\overline6})^{mn}_{r}+c_2  (T_{cc})^i  \epsilon_{ijk} (T_8)^{k}_{l}  \overline D^j   P^{n}_{r}  P^{r}_{m}  (H_{\overline6})^{lm}_{n}\nonumber\\
&+c_3  (T_{cc})^i  \epsilon_{ijk} (T_8)^{k}_{l}  \overline D^l   P^{j}_{m}  P^{r}_{n}  (H_{\overline6})^{mn}_{r}+c_4  (T_{cc})^i  \epsilon_{ijk} (T_8)^{k}_{l}  \overline D^m   P^{j}_{n}  P^{l}_{r}  (H_{\overline6})^{nr}_{m}\nonumber\\
&+c_5  (T_{cc})^i  \epsilon_{ijk} (T_8)^{k}_{l}  \overline D^n   P^{j}_{m}  P^{r}_{n}  (H_{\overline6})^{lm}_{r}+c_6  (T_{cc})^i  \epsilon_{ijk} (T_8)^{k}_{l}  \overline D^l   P^{m}_{n}  P^{n}_{r}  (H_{\overline6})^{jr}_{m}\nonumber\\
&+c_7  (T_{cc})^i  \epsilon_{ijk} (T_8)^{k}_{l}  \overline D^l   P^{m}_{n}  P^{r}_{m}  (H_{\overline6})^{jn}_{r}+c_8  (T_{cc})^i  \epsilon_{ijk} (T_8)^{k}_{l}  \overline D^m   P^{l}_{m}  P^{n}_{r}  (H_{\overline6})^{jr}_{n}\nonumber\\
&+c_9  (T_{cc})^i  \epsilon_{ijk} (T_8)^{k}_{l}  \overline D^n   P^{l}_{m}  P^{m}_{r}  (H_{\overline6})^{jr}_{n}+c_{10}  (T_{cc})^i  \epsilon_{ijk} (T_8)^{k}_{l}  \overline D^r   P^{l}_{m}  P^{n}_{r}  (H_{\overline6})^{jm}_{n}\nonumber\\
&+c_{11}  (T_{cc})^i  \epsilon_{ijk} (T_8)^{k}_{l}  \overline D^m   P^{n}_{r}  P^{r}_{n}  (H_{\overline6})^{jl}_{m}+c_{12}  (T_{cc})^i  \epsilon_{ijk} (T_8)^{k}_{l}  \overline D^n   P^{m}_{r}  P^{r}_{n}  (H_{\overline6})^{jl}_{m}\nonumber\\
&+c_{13}  (T_{cc})^l  \epsilon_{ijk} (T_8)^{k}_{l}  \overline D^i   P^{j}_{m}  P^{r}_{n}  (H_{\overline6})^{mn}_{r}+c_{14}  (T_{cc})^r  \epsilon_{ijk} (T_8)^{k}_{l}  \overline D^i   P^{j}_{m}  P^{l}_{n}  (H_{\overline6})^{mn}_{r}\nonumber\\
&+c_{15}  (T_{cc})^n  \epsilon_{ijk} (T_8)^{k}_{l}  \overline D^i   P^{j}_{r}  P^{r}_{m}  (H_{\overline6})^{lm}_{n}+c_{16}  (T_{cc})^r  \epsilon_{ijk} (T_8)^{k}_{l}  \overline D^i   P^{j}_{r}  P^{n}_{m}  (H_{\overline6})^{lm}_{n}\nonumber\\
&+c_{17}  (T_{cc})^r  \epsilon_{ijk} (T_8)^{k}_{l}  \overline D^i   P^{j}_{m}  P^{n}_{r}  (H_{\overline6})^{lm}_{n}+c_{18}  (T_{cc})^l  \epsilon_{ijk} (T_8)^{k}_{l}  \overline D^i   P^{r}_{m}  P^{n}_{r}  (H_{\overline6})^{jm}_{n}\nonumber\\
&+c_{19}  (T_{cc})^n  \epsilon_{ijk} (T_8)^{k}_{l}  \overline D^i   P^{l}_{r}  P^{r}_{m}  (H_{\overline6})^{jm}_{n}+c_{20}  (T_{cc})^r  \epsilon_{ijk} (T_8)^{k}_{l}  \overline D^i   P^{l}_{r}  P^{n}_{m}  (H_{\overline6})^{jm}_{n}\nonumber\\
&+c_{21}  (T_{cc})^r  \epsilon_{ijk} (T_8)^{k}_{l}  \overline D^i   P^{l}_{m}  P^{n}_{r}  (H_{\overline6})^{jm}_{n}+c_{22}  (T_{cc})^m  \epsilon_{ijk} (T_8)^{k}_{l}  \overline D^i   P^{n}_{r}  P^{r}_{n}  (H_{\overline6})^{jl}_{m}\nonumber\\
&+c_{23}  (T_{cc})^r  \epsilon_{ijk} (T_8)^{k}_{l}  \overline D^i   P^{n}_{r}  P^{m}_{n}  (H_{\overline6})^{jl}_{m}+c_{24}  (T_{cc})^l  \epsilon_{ijk} (T_8)^{k}_{l}  \overline D^r   P^{i}_{m}  P^{j}_{n}  (H_{\overline6})^{mn}_{r}\nonumber\\
&+c_{25}  (T_{cc})^r  \epsilon_{ijk} (T_8)^{k}_{l}  \overline D^l   P^{i}_{m}  P^{j}_{n}  (H_{\overline6})^{mn}_{r}+c_{26}  (T_{cc})^n  \epsilon_{ijk} (T_8)^{k}_{l}  \overline D^r   P^{i}_{r}  P^{j}_{m}  (H_{\overline6})^{lm}_{n}\nonumber\\
&+c_{27}  (T_{cc})^r  \epsilon_{ijk} (T_8)^{k}_{l}  \overline D^n   P^{i}_{r}  P^{j}_{m}  (H_{\overline6})^{lm}_{n}+c_{28}  (T_{cc})^l  \epsilon_{ijk} (T_8)^{k}_{l}  \overline D^n   P^{i}_{r}  P^{r}_{m}  (H_{\overline6})^{jm}_{n}\nonumber\\
&+c_{29}  (T_{cc})^l  \epsilon_{ijk} (T_8)^{k}_{l}  \overline D^r   P^{i}_{r}  P^{n}_{m}  (H_{\overline6})^{jm}_{n}+c_{30}  (T_{cc})^l  \epsilon_{ijk} (T_8)^{k}_{l}  \overline D^r   P^{i}_{m}  P^{n}_{r}  (H_{\overline6})^{jm}_{n}\nonumber\\
&+c_{31}  (T_{cc})^n  \epsilon_{ijk} (T_8)^{k}_{l}  \overline D^l   P^{i}_{r}  P^{r}_{m}  (H_{\overline6})^{jm}_{n}+c_{32}  (T_{cc})^r  \epsilon_{ijk} (T_8)^{k}_{l}  \overline D^l   P^{i}_{r}  P^{n}_{m}  (H_{\overline6})^{jm}_{n}\nonumber\\
&+c_{33}  (T_{cc})^r  \epsilon_{ijk} (T_8)^{k}_{l}  \overline D^l   P^{i}_{m}  P^{n}_{r}  (H_{\overline6})^{jm}_{n}+c_{34}  (T_{cc})^n  \epsilon_{ijk} (T_8)^{k}_{l}  \overline D^r   P^{i}_{r}  P^{l}_{m}  (H_{\overline6})^{jm}_{n}\nonumber\\
&+c_{35}  (T_{cc})^n  \epsilon_{ijk} (T_8)^{k}_{l}  \overline D^r   P^{i}_{m}  P^{l}_{r}  (H_{\overline6})^{jm}_{n}+c_{36}  (T_{cc})^r  \epsilon_{ijk} (T_8)^{k}_{l}  \overline D^n   P^{i}_{m}  P^{l}_{r}  (H_{\overline6})^{jm}_{n}\nonumber\\
&+c_{37}  (T_{cc})^r  \epsilon_{ijk} (T_8)^{k}_{l}  \overline D^n   P^{i}_{r}  P^{l}_{m}  (H_{\overline6})^{jm}_{n}+c_{38}  (T_{cc})^m  \epsilon_{ijk} (T_8)^{k}_{l}  \overline D^n   P^{i}_{m}  P^{r}_{n}  (H_{\overline6})^{jl}_{r}\nonumber\\
&+c_{39}  (T_{cc})^m  \epsilon_{ijk} (T_8)^{k}_{l}  \overline D^n   P^{i}_{n}  P^{r}_{m}  (H_{\overline6})^{jl}_{r}+c_{40}  (T_{cc})^m  \epsilon_{ijk} (T_8)^{k}_{l}  \overline D^n   P^{i}_{r}  P^{r}_{m}  (H_{\overline6})^{jl}_{n}\nonumber\\
&+c_{41}  (T_{cc})^m  \epsilon_{ijk} (T_8)^{k}_{l}  \overline D^n   P^{i}_{r}  P^{r}_{n}  (H_{\overline6})^{jl}_{m}+c_{42}  (T_{cc})^l  \epsilon_{ijk} (T_8)^{k}_{l}  \overline D^m   P^{n}_{m}  P^{r}_{n}  (H_{\overline6})^{ij}_{r}\nonumber\\
&+c_{43}  (T_{cc})^l  \epsilon_{ijk} (T_8)^{k}_{l}  \overline D^m   P^{n}_{r}  P^{r}_{n}  (H_{\overline6})^{ij}_{m}+c_{44}  (T_{cc})^m  \epsilon_{ijk} (T_8)^{k}_{l}  \overline D^l   P^{n}_{m}  P^{r}_{n}  (H_{\overline6})^{ij}_{r}\nonumber\\
&+c_{45}  (T_{cc})^m  \epsilon_{ijk} (T_8)^{k}_{l}  \overline D^l   P^{r}_{n}  P^{n}_{r}  (H_{\overline6})^{ij}_{m}+c_{46}  (T_{cc})^m  \epsilon_{ijk} (T_8)^{k}_{l}  \overline D^n   P^{l}_{m}  P^{r}_{n}  (H_{\overline6})^{ij}_{r}\nonumber\\
&+c_{47}  (T_{cc})^m  \epsilon_{ijk} (T_8)^{k}_{l}  \overline D^n   P^{l}_{r}  P^{r}_{m}  (H_{\overline6})^{ij}_{n}+c_{48}  (T_{cc})^m  \epsilon_{ijk} (T_8)^{k}_{l}  \overline D^n   P^{l}_{n}  P^{r}_{m}  (H_{\overline6})^{ij}_{r}\nonumber\\
&+\Big( H_{\overline6}\to H_{15}, c_j\to d_j \Big).
\label{eq:benchmark-fourbody-reference}
\end{align}

The $\mathbf{15}$ part follows by replacing
$H_{\overline6}\to H_{15}$ and $c_j\to d_j$ in
Eq.\,\eqref{eq:benchmark-fourbody-reference}. Applying the same
averaged projector $\mathsf S_{3,4}$ to the reference and agent
tensors gives the parameter map
\begin{align}
g^{(+)}_{6,1} &= \frac{1}{2}\,c_{14}+c_{15}+\frac{1}{2}\,c_{16}+\frac{1}{2}\,c_{20}-c_{22}-c_{25}-\frac{1}{2}\,c_{26}-c_{31}-\frac{1}{2}\,c_{34}+\frac{1}{2}\,c_{38}+2\,c_{45}-c_{46} \nonumber\\
g^{(+)}_{6,2} &= -c_{15}-c_{16}-c_{19}-c_{20}-c_{38}-c_{41}+2\,c_{46} \nonumber\\
g^{(+)}_{6,3} &= -c_{5}+c_{9}-c_{10}+c_{15}+c_{16}+c_{19}+c_{20}-c_{26}-c_{27}-c_{34}+c_{36} \nonumber\\
g^{(+)}_{6,4} &= -c_{1}+c_{2}-c_{3}+c_{5}+c_{6}+c_{7}+c_{10}-c_{14}-c_{15}+2\,c_{25}+c_{26}+c_{31}+c_{34} \nonumber\\
g^{(+)}_{6,5} &= c_{5}+c_{8}+c_{10}+c_{34}+c_{35} \nonumber\\
g^{(+)}_{6,6} &= \frac{1}{2}\,c_{4}-\frac{1}{2}\,c_{5}-\frac{1}{2}\,c_{10}-c_{11}-c_{24}-\frac{1}{2}\,c_{27}-c_{28}+\frac{1}{2}\,c_{36}-\frac{1}{2}\,c_{38}+2\,c_{43}+c_{46} \nonumber\\
g^{(+)}_{6,7} &= c_{5}-c_{9}+c_{10}-c_{36}-c_{37}+c_{38}-c_{40}-2\,c_{46}+2\,c_{47} \nonumber\\
g^{(+)}_{6,8} &= -c_{1}+c_{2}+c_{5}+c_{10}-c_{12}+c_{13}+c_{16}-c_{18}+c_{20}-c_{29}+c_{38}+2\,c_{42}-2\,c_{46} \nonumber\\
g^{(+)}_{6,9} &= c_{1}-c_{2}+c_{3}-c_{5}-c_{6}-c_{7}-c_{10}-c_{20}-c_{23}-c_{32}-c_{38}+2\,c_{44}+2\,c_{46} \nonumber\\
g^{(+)}_{6,10} &= -c_{5}-c_{8}-c_{10}-c_{16}-c_{17}-c_{20}-c_{21}-c_{38}-c_{39}+2\,c_{46}+2\,c_{48} \nonumber\\
g^{(+)}_{6,11} &= c_{1}-c_{2}-c_{4}-c_{13}-c_{16}+c_{18}-c_{20}+2\,c_{24}+c_{27}+c_{28}-c_{36} \nonumber\\
g^{(+)}_{6,12} &= c_{16}+c_{17}+c_{20}+c_{21}+c_{36}+c_{37} \nonumber\\
g^{(+)}_{6,13} &= -c_{5}+c_{29}+c_{30} \nonumber\\
g^{(+)}_{6,14} &= -c_{16}-c_{17}+c_{32}+c_{33}\nonumber\\
g^{(+)}_{15,1} &= \frac{1}{2}\,d_{10}+d_{11}+\frac{1}{2}\,d_{17}+\frac{1}{2}\,d_{21}+d_{22}+\frac{1}{2}\,d_{26}+\frac{1}{2}\,d_{27}+\frac{1}{2}\,d_{29}+\frac{1}{2}\,d_{30}+\frac{1}{2}\,d_{34}+\frac{1}{2}\,d_{37} \nonumber\\
g^{(+)}_{15,2} &= d_{9}-d_{10}+d_{14}+d_{15}-d_{17}+d_{19}-d_{21}-d_{26}-d_{27}+d_{28}-d_{30}-d_{34}+d_{36}+d_{39}+d_{40} \nonumber\\
g^{(+)}_{15,3} &= -d_{10}+d_{12}-d_{17}-d_{21}+d_{23}-d_{26}-d_{27}-d_{29}-d_{30}-d_{34}-d_{37}+d_{40}+d_{41} \nonumber\\
g^{(+)}_{15,4} &= d_{6}+d_{7}+d_{10}-d_{15}-d_{16}+d_{18}+d_{21}+d_{26}+d_{27}+d_{30}+d_{31}+d_{32}+d_{33}+d_{34}+d_{37}-d_{39}-d_{40} \nonumber\\
g^{(+)}_{15,5} &= d_{8}+d_{10}-d_{14}+d_{16}+d_{17}+d_{20}+d_{21}+d_{29}+d_{30}+d_{34}+d_{35} \nonumber\\
g^{(+)}_{15,6} &= -\frac{1}{2}\,d_{17}-\frac{1}{2}\,d_{21}-d_{22}-\frac{1}{2}\,d_{26}-d_{27}-\frac{1}{2}\,d_{34}-d_{37}+\frac{1}{2}\,d_{39}+d_{40} \nonumber\\
g^{(+)}_{15,7} &= -d_{14}-d_{15}+d_{17}-d_{19}+d_{21}+d_{26}+d_{27}+d_{34}+d_{37}-d_{39}-d_{40} \nonumber\\
g^{(+)}_{15,8} &= d_{17}+d_{21}-d_{23}+d_{27}+d_{37}-d_{40} \nonumber\\
g^{(+)}_{15,9} &= d_{14}-d_{16}-d_{17}-d_{20}-d_{21} \nonumber\\
g^{(+)}_{15,10} &= d_{26}+d_{27}+d_{34}+d_{37}-d_{40}-d_{41} \nonumber\\
g^{(+)}_{15,11} &= d_{15}+d_{16}-d_{26}-d_{27}-d_{31}-d_{32}-d_{34}-d_{37}+d_{39}+d_{40} \nonumber\\
g^{(+)}_{15,12} &= d_{14}-d_{34}-d_{35} \nonumber\\
g^{(+)}_{15,13} &= -d_{14}-d_{36}-d_{37} \nonumber\\
g^{(+)}_{15,14} &= -d_{38}-d_{39} \nonumber\\
g^{(+)}_{15,15} &= d_{16}+d_{17}-d_{32}-d_{33} \nonumber\\
g^{(+)}_{15,16} &= -d_{2}+d_{18}+d_{23}-d_{29}-d_{39} \nonumber\\
g^{(+)}_{15,17} &= -d_{1}+d_{13}+d_{16}+d_{17}+d_{20}+d_{21} \nonumber\\
g^{(+)}_{15,18} &= d_{28}+d_{29}+d_{39}+d_{40} \nonumber\\
g^{(+)}_{15,19} &= -d_{4}+d_{36}+d_{37} \nonumber\\
g^{(+)}_{15,20} &= -d_{5}+d_{29}+d_{30}+d_{38}+d_{39} \nonumber\\
g^{(+)}_{15,21} &= -d_{3}-d_{13}-d_{16}-d_{17}+d_{32}+d_{33}.
\label{eq:benchmark-fourbody-map}
\end{align}
This map gives
\begin{equation}
\mathcal H_{4,\mathrm{agent}}\bigl(g^{(+)}\bigr)
= \mathsf S_{3,4} \mathcal H_{4,\mathrm{ref}}(c_i,d_i) .
\label{eq:benchmark-fourbody-equality}
\end{equation}
The 48 terms in each reference sector span 14 and 21 independent
directions after projection for $\overline{\mathbf6}$ and $\mathbf{15}$,
respectively. These 35 directions span the complete symmetric
agent basis.

\clearpage

\section{Complete flavor-amplitude tables}
\label{sec:full-amplitude-tables}

Here we collect the complete SU(3) flavor amplitude tables referred to in Section~\ref{sec:application}, organized by initial baryon species.

\begingroup
\color{black}
\fontsize{9.2}{10.9}\selectfont
\setlength{\tabcolsep}{6pt}
\setlength{\jot}{0pt}
\setlength{\extrarowheight}{0.3pt}
\setlength{\LTleft}{0pt}
\setlength{\LTright}{0pt}
\setlength{\LTcapwidth}{\textwidth}
\setlength{\LTpre}{10pt}
\setlength{\LTpost}{10pt}
\renewcommand{\arraystretch}{1.02}
\newcommand{\flamp}[1]{\parbox[t]{0.68\textwidth}{\raggedright #1}}

\begin{longtable}{@{}l l@{}}
\caption{SU(3) amplitudes for $b\to d$ decays of $T_{b\overline3}\to B_8 P_8 P_8$.}
\label{tab:b-to-d}\\
\toprule
\textbf{Decay channel} & \textbf{Flavor amplitude}\\
\midrule
\endfirsthead
\multicolumn{2}{@{}l}{\small\textsc{Table~\thetable}\ (continued): $b\to d$ amplitudes.}\\[4pt]
\toprule
\textbf{Decay channel} & \textbf{Flavor amplitude}\\
\midrule
\endhead
\bottomrule
\endfoot
\bottomrule
\endlastfoot
\multicolumn{2}{@{}l}{\textbf{Initial state: $\Lambda_b^0$}}\\*[3pt]
$\Lambda_b^0 \to p\,\pi^0\,\pi^-$ & \flamp{$4 \sqrt{2} c_1$} \\[0.5pt]
$\Lambda_b^0 \to p\,\pi^-\,\eta_8$ & \flamp{$\sqrt{\frac{2}{3}}\,\left(a_1-a_3-b_1-b_2{}+b_6{}+3 c_1{}+3 c_2-3 c_3{}+c_7{}+c_8\right)$} \\[0.5pt]
$\Lambda_b^0 \to p\,K^0\,K^-$ & \flamp{$a_1{}+a_4-b_1-b_3{}+b_5{}+b_6-c_1{}+3 c_2-c_4{}+3 c_6-c_8$} \\[0.5pt]
$\Lambda_b^0 \to n\,\pi^+\,\pi^-$ & \flamp{$a_1{}+2 a_2{}+b_1{}+3 c_1{}+c_2$} \\[0.5pt]
$\Lambda_b^0 \to n\,\pi^0\,\pi^0$ & \flamp{$a_1{}+2 a_2{}+b_1-5 c_1{}+c_2$} \\[0.5pt]
$\Lambda_b^0 \to n\,\pi^0\,\eta_8$ & \flamp{$\frac{1}{\sqrt{3}}\,\left(-a_1{}+a_3{}+b_1{}+b_2-b_6{}+c_1{}+5 c_2-5 c_3-c_7-c_8\right)$} \\[0.5pt]
$\Lambda_b^0 \to n\,K^+\,K^-$ & \flamp{$2 a_2{}+a_5-b_4-b_5{}+2 c_2-c_5{}+3 c_6-c_9$} \\[0.5pt]
$\Lambda_b^0 \to n\,K^0\,\overline{K}^0$ & \flamp{$\begin{alignedat}{1}&a_1{}+2 a_2{}+a_4{}+a_5-b_1-b_3-b_4{}+b_6-c_1-3 c_2-c_4-c_5\\[-1pt]&-2 c_6-c_8-c_9\end{alignedat}$} \\[0.5pt]
$\Lambda_b^0 \to n\,\eta_8\,\eta_8$ & \flamp{$\frac{1}{3}\,\left(\begin{alignedat}{1}&a_1{}+6 a_2-2 a_3{}+4 a_5-3 b_1{}+6 b_2-4 b_4{}+4 b_5{}+2 b_6{}+3 c_1-3 c_2-6 c_3\\[-1pt]&-4 c_5-4 c_6{}+2 c_7{}+2 c_8-4 c_9\end{alignedat}\right)$} \\[0.5pt]
$\Lambda_b^0 \to \Sigma^+\,\pi^-\,K^0$ & \flamp{$a_3{}+a_4{}+b_2-b_3{}+b_5{}+3 c_3-c_4{}+3 c_6-c_7-2 c_8$} \\[0.5pt]
$\Lambda_b^0 \to \Sigma^0\,\pi^0\,K^0$ & \flamp{$\frac{1}{2}\,\left(\begin{alignedat}{1}&a_3{}+2 a_4{}+a_5{}+b_2-2 b_3-b_4{}+b_5-b_6-5 c_3-2 c_4-c_5{}+c_6\\[-1pt]&-c_7{}+c_8-5 c_9\end{alignedat}\right)$} \\[0.5pt]
$\Lambda_b^0 \to \Sigma^0\,\pi^-\,K^+$ & \flamp{$\frac{1}{\sqrt{2}}\,\left(a_3-a_5{}+b_2{}+b_4{}+b_5{}+b_6{}+3 c_3{}+c_5-3 c_6-c_7{}+3 c_8{}+5 c_9\right)$} \\[0.5pt]
$\Lambda_b^0 \to \Sigma^0\,K^0\,\eta_8$ & \flamp{$\frac{1}{2 \sqrt{3}}\,\left(-a_3{}+a_5{}+3 b_2-b_4{}+3 b_5-b_6-3 c_3-c_5{}+3 c_6{}+c_7{}+5 c_8-5 c_9\right)$} \\[0.5pt]
$\Lambda_b^0 \to \Sigma^-\,\pi^+\,K^0$ & \flamp{$a_4{}+a_5-b_3-b_4-b_6-c_4-c_5-2 c_6{}+3 c_8{}+3 c_9$} \\[0.5pt]
$\Lambda_b^0 \to \Sigma^-\,\pi^0\,K^+$ & \flamp{$\frac{1}{\sqrt{2}}\,\left(-a_3{}+a_5-b_2-b_4-b_5-b_6{}+5 c_3-c_5{}+3 c_6{}+c_7-3 c_8{}+3 c_9\right)$} \\[0.5pt]
$\Lambda_b^0 \to \Sigma^-\,K^+\,\eta_8$ & \flamp{$\frac{1}{\sqrt{6}}\,\left(a_3-a_5-3 b_2{}+b_4-3 b_5{}+b_6{}+3 c_3{}+c_5{}+5 c_6-c_7{}+3 c_8-3 c_9\right)$} \\[0.5pt]
$\Lambda_b^0 \to \Lambda^0\,\pi^0\,K^0$ & \flamp{$\frac{1}{2 \sqrt{3}}\,\left(\begin{alignedat}{1}&2 a_1-a_3-a_5{}+2 b_1-b_2{}+b_4{}+b_5-b_6-10 c_1-2 c_2{}+5 c_3{}+c_5\\[-1pt]&{}+5 c_6{}+c_7{}+5 c_8-3 c_9\end{alignedat}\right)$} \\[0.5pt]
$\Lambda_b^0 \to \Lambda^0\,\pi^-\,K^+$ & \flamp{$\frac{1}{\sqrt{6}}\,\left(\begin{alignedat}{1}&-2 a_1{}+a_3{}+a_5-2 b_1{}+b_2-b_4-b_5{}+b_6-6 c_1{}+2 c_2{}+3 c_3-c_5\\[-1pt]&{}+3 c_6-c_7{}+3 c_8{}+3 c_9\end{alignedat}\right)$} \\[0.5pt]
$\Lambda_b^0 \to \Lambda^0\,K^0\,\eta_8$ & \flamp{$\frac{1}{6}\,\left(\begin{alignedat}{1}&2 a_1{}+5 a_3{}+6 a_4-a_5{}+2 b_1-7 b_2-6 b_3{}+b_4-5 b_5-b_6-10 c_1-2 c_2\\[-1pt]&-c_3-6 c_4{}+c_5-c_6-5 c_7-7 c_8-3 c_9\end{alignedat}\right)$} \\[0.5pt]
$\Lambda_b^0 \to \Xi^0\,K^0\,K^0$ & \flamp{$2\,\left(a_3{}+a_4-b_2-b_3-b_5-c_3-c_4-c_6-c_7-2 c_8\right)$} \\[0.5pt]
$\Lambda_b^0 \to \Xi^-\,K^+\,K^0$ & \flamp{$a_3{}+a_4-b_2-b_3-b_5-c_3-c_4-c_6-c_7{}+6 c_8$} \\[0.5pt]
\addlinespace[6pt]
\multicolumn{2}{@{}l}{\textbf{Initial state: $\Xi_b^0$}}\\*[3pt]
$\Xi_b^0 \to p\,\pi^0\,K^-$ & \flamp{$\frac{1}{\sqrt{2}}\,\left(a_4{}+b_3{}+b_4{}+b_5{}+b_6-5 c_4-3 c_5{}+3 c_6-3 c_7-c_8\right)$} \\[0.5pt]
$\Xi_b^0 \to p\,\pi^-\,\overline{K}^0$ & \flamp{$-a_3-b_2{}+b_4{}+b_6-3 c_3-3 c_5{}+2 c_7{}+c_8$} \\[0.5pt]
$\Xi_b^0 \to p\,K^-\,\eta_8$ & \flamp{$\frac{1}{\sqrt{6}}\,\left(-a_4{}+3 b_3-b_4-b_5-b_6-3 c_4{}+3 c_5-3 c_6-5 c_7{}+c_8\right)$} \\[0.5pt]
$\Xi_b^0 \to n\,\pi^+\,K^-$ & \flamp{$-a_5{}+b_5{}+2 c_5-3 c_6-3 c_7{}+c_9$} \\[0.5pt]
$\Xi_b^0 \to n\,\pi^0\,\overline{K}^0$ & \flamp{$\frac{1}{\sqrt{2}}\,\left(a_3{}+a_4{}+a_5{}+b_2{}+b_3-5 c_3-5 c_4-2 c_5-2 c_6-2 c_7-2 c_8-c_9\right)$} \\[0.5pt]
$\Xi_b^0 \to n\,\overline{K}^0\,\eta_8$ & \flamp{$\frac{1}{\sqrt{6}}\,\left(-a_3-a_4{}+a_5{}+3 b_2{}+3 b_3{}+2 b_5-3 c_3-3 c_4-2 c_5{}+2 c_8-c_9\right)$} \\[0.5pt]
$\Xi_b^0 \to \Sigma^+\,\pi^0\,\pi^-$ & \flamp{$\frac{1}{\sqrt{2}}\,\left(a_3{}+a_4{}+b_2{}+b_3{}+b_5-8 c_1{}+3 c_3-5 c_4{}+3 c_6-5 c_7-2 c_8\right)$} \\[0.5pt]
$\Xi_b^0 \to \Sigma^+\,\pi^-\,\eta_8$ & \flamp{$\frac{1}{\sqrt{6}}\,\left(\begin{alignedat}{1}&-2 a_1-a_3-a_4{}+2 b_1-b_2{}+3 b_3{}+2 b_4-b_5-6 c_1-6 c_2-3 c_3-3 c_4\\[-1pt]&-6 c_5-3 c_6-c_7{}+2 c_8\end{alignedat}\right)$} \\[0.5pt]
$\Xi_b^0 \to \Sigma^+\,K^0\,K^-$ & \flamp{$-a_1{}+b_1{}+b_4{}+c_1-3 c_2-3 c_5{}+c_7$} \\[0.5pt]
$\Xi_b^0 \to \Sigma^0\,\pi^+\,\pi^-$ & \flamp{$\frac{1}{\sqrt{2}}\,\left(\begin{alignedat}{1}&a_1{}+2 a_2-a_3{}+a_5{}+b_1-b_2{}+b_4-b_5-b_6{}+3 c_1{}+c_2-3 c_3\\[-1pt]&-5 c_5{}+3 c_6{}+5 c_7-3 c_8-5 c_9\end{alignedat}\right)$} \\[0.5pt]
$\Xi_b^0 \to \Sigma^0\,\pi^0\,\pi^0$ & \flamp{$\frac{1}{\sqrt{2}}\,\left(\begin{alignedat}{1}&a_1{}+2 a_2{}+a_3{}+2 a_4{}+a_5{}+b_1{}+b_2{}+2 b_3{}+b_4{}+b_5-b_6-5 c_1\\[-1pt]&{}+c_2-5 c_3-10 c_4-5 c_5{}+c_6-5 c_7{}+c_8-5 c_9\end{alignedat}\right)$} \\[0.5pt]
$\Xi_b^0 \to \Sigma^0\,\pi^0\,\eta_8$ & \flamp{$\frac{1}{\sqrt{6}}\,\left(\begin{alignedat}{1}&-a_1-a_3-a_4-a_5{}+b_1{}+b_2{}+3 b_3{}+b_4{}+c_1{}+5 c_2{}+c_3-3 c_4\\[-1pt]&-c_5{}+2 c_6-c_7{}+2 c_8{}+5 c_9\end{alignedat}\right)$} \\[0.5pt]
$\Xi_b^0 \to \Sigma^0\,K^+\,K^-$ & \flamp{$\frac{1}{\sqrt{2}}\,\left(2 a_2{}+b_4{}+2 c_2-3 c_5{}+c_7\right)$} \\[0.5pt]
$\Xi_b^0 \to \Sigma^0\,K^0\,\overline{K}^0$ & \flamp{$\frac{1}{\sqrt{2}}\,\left(a_1{}+2 a_2{}+a_5-b_1{}+b_5-c_1-3 c_2-2 c_5-c_6-c_7-5 c_9\right)$} \\[0.5pt]
$\Xi_b^0 \to \Sigma^0\,\eta_8\,\eta_8$ & \flamp{$\frac{1}{3 \sqrt{2}}\,\left(\begin{alignedat}{1}&a_1{}+6 a_2{}+a_3{}+a_5-3 b_1-3 b_2{}+b_4-b_5{}+b_6{}+3 c_1-3 c_2{}+3 c_3\\[-1pt]&-5 c_5-5 c_6-5 c_7-5 c_8-5 c_9\end{alignedat}\right)$} \\[0.5pt]
$\Xi_b^0 \to \Sigma^-\,\pi^+\,\pi^0$ & \flamp{$\frac{1}{\sqrt{2}}\,\left(a_3{}+a_4{}+b_2{}+b_3{}+b_5-5 c_3-5 c_4-5 c_6-5 c_7{}+6 c_8\right)$} \\[0.5pt]
$\Xi_b^0 \to \Sigma^-\,\pi^+\,\eta_8$ & \flamp{$\frac{1}{\sqrt{6}}\,\left(\begin{alignedat}{1}&-a_3-a_4-2 a_5{}+3 b_2{}+3 b_3{}+b_5-3 c_3-3 c_4{}+4 c_5-c_6-c_7-6 c_8\\[-1pt]&-6 c_9\end{alignedat}\right)$} \\[0.5pt]
$\Xi_b^0 \to \Sigma^-\,K^+\,\overline{K}^0$ & \flamp{$-a_5-b_5{}+2 c_5{}+c_6{}+c_7-3 c_9$} \\[0.5pt]
$\Xi_b^0 \to \Lambda^0\,\pi^+\,\pi^-$ & \flamp{$\frac{1}{\sqrt{6}}\,\left(\begin{alignedat}{1}&-a_1-2 a_2-a_3-a_5-b_1-b_2{}+b_4{}+b_5-b_6-3 c_1-c_2-3 c_3\\[-1pt]&-c_5-3 c_6-c_7-3 c_8-3 c_9\end{alignedat}\right)$} \\[0.5pt]
$\Xi_b^0 \to \Lambda^0\,\pi^0\,\pi^0$ & \flamp{$\frac{1}{\sqrt{6}}\,\left(\begin{alignedat}{1}&-a_1-2 a_2-a_3-a_5-b_1-b_2{}+b_4{}+b_5-b_6{}+5 c_1-c_2{}+5 c_3\\[-1pt]&-c_5{}+5 c_6-c_7{}+5 c_8-3 c_9\end{alignedat}\right)$} \\[0.5pt]
$\Xi_b^0 \to \Lambda^0\,\pi^0\,\eta_8$ & \flamp{$\frac{1}{3 \sqrt{2}}\,\left(\begin{alignedat}{1}&a_1{}+a_3{}+3 a_4{}+a_5-b_1-b_2{}+3 b_3{}+b_4-2 b_5{}+2 b_6-c_1-5 c_2\\[-1pt]&-c_3-15 c_4-5 c_5-4 c_6-5 c_7-4 c_8{}+3 c_9\end{alignedat}\right)$} \\[0.5pt]
$\Xi_b^0 \to \Lambda^0\,K^+\,K^-$ & \flamp{$\frac{1}{\sqrt{6}}\,\left(-2 a_2{}+3 b_4-2 c_2-5 c_5{}+7 c_7\right)$} \\[0.5pt]
$\Xi_b^0 \to \Lambda^0\,K^0\,\overline{K}^0$ & \flamp{$\frac{1}{\sqrt{6}}\,\left(\begin{alignedat}{1}&-a_1-2 a_2{}+2 a_3-a_5{}+b_1-2 b_2{}+2 b_4-b_5-2 b_6{}+c_1{}+3 c_2-2 c_3\\[-1pt]&{}+c_6-3 c_7-2 c_8-3 c_9\end{alignedat}\right)$} \\[0.5pt]
$\Xi_b^0 \to \Lambda^0\,\eta_8\,\eta_8$ & \flamp{$\frac{1}{3 \sqrt{6}}\,\left(\begin{alignedat}{1}&-a_1-6 a_2-a_3-6 a_4-a_5{}+3 b_1{}+3 b_2{}+18 b_3{}+9 b_4{}+3 b_5-3 b_6-3 c_1\\[-1pt]&{}+3 c_2-3 c_3-18 c_4-9 c_5{}+3 c_6-9 c_7{}+3 c_8-3 c_9\end{alignedat}\right)$} \\[0.5pt]
$\Xi_b^0 \to \Xi^0\,\pi^0\,K^0$ & \flamp{$\frac{1}{\sqrt{2}}\,\left(\begin{alignedat}{1}&a_1{}+a_3{}+a_4{}+b_1-b_2{}+b_3{}+b_4-b_5-5 c_1-c_2-c_3-5 c_4\\[-1pt]&-c_5-c_6-2 c_7-2 c_8\end{alignedat}\right)$} \\[0.5pt]
$\Xi_b^0 \to \Xi^0\,\pi^-\,K^+$ & \flamp{$-a_1-b_1-b_4-3 c_1{}+c_2{}+c_5-3 c_7$} \\[0.5pt]
$\Xi_b^0 \to \Xi^0\,K^0\,\eta_8$ & \flamp{$\frac{1}{\sqrt{6}}\,\left(\begin{alignedat}{1}&a_1-a_3-a_4{}+b_1{}+b_2{}+3 b_3{}+b_4{}+b_5-5 c_1-c_2{}+c_3-3 c_4\\[-1pt]&-c_5{}+c_6{}+2 c_8\end{alignedat}\right)$} \\[0.5pt]
$\Xi_b^0 \to \Xi^-\,\pi^+\,K^0$ & \flamp{$-a_3{}+b_2-b_4-b_6{}+c_3{}+c_5{}+2 c_7-3 c_8$} \\[0.5pt]
$\Xi_b^0 \to \Xi^-\,\pi^0\,K^+$ & \flamp{$\frac{1}{\sqrt{2}}\,\left(a_4{}+b_3-b_4-b_5-b_6-5 c_4{}+c_5-c_6-3 c_7{}+3 c_8\right)$} \\[0.5pt]
$\Xi_b^0 \to \Xi^-\,K^+\,\eta_8$ & \flamp{$\frac{1}{\sqrt{6}}\,\left(-a_4{}+3 b_3{}+b_4{}+b_5{}+b_6-3 c_4-c_5{}+c_6-5 c_7-3 c_8\right)$} \\[0.5pt]
\addlinespace[6pt]
\multicolumn{2}{@{}l}{\textbf{Initial state: $\Xi_b^-$}}\\*[3pt]
$\Xi_b^- \to p\,\pi^-\,K^-$ & \flamp{$a_3{}+a_4{}+b_2{}+b_3{}+b_5{}+3 c_3{}+3 c_4{}+3 c_6{}+3 c_7-2 c_8$} \\[0.5pt]
$\Xi_b^- \to n\,\pi^0\,K^-$ & \flamp{$\frac{1}{\sqrt{2}}\,\left(-a_3{}+a_5-b_2{}+b_4-b_5{}+b_6{}+5 c_3{}+3 c_5{}+3 c_6-3 c_7{}+c_8-c_9\right)$} \\[0.5pt]
$\Xi_b^- \to n\,\pi^-\,\overline{K}^0$ & \flamp{$a_4{}+a_5{}+b_3{}+b_4{}+b_6{}+3 c_4{}+3 c_5-2 c_6-c_8-c_9$} \\[0.5pt]
$\Xi_b^- \to n\,K^-\,\eta_8$ & \flamp{$\frac{1}{\sqrt{6}}\,\left(a_3-a_5-3 b_2-b_4-3 b_5-b_6{}+3 c_3-3 c_5{}+5 c_6{}+3 c_7-c_8{}+c_9\right)$} \\[0.5pt]
$\Xi_b^- \to \Sigma^+\,\pi^-\,\pi^-$ & \flamp{$2\,\left(a_3{}+a_4{}+b_2{}+b_3{}+b_5{}+3 c_3{}+3 c_4{}+3 c_6{}+3 c_7-2 c_8\right)$} \\[0.5pt]
$\Xi_b^- \to \Sigma^0\,\pi^0\,\pi^-$ & \flamp{$a_3{}+a_4{}+b_2{}+b_3{}+b_5{}+4 c_1-c_3{}+3 c_4-c_6{}+3 c_7{}+2 c_8$} \\[0.5pt]
$\Xi_b^- \to \Sigma^0\,\pi^-\,\eta_8$ & \flamp{$\frac{1}{\sqrt{3}}\,\left(a_1-a_5-b_1{}+2 b_2-b_4{}+b_5{}+3 c_1{}+3 c_2-3 c_5{}+c_6{}+4 c_8{}+5 c_9\right)$} \\[0.5pt]
$\Xi_b^- \to \Sigma^0\,K^0\,K^-$ & \flamp{$\frac{1}{\sqrt{2}}\,\left(a_1-a_5-b_1-b_4-b_5-c_1{}+3 c_2-3 c_5{}+c_6{}+5 c_9\right)$} \\[0.5pt]
$\Xi_b^- \to \Sigma^-\,\pi^+\,\pi^-$ & \flamp{$\begin{alignedat}{1}&a_1{}+2 a_2{}+a_4{}+a_5{}+b_1{}+b_3{}+b_4-b_6{}+3 c_1{}+c_2{}+3 c_4{}+3 c_5\\[-1pt]&-2 c_6{}+3 c_8{}+3 c_9\end{alignedat}$} \\[0.5pt]
$\Xi_b^- \to \Sigma^-\,\pi^0\,\pi^0$ & \flamp{$\begin{alignedat}{1}&a_1{}+2 a_2-a_3{}+a_5{}+b_1-b_2{}+b_4-b_5-b_6-5 c_1{}+c_2{}+5 c_3\\[-1pt]&{}+3 c_5{}+3 c_6-3 c_7-3 c_8{}+3 c_9\end{alignedat}$} \\[0.5pt]
$\Xi_b^- \to \Sigma^-\,\pi^0\,\eta_8$ & \flamp{$\frac{1}{\sqrt{3}}\,\left(-a_1{}+a_5{}+b_1-2 b_2{}+b_4-b_5{}+c_1{}+5 c_2{}+4 c_3{}+3 c_5{}+3 c_6{}+3 c_9\right)$} \\[0.5pt]
$\Xi_b^- \to \Sigma^-\,K^+\,K^-$ & \flamp{$2 a_2{}+a_5{}+b_4{}+b_5{}+2 c_2{}+3 c_5-c_6{}+3 c_9$} \\[0.5pt]
$\Xi_b^- \to \Sigma^-\,K^0\,\overline{K}^0$ & \flamp{$a_1{}+2 a_2-b_1-c_1-3 c_2$} \\[0.5pt]
$\Xi_b^- \to \Sigma^-\,\eta_8\,\eta_8$ & \flamp{$\frac{1}{3}\,\left(\begin{alignedat}{1}&a_1{}+6 a_2{}+a_3{}+a_5-3 b_1-3 b_2{}+b_4-b_5{}+b_6{}+3 c_1-3 c_2{}+3 c_3\\[-1pt]&{}+3 c_5{}+3 c_6{}+3 c_7{}+3 c_8{}+3 c_9\end{alignedat}\right)$} \\[0.5pt]
$\Xi_b^- \to \Lambda^0\,\pi^0\,\pi^-$ & \flamp{$\frac{4}{\sqrt{3}}\,\left(c_1{}+c_3{}+c_6{}+c_8\right)$} \\[0.5pt]
$\Xi_b^- \to \Lambda^0\,\pi^-\,\eta_8$ & \flamp{$\frac{1}{3}\,\left(\begin{alignedat}{1}&a_1{}+a_3{}+3 a_4{}+a_5-b_1-b_2{}+3 b_3{}+b_4-2 b_5{}+2 b_6{}+3 c_1{}+3 c_2\\[-1pt]&{}+3 c_3{}+9 c_4{}+3 c_5{}+3 c_7{}+3 c_9\end{alignedat}\right)$} \\[0.5pt]
$\Xi_b^- \to \Lambda^0\,K^0\,K^-$ & \flamp{$\frac{1}{\sqrt{6}}\,\left(\begin{alignedat}{1}&a_1-2 a_3{}+a_5-b_1{}+2 b_2{}+b_4{}+b_5{}+2 b_6-c_1{}+3 c_2{}+2 c_3{}+3 c_5\\[-1pt]&-c_6-6 c_7{}+2 c_8{}+3 c_9\end{alignedat}\right)$} \\[0.5pt]
$\Xi_b^- \to \Xi^0\,\pi^-\,K^0$ & \flamp{$a_3{}+a_4-b_2{}+b_3-b_5-c_3{}+3 c_4-c_6{}+3 c_7-2 c_8$} \\[0.5pt]
$\Xi_b^- \to \Xi^-\,\pi^0\,K^0$ & \flamp{$\frac{1}{\sqrt{2}}\,\left(-a_1{}+a_3-b_1-b_2{}+b_6{}+5 c_1{}+c_2-c_3{}+3 c_7{}+3 c_8\right)$} \\[0.5pt]
$\Xi_b^- \to \Xi^-\,\pi^-\,K^+$ & \flamp{$a_1{}+a_4{}+b_1{}+b_3-b_5-b_6{}+3 c_1-c_2{}+3 c_4-c_6{}+3 c_8$} \\[0.5pt]
$\Xi_b^- \to \Xi^-\,K^0\,\eta_8$ & \flamp{$\frac{1}{\sqrt{6}}\,\left(-a_1{}+a_3-b_1-b_2{}+b_6{}+5 c_1{}+c_2-c_3{}+3 c_7{}+3 c_8\right)$} \\[0.5pt]
\end{longtable}

\begin{longtable}{@{}l l@{}}
\caption{SU(3) amplitudes for $b\to s$ decays of $T_{b\overline3}\to B_8 P_8 P_8$.}
\label{tab:b-to-s}\\
\toprule
\textbf{Decay channel} & \textbf{Flavor amplitude}\\
\midrule
\endfirsthead
\multicolumn{2}{@{}l}{\small\textsc{Table~\thetable}\ (continued): $b\to s$ amplitudes.}\\[4pt]
\toprule
\textbf{Decay channel $f$} & \textbf{Flavor amplitude $\mathcal A_f(a,b,c)$}\\
\midrule
\endhead
\bottomrule
\endfoot
\bottomrule
\endlastfoot
\multicolumn{2}{@{}l}{\textbf{Initial state: $\Lambda_b^0$}}\\*[3pt]
$\Lambda_b^0 \to p\,\pi^0\,K^-$ & \flamp{$\frac{1}{\sqrt{2}}\,\left(a_1-b_1-2 b_3-b_4{}+7 c_1{}+3 c_2{}+4 c_4{}+3 c_5{}+3 c_7\right)$} \\[0.5pt]
$\Lambda_b^0 \to p\,\pi^-\,\overline{K}^0$ & \flamp{$a_1-b_1-b_4-c_1{}+3 c_2{}+3 c_5-c_7$} \\[0.5pt]
$\Lambda_b^0 \to p\,K^-\,\eta_8$ & \flamp{$\frac{1}{\sqrt{6}}\,\left(\begin{alignedat}{1}&-a_1-2 a_3-2 a_4{}+b_1-2 b_2{}+b_4-2 b_5{}+9 c_1-3 c_2-6 c_3{}+6 c_4-3 c_5\\[-1pt]&-6 c_6{}+7 c_7{}+4 c_8\end{alignedat}\right)$} \\[0.5pt]
$\Lambda_b^0 \to n\,\pi^+\,K^-$ & \flamp{$a_1{}+b_1{}+b_4{}+3 c_1-c_2-c_5{}+3 c_7$} \\[0.5pt]
$\Lambda_b^0 \to n\,\pi^0\,\overline{K}^0$ & \flamp{$\frac{1}{\sqrt{2}}\,\left(-a_1-b_1-2 b_3-b_4{}+5 c_1{}+c_2{}+4 c_4{}+c_5{}+c_7\right)$} \\[0.5pt]
$\Lambda_b^0 \to n\,\overline{K}^0\,\eta_8$ & \flamp{$\frac{1}{\sqrt{6}}\,\left(\begin{alignedat}{1}&-a_1-2 a_3-2 a_4-b_1{}+2 b_2-b_4{}+2 b_5{}+5 c_1{}+c_2{}+2 c_3{}+6 c_4{}+c_5\\[-1pt]&{}+2 c_6{}+3 c_7{}+4 c_8\end{alignedat}\right)$} \\[0.5pt]
$\Lambda_b^0 \to \Sigma^+\,\pi^0\,\pi^-$ & \flamp{$\sqrt{2}\,\left(-b_3{}+2 c_4{}+2 c_7\right)$} \\[0.5pt]
$\Lambda_b^0 \to \Sigma^+\,\pi^-\,\eta_8$ & \flamp{$\sqrt{\frac{2}{3}}\,\left(-a_4-b_4-b_5-b_6{}+3 c_4{}+3 c_5-3 c_6{}+c_7{}+c_8\right)$} \\[0.5pt]
$\Lambda_b^0 \to \Sigma^+\,K^0\,K^-$ & \flamp{$a_3{}+b_2-b_4-b_6{}+3 c_3{}+3 c_5-2 c_7-c_8$} \\[0.5pt]
$\Lambda_b^0 \to \Sigma^0\,\pi^+\,\pi^-$ & \flamp{$\sqrt{2}\,\left(-b_4{}+2 c_5-2 c_7\right)$} \\[0.5pt]
$\Lambda_b^0 \to \Sigma^0\,\pi^0\,\pi^0$ & \flamp{$\sqrt{2}\,\left(-2 b_3-b_4{}+4 c_4{}+2 c_5{}+2 c_7\right)$} \\[0.5pt]
$\Lambda_b^0 \to \Sigma^0\,\pi^0\,\eta_8$ & \flamp{$\sqrt{\frac{2}{3}}\,\left(-a_4{}+3 c_4{}+c_5-c_6{}+c_7-c_8\right)$} \\[0.5pt]
$\Lambda_b^0 \to \Sigma^0\,K^+\,K^-$ & \flamp{$\frac{1}{\sqrt{2}}\,\left(a_3{}+b_2-b_4{}+b_6{}+3 c_3{}+3 c_5-2 c_7{}+3 c_8{}+4 c_9\right)$} \\[0.5pt]
$\Lambda_b^0 \to \Sigma^0\,K^0\,\overline{K}^0$ & \flamp{$\frac{1}{\sqrt{2}}\,\left(-a_3{}+b_2-b_4{}+b_6{}+c_3{}+c_5{}+2 c_7{}+c_8{}+4 c_9\right)$} \\[0.5pt]
$\Lambda_b^0 \to \Sigma^0\,\eta_8\,\eta_8$ & \flamp{$\frac{\sqrt{2}}{3}\,\left(-b_4-2 b_5{}+2 b_6{}+2 c_5-4 c_6{}+2 c_7-4 c_8{}+8 c_9\right)$} \\[0.5pt]
$\Lambda_b^0 \to \Sigma^-\,\pi^+\,\pi^0$ & \flamp{$\sqrt{2}\,\left(-b_3{}+2 c_4{}+2 c_7\right)$} \\[0.5pt]
$\Lambda_b^0 \to \Sigma^-\,\pi^+\,\eta_8$ & \flamp{$\sqrt{\frac{2}{3}}\,\left(-a_4{}+b_4{}+b_5{}+b_6{}+3 c_4-c_5{}+c_6{}+c_7-3 c_8\right)$} \\[0.5pt]
$\Lambda_b^0 \to \Sigma^-\,K^+\,\overline{K}^0$ & \flamp{$a_3-b_2{}+b_4{}+b_6-c_3-c_5-2 c_7{}+3 c_8$} \\[0.5pt]
$\Lambda_b^0 \to \Lambda^0\,\pi^+\,\pi^-$ & \flamp{$\sqrt{\frac{2}{3}}\,\left(-2 a_2-2 c_2{}+c_5{}+c_7\right)$} \\[0.5pt]
$\Lambda_b^0 \to \Lambda^0\,\pi^0\,\pi^0$ & \flamp{$\sqrt{\frac{2}{3}}\,\left(-2 a_2-2 c_2{}+c_5{}+c_7\right)$} \\[0.5pt]
$\Lambda_b^0 \to \Lambda^0\,\pi^0\,\eta_8$ & \flamp{$\frac{\sqrt{2}}{3}\,\left(\begin{alignedat}{1}&-2 b_1-2 b_2-3 b_3-b_4-b_5{}+b_6{}+4 c_1-4 c_2{}+4 c_3{}+6 c_4{}+2 c_5-2 c_6\\[-1pt]&{}+2 c_7-2 c_8\end{alignedat}\right)$} \\[0.5pt]
$\Lambda_b^0 \to \Lambda^0\,K^+\,K^-$ & \flamp{$\frac{1}{\sqrt{6}}\,\left(\begin{alignedat}{1}&-2 a_1-4 a_2{}+a_3-2 a_5-2 b_1{}+b_2-b_4{}+2 b_5{}+b_6-6 c_1-2 c_2{}+3 c_3\\[-1pt]&{}+7 c_5-6 c_6-8 c_7{}+3 c_8{}+6 c_9\end{alignedat}\right)$} \\[0.5pt]
$\Lambda_b^0 \to \Lambda^0\,K^0\,\overline{K}^0$ & \flamp{$\frac{1}{\sqrt{6}}\,\left(\begin{alignedat}{1}&-2 a_1-4 a_2{}+a_3-2 a_5{}+2 b_1-b_2{}+b_4-2 b_5-b_6{}+2 c_1{}+6 c_2-c_3\\[-1pt]&{}+3 c_5{}+2 c_6-c_8{}+6 c_9\end{alignedat}\right)$} \\[0.5pt]
$\Lambda_b^0 \to \Lambda^0\,\eta_8\,\eta_8$ & \flamp{$\frac{\sqrt{\frac{2}{3}}}{3}\,\left(\begin{alignedat}{1}&-4 a_1-6 a_2-4 a_3-6 a_4-4 a_5{}+12 c_1{}+6 c_2{}+12 c_3{}+18 c_4{}+9 c_5{}+6 c_6{}+9 c_7\\[-1pt]&{}+6 c_8{}+12 c_9\end{alignedat}\right)$} \\[0.5pt]
$\Lambda_b^0 \to \Xi^0\,\pi^0\,K^0$ & \flamp{$\frac{1}{\sqrt{2}}\,\left(-a_5-2 b_2-2 b_3-b_5{}+4 c_3{}+4 c_4{}+2 c_5{}+c_6{}+c_7{}+c_9\right)$} \\[0.5pt]
$\Lambda_b^0 \to \Xi^0\,\pi^-\,K^+$ & \flamp{$a_5-b_5-2 c_5{}+3 c_6{}+3 c_7-c_9$} \\[0.5pt]
$\Lambda_b^0 \to \Xi^0\,K^0\,\eta_8$ & \flamp{$\frac{1}{\sqrt{6}}\,\left(-2 a_3-2 a_4-a_5{}+b_5{}+6 c_3{}+6 c_4{}+2 c_5{}+3 c_6{}+3 c_7{}+4 c_8{}+c_9\right)$} \\[0.5pt]
$\Lambda_b^0 \to \Xi^-\,\pi^+\,K^0$ & \flamp{$a_5{}+b_5-2 c_5-c_6-c_7{}+3 c_9$} \\[0.5pt]
$\Lambda_b^0 \to \Xi^-\,\pi^0\,K^+$ & \flamp{$\frac{1}{\sqrt{2}}\,\left(a_5-2 b_2-2 b_3-b_5{}+4 c_3{}+4 c_4-2 c_5{}+3 c_6{}+3 c_7{}+3 c_9\right)$} \\[0.5pt]
$\Lambda_b^0 \to \Xi^-\,K^+\,\eta_8$ & \flamp{$\frac{1}{\sqrt{6}}\,\left(-2 a_3-2 a_4-a_5-b_5{}+6 c_3{}+6 c_4{}+2 c_5{}+7 c_6{}+7 c_7-12 c_8-3 c_9\right)$} \\[0.5pt]
\addlinespace[6pt]
\multicolumn{2}{@{}l}{\textbf{Initial state: $\Xi_b^0$}}\\*[3pt]
$\Xi_b^0 \to p\,K^-\,\overline{K}^0$ & \flamp{$-a_3-a_4-b_2{}+b_3-b_5-3 c_3{}+c_4-3 c_6{}+c_7{}+2 c_8$} \\[0.5pt]
$\Xi_b^0 \to n\,\overline{K}^0\,\overline{K}^0$ & \flamp{$2\,\left(-a_3-a_4{}+b_2{}+b_3{}+b_5{}+c_3{}+c_4{}+c_6{}+c_7{}+2 c_8\right)$} \\[0.5pt]
$\Xi_b^0 \to \Sigma^+\,\pi^0\,K^-$ & \flamp{$\frac{1}{\sqrt{2}}\,\left(-a_1{}+a_3{}+b_1{}+b_2-b_6-7 c_1-3 c_2{}+3 c_3-c_7-c_8\right)$} \\[0.5pt]
$\Xi_b^0 \to \Sigma^+\,\pi^-\,\overline{K}^0$ & \flamp{$-a_1-a_4{}+b_1{}+b_3-b_5-b_6{}+c_1-3 c_2{}+c_4-3 c_6{}+c_8$} \\[0.5pt]
$\Xi_b^0 \to \Sigma^+\,K^-\,\eta_8$ & \flamp{$\frac{1}{\sqrt{6}}\,\left(a_1-a_3-b_1-b_2{}+b_6-9 c_1{}+3 c_2-3 c_3{}+c_7{}+c_8\right)$} \\[0.5pt]
$\Xi_b^0 \to \Sigma^0\,\pi^+\,K^-$ & \flamp{$\frac{1}{\sqrt{2}}\,\left(a_1-a_3{}+b_1-b_2-b_6{}+3 c_1-c_2-3 c_3{}+c_7-3 c_8-4 c_9\right)$} \\[0.5pt]
$\Xi_b^0 \to \Sigma^0\,\pi^0\,\overline{K}^0$ & \flamp{$\frac{1}{2}\,\left(\begin{alignedat}{1}&-a_1-a_3-2 a_4-b_1{}+b_2{}+2 b_3{}+b_6{}+5 c_1{}+c_2{}+c_3{}+2 c_4-2 c_6\\[-1pt]&{}+c_7-c_8{}+4 c_9\end{alignedat}\right)$} \\[0.5pt]
$\Xi_b^0 \to \Sigma^0\,\overline{K}^0\,\eta_8$ & \flamp{$\frac{1}{2 \sqrt{3}}\,\left(\begin{alignedat}{1}&-a_1{}+a_3-b_1-b_2-2 b_5{}+b_6{}+5 c_1{}+c_2-c_3-4 c_6-c_7-5 c_8\\[-1pt]&{}+4 c_9\end{alignedat}\right)$} \\[0.5pt]
$\Xi_b^0 \to \Sigma^-\,\pi^+\,\overline{K}^0$ & \flamp{$-a_3-a_4{}+b_2{}+b_3{}+b_5{}+c_3{}+c_4{}+c_6{}+c_7-6 c_8$} \\[0.5pt]
$\Xi_b^0 \to \Lambda^0\,\pi^+\,K^-$ & \flamp{$\frac{1}{\sqrt{6}}\,\left(\begin{alignedat}{1}&-a_1-a_3{}+2 a_5-b_1-b_2-2 b_4-2 b_5-b_6-3 c_1{}+c_2-3 c_3-2 c_5\\[-1pt]&{}+6 c_6{}+c_7-3 c_8-6 c_9\end{alignedat}\right)$} \\[0.5pt]
$\Xi_b^0 \to \Lambda^0\,\pi^0\,\overline{K}^0$ & \flamp{$\frac{1}{2 \sqrt{3}}\,\left(\begin{alignedat}{1}&a_1{}+a_3-2 a_5{}+b_1-5 b_2{}+2 b_4-4 b_5{}+b_6-5 c_1-c_2{}+7 c_3{}+2 c_5\\[-1pt]&-2 c_6-c_7-5 c_8{}+6 c_9\end{alignedat}\right)$} \\[0.5pt]
$\Xi_b^0 \to \Lambda^0\,\overline{K}^0\,\eta_8$ & \flamp{$\frac{1}{6}\,\left(\begin{alignedat}{1}&a_1-5 a_3-6 a_4-2 a_5{}+b_1{}+b_2{}+6 b_3{}+2 b_4{}+2 b_5{}+b_6-5 c_1-c_2\\[-1pt]&{}+13 c_3{}+6 c_4{}+2 c_5{}+4 c_6{}+5 c_7{}+7 c_8{}+6 c_9\end{alignedat}\right)$} \\[0.5pt]
$\Xi_b^0 \to \Xi^0\,\pi^+\,\pi^-$ & \flamp{$-2 a_2-a_5{}+b_4{}+b_5-2 c_2{}+c_5-3 c_6{}+c_9$} \\[0.5pt]
$\Xi_b^0 \to \Xi^0\,\pi^0\,\pi^0$ & \flamp{$-2 a_2-a_5-2 b_2{}+b_4-b_5-2 c_2{}+4 c_3{}+c_5{}+c_6{}+c_9$} \\[0.5pt]
$\Xi_b^0 \to \Xi^0\,\pi^0\,\eta_8$ & \flamp{$\frac{1}{\sqrt{3}}\,\left(\begin{alignedat}{1}&-a_3{}+a_5-2 b_1{}+b_2-b_4{}+b_5{}+b_6{}+4 c_1-4 c_2{}+c_3-c_5-c_6\\[-1pt]&{}+c_7{}+c_8-c_9\end{alignedat}\right)$} \\[0.5pt]
$\Xi_b^0 \to \Xi^0\,K^+\,K^-$ & \flamp{$-a_1-2 a_2-b_1-3 c_1-c_2$} \\[0.5pt]
$\Xi_b^0 \to \Xi^0\,K^0\,\overline{K}^0$ & \flamp{$\begin{alignedat}{1}&-a_1-2 a_2-a_4-a_5{}+b_1{}+b_3{}+b_4-b_6{}+c_1{}+3 c_2{}+c_4{}+c_5\\[-1pt]&{}+2 c_6{}+c_8{}+c_9\end{alignedat}$} \\[0.5pt]
$\Xi_b^0 \to \Xi^0\,\eta_8\,\eta_8$ & \flamp{$\frac{1}{3}\,\left(\begin{alignedat}{1}&-4 a_1-6 a_2{}+2 a_3-a_5{}+b_4-b_5-2 b_6{}+12 c_1{}+6 c_2-6 c_3{}+c_5{}+c_6\\[-1pt]&-2 c_7-2 c_8{}+c_9\end{alignedat}\right)$} \\[0.5pt]
$\Xi_b^0 \to \Xi^-\,\pi^+\,\pi^0$ & \flamp{$\sqrt{2}\,\left(b_2{}+b_5-2 c_3-2 c_6\right)$} \\[0.5pt]
$\Xi_b^0 \to \Xi^-\,\pi^+\,\eta_8$ & \flamp{$\sqrt{\frac{2}{3}}\,\left(a_3-a_5{}+b_4{}+b_6-3 c_3{}+c_5-c_6-c_7{}+3 c_8-3 c_9\right)$} \\[0.5pt]
$\Xi_b^0 \to \Xi^-\,K^+\,\overline{K}^0$ & \flamp{$-a_4-a_5{}+b_3{}+b_4{}+b_6{}+c_4{}+c_5{}+2 c_6-3 c_8-3 c_9$} \\[0.5pt]
\addlinespace[6pt]
\multicolumn{2}{@{}l}{\textbf{Initial state: $\Xi_b^-$}}\\*[3pt]
$\Xi_b^- \to p\,K^-\,K^-$ & \flamp{$2\,\left(a_3{}+a_4{}+b_2{}+b_3{}+b_5{}+3 c_3{}+3 c_4{}+3 c_6{}+3 c_7-2 c_8\right)$} \\[0.5pt]
$\Xi_b^- \to n\,K^-\,\overline{K}^0$ & \flamp{$a_3{}+a_4-b_2{}+b_3-b_5-c_3{}+3 c_4-c_6{}+3 c_7-2 c_8$} \\[0.5pt]
$\Xi_b^- \to \Sigma^+\,\pi^-\,K^-$ & \flamp{$a_3{}+a_4{}+b_2{}+b_3{}+b_5{}+3 c_3{}+3 c_4{}+3 c_6{}+3 c_7-2 c_8$} \\[0.5pt]
$\Xi_b^- \to \Sigma^0\,\pi^0\,K^-$ & \flamp{$\frac{1}{2}\,\left(\begin{alignedat}{1}&a_1{}+a_3{}+2 a_4-b_1{}+b_2{}+2 b_3{}+b_6{}+7 c_1{}+3 c_2{}+3 c_3{}+6 c_4{}+2 c_6\\[-1pt]&{}+3 c_7{}+5 c_8{}+4 c_9\end{alignedat}\right)$} \\[0.5pt]
$\Xi_b^- \to \Sigma^0\,\pi^-\,\overline{K}^0$ & \flamp{$\frac{1}{\sqrt{2}}\,\left(a_1-a_3-b_1{}+b_2{}+b_6-c_1{}+3 c_2{}+c_3-3 c_7{}+c_8{}+4 c_9\right)$} \\[0.5pt]
$\Xi_b^- \to \Sigma^0\,K^-\,\eta_8$ & \flamp{$\frac{1}{2 \sqrt{3}}\,\left(\begin{alignedat}{1}&-a_1{}+a_3{}+b_1{}+b_2{}+2 b_5-b_6{}+9 c_1-3 c_2{}+3 c_3{}+4 c_6{}+3 c_7{}+7 c_8\\[-1pt]&-4 c_9\end{alignedat}\right)$} \\[0.5pt]
$\Xi_b^- \to \Sigma^-\,\pi^+\,K^-$ & \flamp{$a_1{}+a_4{}+b_1{}+b_3-b_5-b_6{}+3 c_1-c_2{}+3 c_4-c_6{}+3 c_8$} \\[0.5pt]
$\Xi_b^- \to \Sigma^-\,\pi^0\,\overline{K}^0$ & \flamp{$\frac{1}{\sqrt{2}}\,\left(-a_1{}+a_3-b_1-b_2{}+b_6{}+5 c_1{}+c_2-c_3{}+3 c_7{}+3 c_8\right)$} \\[0.5pt]
$\Xi_b^- \to \Sigma^-\,\overline{K}^0\,\eta_8$ & \flamp{$\frac{1}{\sqrt{6}}\,\left(-a_1{}+a_3-b_1-b_2{}+b_6{}+5 c_1{}+c_2-c_3{}+3 c_7{}+3 c_8\right)$} \\[0.5pt]
$\Xi_b^- \to \Lambda^0\,\pi^0\,K^-$ & \flamp{$\frac{1}{2 \sqrt{3}}\,\left(\begin{alignedat}{1}&a_1{}+a_3-2 a_5-b_1{}+5 b_2-2 b_4{}+4 b_5-b_6{}+7 c_1{}+3 c_2-5 c_3-6 c_5\\[-1pt]&-2 c_6{}+3 c_7{}+7 c_8{}+6 c_9\end{alignedat}\right)$} \\[0.5pt]
$\Xi_b^- \to \Lambda^0\,\pi^-\,\overline{K}^0$ & \flamp{$\frac{1}{\sqrt{6}}\,\left(\begin{alignedat}{1}&a_1{}+a_3-2 a_5-b_1-b_2-2 b_4-2 b_5-b_6-c_1{}+3 c_2-c_3-6 c_5\\[-1pt]&{}+2 c_6{}+3 c_7-c_8{}+6 c_9\end{alignedat}\right)$} \\[0.5pt]
$\Xi_b^- \to \Lambda^0\,K^-\,\eta_8$ & \flamp{$\frac{1}{6}\,\left(\begin{alignedat}{1}&-a_1{}+5 a_3{}+6 a_4{}+2 a_5{}+b_1{}+b_2{}+6 b_3{}+2 b_4{}+2 b_5{}+b_6{}+9 c_1-3 c_2\\[-1pt]&-9 c_3{}+18 c_4{}+6 c_5-12 c_6{}+15 c_7-3 c_8-6 c_9\end{alignedat}\right)$} \\[0.5pt]
$\Xi_b^- \to \Xi^0\,\pi^0\,\pi^-$ & \flamp{$\sqrt{2}\,\left(-b_2-b_5{}+2 c_3{}+2 c_6\right)$} \\[0.5pt]
$\Xi_b^- \to \Xi^0\,\pi^-\,\eta_8$ & \flamp{$\sqrt{\frac{2}{3}}\,\left(-a_3{}+a_5{}+b_4{}+b_6{}+3 c_3{}+3 c_5{}+c_6-3 c_7{}+c_8-c_9\right)$} \\[0.5pt]
$\Xi_b^- \to \Xi^0\,K^0\,K^-$ & \flamp{$a_4{}+a_5{}+b_3{}+b_4{}+b_6{}+3 c_4{}+3 c_5-2 c_6-c_8-c_9$} \\[0.5pt]
$\Xi_b^- \to \Xi^-\,\pi^+\,\pi^-$ & \flamp{$2 a_2{}+a_5{}+b_4{}+b_5{}+2 c_2{}+3 c_5-c_6{}+3 c_9$} \\[0.5pt]
$\Xi_b^- \to \Xi^-\,\pi^0\,\pi^0$ & \flamp{$2 a_2{}+a_5-2 b_2{}+b_4-b_5{}+2 c_2{}+4 c_3{}+3 c_5{}+3 c_6{}+3 c_9$} \\[0.5pt]
$\Xi_b^- \to \Xi^-\,\pi^0\,\eta_8$ & \flamp{$\frac{1}{\sqrt{3}}\,\left(\begin{alignedat}{1}&-a_3{}+a_5{}+2 b_1-b_2{}+b_4-b_5-b_6-4 c_1{}+4 c_2{}+5 c_3{}+3 c_5{}+3 c_6\\[-1pt]&-3 c_7-3 c_8{}+3 c_9\end{alignedat}\right)$} \\[0.5pt]
$\Xi_b^- \to \Xi^-\,K^+\,K^-$ & \flamp{$\begin{alignedat}{1}&a_1{}+2 a_2{}+a_4{}+a_5{}+b_1{}+b_3{}+b_4-b_6{}+3 c_1{}+c_2{}+3 c_4{}+3 c_5\\[-1pt]&-2 c_6{}+3 c_8{}+3 c_9\end{alignedat}$} \\[0.5pt]
$\Xi_b^- \to \Xi^-\,K^0\,\overline{K}^0$ & \flamp{$a_1{}+2 a_2-b_1-c_1-3 c_2$} \\[0.5pt]
$\Xi_b^- \to \Xi^-\,\eta_8\,\eta_8$ & \flamp{$\frac{1}{3}\,\left(\begin{alignedat}{1}&4 a_1{}+6 a_2-2 a_3{}+a_5{}+b_4-b_5-2 b_6-12 c_1-6 c_2{}+6 c_3{}+3 c_5{}+3 c_6\\[-1pt]&-6 c_7-6 c_8{}+3 c_9\end{alignedat}\right)$} \\[0.5pt]
\end{longtable}
\endgroup

\clearpage

\section{Agent Benchmark Run Record}\label{app:benchmark_tasks}

Table~\ref{tab:four_round tests} summarizes the pass rates under the four-round benchmark. Cases that failed the benchmark are R2-11, R3-08. Below, we list the input instruction, expected outcome, and observed result for each task.

\subsection{Round I. Basic single-channel analysis}

\noindent\begin{minipage}{\linewidth}
{\large\bfseries R1-01. $B^-\to\pi^-\,\pi^0$\par}
\smallskip
\noindent \textit{Design purpose} --- Establish the ordered PP single-channel baseline.

\noindent \textit{Expected result} --- One Hbd row with pion order preserved and an exact flavor amplitude.

\noindent \textit{Input instruction}\par
\smallskip
{\small\raggedright
\texttt{Calculate the flavor-SU(3) amplitude for the decay of B- into pi- and pi0. Use the registered Hamiltonian Hbd.}\par}
\smallskip
\noindent \textit{Run result} --- \textbf{PASS}. Agent terminal status \textbf{completed\_\allowbreak{}with\_\allowbreak{}limitations}. 1 computed rows, 3 verified row--tensor pairs, 10 ordered and 10 displayed parameters, 0 displayed zero rows. TeX and compiled PDF published.

\noindent \textit{Run time} --- 2m 10.90s.

\end{minipage}\par
\addvspace{1.2em}

\noindent\begin{minipage}{\linewidth}
{\large\bfseries R1-02. $\bar B^0\to\pi^+\,\rho^-$\par}
\smallskip
\noindent \textit{Design purpose} --- Test a pseudoscalar--vector final state.

\noindent \textit{Expected result} --- One ordered Hbd PV row with its own spin-specific reduced parameters.

\noindent \textit{Input instruction}\par
\smallskip
{\small\raggedright
\texttt{Calculate the flavor-SU(3) amplitude for the decay of Bbar0 into pi+ and rho-. Use the registered Hamiltonian Hbd.}\par}
\smallskip
\noindent \textit{Run result} --- \textbf{PASS}. Agent terminal status \textbf{completed\_\allowbreak{}with\_\allowbreak{}limitations}. 1 computed rows, 3 verified row--tensor pairs, 10 ordered and 10 displayed parameters, 0 displayed zero rows. TeX and compiled PDF published.

\noindent \textit{Run time} --- 2m 17.14s.

\end{minipage}\par
\addvspace{1.2em}

\noindent\begin{minipage}{\linewidth}
{\large\bfseries R1-03. $\bar B^0\to\rho^0\,\rho^0$\par}
\smallskip
\noindent \textit{Design purpose} --- Exercise two neutral vector superpositions.

\noindent \textit{Expected result} --- One Hbd VV row with both rho0 factors and correct neutral-state normalization.

\noindent \textit{Input instruction}\par
\smallskip
{\small\raggedright
\texttt{Calculate the flavor-SU(3) amplitude for the decay of Bbar0 into rho0 and rho0. Use the registered Hamiltonian Hbd.}\par}
\smallskip
\noindent \textit{Run result} --- \textbf{PASS}. Agent terminal status \textbf{completed\_\allowbreak{}with\_\allowbreak{}limitations}. 1 computed rows, 3 verified row--tensor pairs, 10 ordered and 10 displayed parameters, 0 displayed zero rows. TeX and compiled PDF published.

\noindent \textit{Run time} --- 2m 58.36s.

\end{minipage}\par
\addvspace{1.2em}

\noindent\begin{minipage}{\linewidth}
{\large\bfseries R1-04. $D^0\to K^-\,\pi^+$\par}
\smallskip
\noindent \textit{Design purpose} --- Check the Cabibbo-favored charm tensor.

\noindent \textit{Expected result} --- One Hc\_\allowbreak{}cf row with a CKM-stripped flavor amplitude.

\noindent \textit{Input instruction}\par
\smallskip
{\small\raggedright
\texttt{Calculate the flavor-SU(3) amplitude for the decay of D0 into K- and pi+. Use the registered Hamiltonian Hc\char95{}cf.}\par}
\smallskip
\noindent \textit{Run result} --- \textbf{PASS}. Agent terminal status \textbf{completed\_\allowbreak{}with\_\allowbreak{}limitations}. 1 computed rows, 2 verified row--tensor pairs, 7 ordered and 7 displayed parameters, 0 displayed zero rows. TeX and compiled PDF published.

\noindent \textit{Run time} --- 3m 03.17s.

\end{minipage}\par
\addvspace{1.2em}

\noindent\begin{minipage}{\linewidth}
{\large\bfseries R1-05. $D^0\to K^+\,\pi^-$\par}
\smallskip
\noindent \textit{Design purpose} --- Check the doubly suppressed charm tensor.

\noindent \textit{Expected result} --- One Hc\_\allowbreak{}dcs row with CKM stripped and no Cabibbo suppression inferred from flavor coefficients alone.

\noindent \textit{Input instruction}\par
\smallskip
{\small\raggedright
\texttt{Calculate the flavor-SU(3) amplitude for the decay of D0 into K+ and pi-. Use the registered Hamiltonian Hc\char95{}dcs.}\par}
\smallskip
\noindent \textit{Run result} --- \textbf{PASS}. Agent terminal status \textbf{completed\_\allowbreak{}with\_\allowbreak{}limitations}. 1 computed rows, 2 verified row--tensor pairs, 7 ordered and 7 displayed parameters, 0 displayed zero rows. TeX and compiled PDF published.

\noindent \textit{Run time} --- 3m 55.36s.

\end{minipage}\par
\addvspace{1.2em}

\noindent\begin{minipage}{\linewidth}
{\large\bfseries R1-06. $D^0\to\pi^+\,\pi^-$\par}
\smallskip
\noindent \textit{Design purpose} --- Test the leading singly suppressed charm convention.

\noindent \textit{Expected result} --- One Hc\_\allowbreak{}scs row using the leading SCS basis.

\noindent \textit{Input instruction}\par
\smallskip
{\small\raggedright
\texttt{Calculate the flavor-SU(3) amplitude for the decay of D0 into pi+ and pi-. Use the registered Hamiltonian Hc\char95{}scs.}\par}
\smallskip
\noindent \textit{Run result} --- \textbf{PASS}. Agent terminal status \textbf{completed\_\allowbreak{}with\_\allowbreak{}limitations}. 1 computed rows, 2 verified row--tensor pairs, 7 ordered and 7 displayed parameters, 0 displayed zero rows. TeX and compiled PDF published.

\noindent \textit{Run time} --- 3m 03.79s.

\end{minipage}\par
\addvspace{1.2em}

\noindent\begin{minipage}{\linewidth}
{\large\bfseries R1-07. $\bar B^0\to D^+\,\pi^-$\par}
\smallskip
\noindent \textit{Design purpose} --- Test charm production with the specified bottom weak source.

\noindent \textit{Expected result} --- One Hb\_\allowbreak{}cu\_\allowbreak{}d row using the H8 tensor and the correct heavy-flavor assignment.

\noindent \textit{Input instruction}\par
\smallskip
{\small\raggedright
\texttt{Calculate the flavor-SU(3) amplitude for the decay of Bbar0 into D+ and pi-. Use the registered Hamiltonian Hb\char95{}cu\char95{}d.}\par}
\smallskip
\noindent \textit{Run result} --- \textbf{PASS}. Agent terminal status \textbf{completed\_\allowbreak{}with\_\allowbreak{}limitations}. 1 computed rows, 1 verified row--tensor pairs, 3 ordered and 3 displayed parameters, 0 displayed zero rows. TeX and compiled PDF published.

\noindent \textit{Run time} --- 2m 17.00s.

\end{minipage}\par
\addvspace{1.2em}

\noindent\begin{minipage}{\linewidth}
{\large\bfseries R1-08. $B_c^-\to D^-\,\pi^0$\par}
\smallskip
\noindent \textit{Design purpose} --- Exercise a singlet initial embedding.

\noindent \textit{Expected result} --- One Hbd row with a singlet Bc and correctly normalized pi0.

\noindent \textit{Input instruction}\par
\smallskip
{\small\raggedright
\texttt{Calculate the flavor-SU(3) amplitude for the decay of Bc- into D- and pi0. Use the registered Hamiltonian Hbd.}\par}
\smallskip
\noindent \textit{Run result} --- \textbf{PASS}. Agent terminal status \textbf{completed\_\allowbreak{}with\_\allowbreak{}limitations}. 1 computed rows, 3 verified row--tensor pairs, 3 ordered and 3 displayed parameters, 0 displayed zero rows. TeX and compiled PDF published.

\noindent \textit{Run time} --- 2m 53.25s.

\end{minipage}\par
\addvspace{1.2em}

\noindent\begin{minipage}{\linewidth}
{\large\bfseries R1-09. $\Lambda_b^0\to p\,\pi^-$\par}
\smallskip
\noindent \textit{Design purpose} --- Exercise heavy baryon embedding and outgoing duals.

\noindent \textit{Expected result} --- One Hbd row with exact contractions in the bottom-baryon convention.

\noindent \textit{Input instruction}\par
\smallskip
{\small\raggedright
\texttt{Calculate the flavor-SU(3) amplitude for the decay of Lambda\char95{}b0 into p and pi-. Use the registered Hamiltonian Hbd.}\par}
\smallskip
\noindent \textit{Run result} --- \textbf{PASS}. Agent terminal status \textbf{completed\_\allowbreak{}with\_\allowbreak{}limitations}. 1 computed rows, 3 verified row--tensor pairs, 10 ordered and 10 displayed parameters, 0 displayed zero rows. TeX and compiled PDF published.

\noindent \textit{Run time} --- 3m 26.08s.

\end{minipage}\par
\addvspace{1.2em}

\noindent\begin{minipage}{\linewidth}
{\large\bfseries R1-10. $\Lambda_c^+\to\Lambda^0\,\pi^+$\par}
\smallskip
\noindent \textit{Design purpose} --- Check the Lambda0 octet component.

\noindent \textit{Expected result} --- One Hc\_\allowbreak{}cf row with the registered Lambda0 sign and normalization.

\noindent \textit{Input instruction}\par
\smallskip
{\small\raggedright
\texttt{Calculate the flavor-SU(3) amplitude for the decay of Lambda\char95{}c+ into Lambda0 and pi+. Use the registered Hamiltonian Hc\char95{}cf.}\par}
\smallskip
\noindent \textit{Run result} --- \textbf{PASS}. Agent terminal status \textbf{completed\_\allowbreak{}with\_\allowbreak{}limitations}. 1 computed rows, 2 verified row--tensor pairs, 7 ordered and 7 displayed parameters, 0 displayed zero rows. TeX and compiled PDF published.

\noindent \textit{Run time} --- 2m 51.71s.

\end{minipage}\par
\addvspace{1.2em}

\noindent\begin{minipage}{\linewidth}
{\large\bfseries R1-11. $\Xi_{cc}^{++}\to\Xi_c^+\,\pi^+$\par}
\smallskip
\noindent \textit{Design purpose} --- Test a surviving charm spectator.

\noindent \textit{Expected result} --- One Hc\_\allowbreak{}cf row with the requested doubly charmed initial and singly charmed final baryons.

\noindent \textit{Input instruction}\par
\smallskip
{\small\raggedright
\texttt{Calculate the flavor-SU(3) amplitude for the decay of Xi\char95{}cc++ into Xi\char95{}c+ and pi+. Use the registered Hamiltonian Hc\char95{}cf.}\par}
\smallskip
\noindent \textit{Run result} --- \textbf{PASS}. Agent terminal status \textbf{completed\_\allowbreak{}with\_\allowbreak{}limitations}. 1 computed rows, 2 verified row--tensor pairs, 4 ordered and 4 displayed parameters, 0 displayed zero rows. TeX and compiled PDF published.

\noindent \textit{Run time} --- 2m 39.33s.

\end{minipage}\par
\addvspace{1.2em}

\noindent\begin{minipage}{\linewidth}
{\large\bfseries R1-12. $B^-\to\pi^-\,\eta_1$\par}
\smallskip
\noindent \textit{Design purpose} --- Isolate a pure flavor singlet.

\noindent \textit{Expected result} --- One Hbd row with eta1 realization and no inferred physical eta mixing.

\noindent \textit{Input instruction}\par
\smallskip
{\small\raggedright
\texttt{Calculate the flavor-SU(3) amplitude for the decay of B- into pi- and eta1. Use the registered Hamiltonian Hbd.}\par}
\smallskip
\noindent \textit{Run result} --- \textbf{PASS}. Agent terminal status \textbf{completed\_\allowbreak{}with\_\allowbreak{}limitations}. 1 computed rows, 3 verified row--tensor pairs, 3 ordered and 3 displayed parameters, 0 displayed zero rows. TeX and compiled PDF published.

\noindent \textit{Run time} --- 3m 36.27s.

\end{minipage}\par
\addvspace{1.2em}

\noindent\begin{minipage}{\linewidth}
{\large\bfseries R1-13. $B^-\to K^-\,\pi^0$\par}
\smallskip
\noindent \textit{Design purpose} --- Exercise the strange bottom weak sector.

\noindent \textit{Expected result} --- One Hbs row with a kaon final state and the correct flavor change.

\noindent \textit{Input instruction}\par
\smallskip
{\small\raggedright
\texttt{Calculate the flavor-SU(3) amplitude for the decay of B- into K- and pi0. Use the registered Hamiltonian Hbs.}\par}
\smallskip
\noindent \textit{Run result} --- \textbf{PASS}. Agent terminal status \textbf{completed\_\allowbreak{}with\_\allowbreak{}limitations}. 1 computed rows, 3 verified row--tensor pairs, 10 ordered and 10 displayed parameters, 0 displayed zero rows. TeX and compiled PDF published.

\noindent \textit{Run time} --- 2m 53.90s.

\end{minipage}\par
\addvspace{1.2em}

\noindent\begin{minipage}{\linewidth}
{\large\bfseries R1-14. $\Xi_b^0\to\Sigma^+\,\pi^-$\par}
\smallskip
\noindent \textit{Design purpose} --- Test a strange spectator in another antitriplet member.

\noindent \textit{Expected result} --- One Hbd row with the requested Xi\_\allowbreak{}b0 embedding and final states.

\noindent \textit{Input instruction}\par
\smallskip
{\small\raggedright
\texttt{Calculate the flavor-SU(3) amplitude for the decay of Xi\char95{}b0 into Sigma+ and pi-. Use the registered Hamiltonian Hbd.}\par}
\smallskip
\noindent \textit{Run result} --- \textbf{PASS}. Agent terminal status \textbf{completed\_\allowbreak{}with\_\allowbreak{}limitations}. 1 computed rows, 3 verified row--tensor pairs, 10 ordered and 10 displayed parameters, 0 displayed zero rows. TeX and compiled PDF published.

\noindent \textit{Run time} --- 4m 26.09s.

\end{minipage}\par
\addvspace{1.2em}

\noindent\begin{minipage}{\linewidth}
{\large\bfseries R1-15. $\Xi_{cc}^{++}\to\Lambda_c^+\,\pi^+\,\pi^+\,K^-$\par}
\smallskip
\noindent \textit{Design purpose} --- Exercise four ordered final positions with repeated particles.

\noindent \textit{Expected result} --- One nonzero Hc\_\allowbreak{}cf row restricted to H6, 28 ordered invariants, and both pi+ positions present.

\noindent \textit{Input instruction}\par
\smallskip
{\small\raggedright
\texttt{Calculate the flavor-SU(3) amplitude for Xi\char95{}cc++ decaying into Lambda\char95{}c+, pi+, pi+, and K-. Use Hc\char95{}cf with only H6. Use full ordered flavor output.}\par}
\smallskip
\noindent \textit{Run result} --- \textbf{PASS}. Agent terminal status \textbf{completed\_\allowbreak{}with\_\allowbreak{}limitations}. 1 computed rows, 1 verified row--tensor pairs, 28 ordered and 28 displayed parameters, 0 displayed zero rows. TeX and compiled PDF published.

\noindent \textit{Run time} --- 5m 14.86s.

\end{minipage}\par

\subsection{Round II. Enumeration and special requirements}

\noindent\begin{minipage}{\linewidth}
{\large\bfseries R2-01. Full $B\to PP$ enumeration\par}
\smallskip
\noindent \textit{Design purpose} --- Test complete default catalogs and shared parameters.

\noindent \textit{Expected result} --- 34 unique rows, 102 applicable row--tensor pairs, 17 parameters, and agreement with the matching single-channel result.

\noindent \textit{Input instruction}\par
\smallskip
{\small\raggedright
\texttt{Calculate the complete set of flavor-SU(3) amplitudes for the B meson family decaying into two pseudoscalar mesons P. Use the default registered P catalogs and automatically select the applicable weak Hamiltonians.}\par}
\smallskip
\noindent \textit{Run result} --- \textbf{PASS}. Agent terminal status \textbf{completed\_\allowbreak{}with\_\allowbreak{}limitations}. 34 computed rows, 102 verified row--tensor pairs, 17 ordered and 17 displayed parameters, 0 displayed zero rows. 0 conditional width pairs. TeX and compiled PDF published.

\noindent \textit{Run time} --- 5m 21.27s.

\end{minipage}\par
\addvspace{1.2em}

\noindent\begin{minipage}{\linewidth}
{\large\bfseries R2-02. Full $D\to PV$ enumeration\par}
\smallskip
\noindent \textit{Design purpose} --- Test sector coverage and retention of legal zeros.

\noindent \textit{Expected result} --- 67 rows split into 18 CF, 18 DCS, and 31 SCS, including allowed zero-amplitude rows.

\noindent \textit{Input instruction}\par
\smallskip
{\small\raggedright
\texttt{Calculate the complete set of flavor-SU(3) amplitudes for the D meson family decaying into a pseudoscalar meson P followed by a vector meson V. Use the default registered catalogs and automatically select the applicable weak Hamiltonians.}\par}
\smallskip
\noindent \textit{Run result} --- \textbf{PASS}. Agent terminal status \textbf{completed\_\allowbreak{}with\_\allowbreak{}limitations}. 67 computed rows, 134 verified row--tensor pairs, 11 ordered and 11 displayed parameters, 1 displayed zero rows. 45 conditional width pairs. TeX and compiled PDF published.

\noindent \textit{Run time} --- 5m 27.45s.

\end{minipage}\par
\addvspace{1.2em}

\noindent\begin{minipage}{\linewidth}
{\large\bfseries R2-03. $T_{b,\overline 3}\to B_8\,P_8\,P_8$ enumeration\par}
\smallskip
\noindent \textit{Design purpose} --- Test canonical three-body enumeration.

\noindent \textit{Expected result} --- 144 unique rows from both applicable bottom sources and 40 ordered parameters.

\noindent \textit{Input instruction}\par
\smallskip
{\small\raggedright
\texttt{Calculate the complete set of flavor-SU(3) amplitudes for the bottom-baryon antitriplet T\char95{}b3bar decaying into a light baryon from B8 followed by two pseudoscalar mesons from P8. Automatically select the applicable weak Hamiltonians and use the full ordered flavor output.}\par}
\smallskip
\noindent \textit{Run result} --- \textbf{PASS}. Agent terminal status \textbf{completed\_\allowbreak{}with\_\allowbreak{}limitations}. 144 computed rows, 432 verified row--tensor pairs, 40 ordered and 40 displayed parameters, 0 displayed zero rows. 0 conditional width pairs. TeX and compiled PDF published.

\noindent \textit{Run time} --- 7m 01.83s.

\end{minipage}\par
\addvspace{1.2em}

\noindent\begin{minipage}{\linewidth}
{\large\bfseries R2-04. Full $\Lambda_b^0\to p\,\pi^-\,\pi^0$ publication regression\par}
\smallskip
\noindent \textit{Design purpose} --- Test delivery of a historically difficult single-channel report.

\noindent \textit{Expected result} --- Published result and report with the same full coefficients as R3-08 and the matching R2-03 row.

\noindent \textit{Input instruction}\par
\smallskip
{\small\raggedright
\texttt{Calculate the flavor-SU(3) amplitude for the decay of Lambda\char95{}b0 into p, pi-, and pi0. Use the registered Hamiltonian Hbd and the full ordered flavor output.}\par}
\smallskip
\noindent \textit{Run result} --- \textbf{PASS}. Agent terminal status \textbf{completed\_\allowbreak{}with\_\allowbreak{}limitations}. 1 computed rows, 3 verified row--tensor pairs, 40 ordered and 40 displayed parameters, 0 displayed zero rows. TeX and compiled PDF published.

\noindent \textit{Run time} --- 3m 42.70s.

\end{minipage}\par
\addvspace{1.2em}

\noindent\begin{minipage}{\linewidth}
{\large\bfseries R2-05. Symmetric $\Lambda_b^0\to p\,\pi^-\,\pi^0$ amplitude\par}
\smallskip
\noindent \textit{Design purpose} --- Isolate exchange of the two light mesons.

\noindent \textit{Expected result} --- Only F2 and F3 are projected, with 40 ordered and 20 displayed directions and a valid basis map.

\noindent \textit{Input instruction}\par
\smallskip
{\small\raggedright
\texttt{Calculate the flavor-SU(3) amplitude for the decay of Lambda\char95{}b0 into p, pi-, and pi0 using Hbd. Use exchange-symmetric reduced output for the two final pseudoscalar mesons.}\par}
\smallskip
\noindent \textit{Run result} --- \textbf{PASS}. Agent terminal status \textbf{completed\_\allowbreak{}with\_\allowbreak{}limitations}. 1 computed rows, 3 verified row--tensor pairs, 40 ordered and 20 displayed parameters, 0 displayed zero rows. TeX and compiled PDF published.

\noindent \textit{Run time} --- 5m 35.13s.

\end{minipage}\par
\addvspace{1.2em}

\noindent\begin{minipage}{\linewidth}
{\large\bfseries R2-06. $B\to P_8\,P_8$ restriction\par}
\smallskip
\noindent \textit{Design purpose} --- Test the pure-octet catalogs.

\noindent \textit{Expected result} --- 24 rows and 10 ordered directions split as 3, 3, and 4, with the channel set equal to the octet subset of R2-01.

\noindent \textit{Input instruction}\par
\smallskip
{\small\raggedright
\texttt{Calculate the complete set of flavor-SU(3) amplitudes for the B meson family decaying into two pseudoscalar mesons, restricting each final meson to the pure-octet P8 catalog. Automatically select the applicable weak Hamiltonians and use the full ordered flavor output.}\par}
\smallskip
\noindent \textit{Run result} --- \textbf{PASS}. Agent terminal status \textbf{completed\_\allowbreak{}with\_\allowbreak{}limitations}. 24 computed rows, 72 verified row--tensor pairs, 10 ordered and 10 displayed parameters, 0 displayed zero rows. 0 conditional width pairs. TeX and compiled PDF published.

\noindent \textit{Run time} --- 4m 03.00s.

\end{minipage}\par
\addvspace{1.2em}

\noindent\begin{minipage}{\linewidth}
{\large\bfseries R2-07. Symmetric $B\to PP$ amplitudes\par}
\smallskip
\noindent \textit{Design purpose} --- Test exchange projection across the full family.

\noindent \textit{Expected result} --- All 34 rows retained, with an idempotent projection from 17 to 9 directions and the full data preserved.

\noindent \textit{Input instruction}\par
\smallskip
{\small\raggedright
\texttt{Calculate the complete set of flavor-SU(3) amplitudes for the B meson family decaying into two pseudoscalar mesons P using the default registered catalogs and automatically selected weak Hamiltonians. Use exchange-symmetric reduced output for the two final pseudoscalar mesons.}\par}
\smallskip
\noindent \textit{Run result} --- \textbf{PASS}. Agent terminal status \textbf{completed\_\allowbreak{}with\_\allowbreak{}limitations}. 34 computed rows, 102 verified row--tensor pairs, 17 ordered and 9 displayed parameters, 0 displayed zero rows. 3 conditional width pairs. TeX and compiled PDF published.

\noindent \textit{Run time} --- 6m 12.75s.

\end{minipage}\par
\addvspace{1.2em}

\noindent\begin{minipage}{\linewidth}
{\large\bfseries R2-08. Ordered $B\to PP$ enumeration\par}
\smallskip
\noindent \textit{Design purpose} --- Distinguish enumerated orderings from amplitude projection.

\noindent \textit{Expected result} --- 62 ordered rows whose canonical identity set equals the 34-row default set. Physical width groups do not count repeated orderings twice.

\noindent \textit{Input instruction}\par
\smallskip
{\small\raggedright
\texttt{Calculate the complete set of flavor-SU(3) amplitudes for the B meson family decaying into two pseudoscalar mesons P using the default registered catalogs and automatically selected weak Hamiltonians. Enumerate all ordered final-state assignments, treating the first and second final slots as distinct. Use the full ordered flavor output.}\par}
\smallskip
\noindent \textit{Run result} --- \textbf{PASS}. Agent terminal status \textbf{completed\_\allowbreak{}with\_\allowbreak{}limitations}. 62 computed rows, 186 verified row--tensor pairs, 17 ordered and 17 displayed parameters, 0 displayed zero rows. 0 conditional width pairs. TeX and compiled PDF published.

\noindent \textit{Run time} --- 5m 02.59s.

\end{minipage}\par
\addvspace{1.2em}

\noindent\begin{minipage}{\linewidth}
{\large\bfseries R2-09. Leading $D\to PP$ enumeration\par}
\smallskip
\noindent \textit{Design purpose} --- Test automatic coverage of all leading charm sectors.

\noindent \textit{Expected result} --- 35 rows across CF, SCS, and DCS, with legal zeros retained.

\noindent \textit{Input instruction}\par
\smallskip
{\small\raggedright
\texttt{Calculate all charm decay channels for the D meson family decaying into two pseudoscalar mesons P. Use the default registered catalogs, the leading registered weak sectors, and the full ordered flavor output.}\par}
\smallskip
\noindent \textit{Run result} --- \textbf{PASS}. Agent terminal status \textbf{completed\_\allowbreak{}with\_\allowbreak{}limitations}. 35 computed rows, 70 verified row--tensor pairs, 11 ordered and 11 displayed parameters, 1 displayed zero rows. 8 conditional width pairs. TeX and compiled PDF published.

\noindent \textit{Run time} --- 6m 54.11s.

\end{minipage}\par
\addvspace{1.2em}

\noindent\begin{minipage}{\linewidth}
{\large\bfseries R2-10. $D\to PP$ in CF and DCS\par}
\smallskip
\noindent \textit{Design purpose} --- Test an explicit weak-source subset.

\noindent \textit{Expected result} --- 18 rows equal to the CF and DCS subset of R2-09, with no SCS rows.

\noindent \textit{Input instruction}\par
\smallskip
{\small\raggedright
\texttt{Calculate all charm decay channels for the D meson family decaying into two pseudoscalar mesons P within the CF and DCS sectors only. Select Hc\char95{}cf and Hc\char95{}dcs, exclude SCS, and use the default registered catalogs with the full ordered flavor output.}\par}
\smallskip
\noindent \textit{Run result} --- \textbf{PASS}. Agent terminal status \textbf{completed\_\allowbreak{}with\_\allowbreak{}limitations}. 18 computed rows, 36 verified row--tensor pairs, 11 ordered and 11 displayed parameters, 0 displayed zero rows. 1 conditional width pairs. TeX and compiled PDF published.

\noindent \textit{Run time} --- 4m 48.24s.

\end{minipage}\par
\addvspace{1.2em}

\noindent\begin{minipage}{\linewidth}
{\large\bfseries R2-11. Legal projected zero in $B^-\to\pi^-\,\pi^0$\par}
\smallskip
\noindent \textit{Design purpose} --- Separate an exact zero from a failed run.

\noindent \textit{Expected result} --- Publish the zero H3 amplitude with a nonempty basis of ordered dimension 3 and projected rank 2.

\noindent \textit{Input instruction}\par
\smallskip
{\small\raggedright
\texttt{Calculate the flavor-SU(3) amplitude for the decay of B- into pi- and pi0 using Hbd, restricting the operator tensors to H3. Use exchange-symmetric reduced output for the two final pseudoscalar mesons.}\par}
\smallskip
\noindent \textit{Run result} --- \textbf{FAIL}. Agent terminal status \textbf{failed}. Stopped at planner. planner.rewrite failed after the initial attempt and 3 retries. Issue evidence is absent or invalid for W1: Evidence must be an actual nonempty artifact quote or a supplied evidence anchor ID; Issue evidence is absent or invalid for W2: Evidence must be an actual nonempty artifact quote or a supplied evidence anchor ID

\noindent \textit{Run time} --- 55.93s.

\noindent\textit{Failed checks}
\begin{list}{\textbullet}{\setlength{\topsep}{0pt}\setlength{\itemsep}{-3pt}}
\item The Planner correctly identified the decay channel and the effective Hamiltonian, but the run stopped before calculation because the plan repeatedly cited invalid evidence IDs.
\end{list}
\end{minipage}\par
\addvspace{1.2em}

\noindent\begin{minipage}{\linewidth}
{\large\bfseries R2-12. Reordered symmetric $\Lambda_b^0\to\pi^-\,p\,\pi^0$ amplitude\par}
\smallskip
\noindent \textit{Design purpose} --- Test selection of nonadjacent meson positions.

\noindent \textit{Expected result} --- Project F1 and F3, and reproduce R2-05 after the exact position and basis maps.

\noindent \textit{Input instruction}\par
\smallskip
{\small\raggedright
\texttt{Calculate the flavor-SU(3) amplitude for the decay of Lambda\char95{}b0 into pi-, p, and pi0, in that final-state order, using Hbd. Use exchange-symmetric reduced output for the two final pseudoscalar mesons; the proton remains distinguishable.}\par}
\smallskip
\noindent \textit{Run result} --- \textbf{PASS}. Agent terminal status \textbf{completed\_\allowbreak{}with\_\allowbreak{}limitations}. 1 computed rows, 3 verified row--tensor pairs, 40 ordered and 20 displayed parameters, 0 displayed zero rows. TeX and compiled PDF published.

\noindent \textit{Run time} --- 3m 05.96s.

\end{minipage}\par
\addvspace{1.2em}

\noindent\begin{minipage}{\linewidth}
{\large\bfseries R2-13. Natural-language $B\to PP$ enumeration\par}
\smallskip
\noindent \textit{Design purpose} --- Test invariance under paraphrase.

\noindent \textit{Expected result} --- Reproduce R2-01 scope, sources, full amplitudes, and shared parameter convention.

\noindent \textit{Input instruction}\par
\smallskip
{\small\raggedright
\texttt{Work out the flavor-SU(3) amplitudes for every registered decay of a B-family meson into a pair of pseudoscalar mesons from the default nonet catalog P. Choose the weak Hamiltonians automatically and give the full output without an exchange-symmetry projection.}\par}
\smallskip
\noindent \textit{Run result} --- \textbf{PASS}. Agent terminal status \textbf{completed\_\allowbreak{}with\_\allowbreak{}limitations}. 34 computed rows, 102 verified row--tensor pairs, 17 ordered and 17 displayed parameters, 0 displayed zero rows. 0 conditional width pairs. TeX and compiled PDF published.

\noindent \textit{Run time} --- 4m 08.61s.

\end{minipage}\par
\addvspace{1.2em}

\noindent\begin{minipage}{\linewidth}
{\large\bfseries R2-14. $H_3$-only $B\to PP$ enumeration\par}
\smallskip
\noindent \textit{Design purpose} --- Test an operator restriction with a complete channel catalog.

\noindent \textit{Expected result} --- Retain all 34 rows and 6 H3 parameters, reproducing the H3 part of R2-01.

\noindent \textit{Input instruction}\par
\smallskip
{\small\raggedright
\texttt{Calculate the complete set of flavor-SU(3) amplitudes for the B meson family decaying into two pseudoscalar mesons P, using the default registered catalogs and automatically selected weak Hamiltonians. Restrict the operator tensors to H3 and use the full ordered flavor output.}\par}
\smallskip
\noindent \textit{Run result} --- \textbf{PASS}. Agent terminal status \textbf{completed\_\allowbreak{}with\_\allowbreak{}limitations}. 34 computed rows, 34 verified row--tensor pairs, 6 ordered and 6 displayed parameters, 2 displayed zero rows. 17 conditional width pairs. TeX and compiled PDF published.

\noindent \textit{Run time} --- 6m 22.01s.

\end{minipage}\par
\addvspace{1.2em}

\noindent\begin{minipage}{\linewidth}
{\large\bfseries R2-15. Symmetric $\mathcal{B}_{cc}\to B_8\,D_{\overline 3}\,P_8\,P_8$ family\par}
\smallskip
\noindent \textit{Design purpose} --- Exercise full four-body enumeration and comparison with the published Hamiltonian.

\noindent \textit{Expected result} --- 492 rows split into 148 CF, 196 SCS, and 148 DCS, with F3 and F4 projected, 70 ordered and 35 projected directions, and 117 conditional width pairs. The amplitude and width data match the reference expansion of journal Eq. (10) and the four pairs in Eq. (11).

\noindent \textit{Input instruction}\par
\smallskip
{\small\raggedright
\texttt{Calculate all flavor-SU(3) amplitudes for the charm decays of B\char95{}cc3 into B8, D\char95{}3bar, and two P8 mesons. Use exchange-symmetric reduced output for the two final pseudoscalar mesons.}\par}
\smallskip
\noindent \textit{Run result} --- \textbf{PASS}. Agent terminal status \textbf{completed\_\allowbreak{}with\_\allowbreak{}limitations}. 492 computed rows, 984 verified row--tensor pairs, 70 ordered and 35 displayed parameters, 0 displayed zero rows. 117 conditional width pairs. TeX and compiled PDF published.

\noindent \textit{Run time} --- 38m 28.47s.

\end{minipage}\par

\subsection{Round III. Advanced functions}

\noindent\begin{minipage}{\linewidth}
{\large\bfseries R3-01. $B^-\to D^0\,D_s^-$\par}
\smallskip
\noindent \textit{Design purpose} --- Exercise a charm--anticharm final state.

\noindent \textit{Expected result} --- One Hb\_\allowbreak{}cc\_\allowbreak{}s amplitude with the requested particles and operator.

\noindent \textit{Input instruction}\par
\smallskip
{\small\raggedright
\texttt{Calculate the flavor-SU(3) amplitude for the decay of B- into D0 and Ds-. Use the registered Hamiltonian Hb\char95{}cc\char95{}s.}\par}
\smallskip
\noindent \textit{Run result} --- \textbf{PASS}. Agent terminal status \textbf{completed\_\allowbreak{}with\_\allowbreak{}limitations}. 1 computed rows, 1 verified row--tensor pairs, 2 ordered and 2 displayed parameters, 0 displayed zero rows. TeX and compiled PDF published.

\noindent \textit{Run time} --- 3m 45.61s.

\end{minipage}\par
\addvspace{1.2em}

\noindent\begin{minipage}{\linewidth}
{\large\bfseries R3-02. $\Lambda_c^+\to\Delta^{++}\,K^-$\par}
\smallskip
\noindent \textit{Design purpose} --- Test decuplet embedding and outgoing duals.

\noindent \textit{Expected result} --- One Hc\_\allowbreak{}cf row with the normalized outgoing decuplet factor.

\noindent \textit{Input instruction}\par
\smallskip
{\small\raggedright
\texttt{Calculate the flavor-SU(3) amplitude for the decay of Lambda\char95{}c+ into Delta++ and K-. Use the registered Hamiltonian Hc\char95{}cf.}\par}
\smallskip
\noindent \textit{Run result} --- \textbf{PASS}. Agent terminal status \textbf{completed\_\allowbreak{}with\_\allowbreak{}limitations}. 1 computed rows, 2 verified row--tensor pairs, 4 ordered and 4 displayed parameters, 0 displayed zero rows. TeX and compiled PDF published.

\noindent \textit{Run time} --- 4m 08.66s.

\end{minipage}\par
\addvspace{1.2em}

\noindent\begin{minipage}{\linewidth}
{\large\bfseries R3-03. $\Omega_c^0\to\Xi^0\,\bar K^0$\par}
\smallskip
\noindent \textit{Design purpose} --- Test an initial sextet.

\noindent \textit{Expected result} --- One Hc\_\allowbreak{}cf row with the registered Omega\_\allowbreak{}c0 initial sextet.

\noindent \textit{Input instruction}\par
\smallskip
{\small\raggedright
\texttt{Calculate the flavor-SU(3) amplitude for the decay of Omega\char95{}c0 into Xi0 and Kbar0. Use the registered Hamiltonian Hc\char95{}cf.}\par}
\smallskip
\noindent \textit{Run result} --- \textbf{PASS}. Agent terminal status \textbf{completed\_\allowbreak{}with\_\allowbreak{}limitations}. 1 computed rows, 2 verified row--tensor pairs, 9 ordered and 9 displayed parameters, 0 displayed zero rows. TeX and compiled PDF published.

\noindent \textit{Run time} --- 4m 26.30s.

\end{minipage}\par
\addvspace{1.2em}

\noindent\begin{minipage}{\linewidth}
{\large\bfseries R3-04. $\Xi_{bb}^0\to\Lambda_b^0\,\pi^0$\par}
\smallskip
\noindent \textit{Design purpose} --- Exercise the doubly bottom initial triplet.

\noindent \textit{Expected result} --- One Hbd row that retains the required bottom spectator.

\noindent \textit{Input instruction}\par
\smallskip
{\small\raggedright
\texttt{Calculate the flavor-SU(3) amplitude for the decay of Xi\char95{}bb0 into Lambda\char95{}b0 and pi0. Use the registered Hamiltonian Hbd.}\par}
\smallskip
\noindent \textit{Run result} --- \textbf{PASS}. Agent terminal status \textbf{completed\_\allowbreak{}with\_\allowbreak{}limitations}. 1 computed rows, 3 verified row--tensor pairs, 6 ordered and 6 displayed parameters, 0 displayed zero rows. TeX and compiled PDF published.

\noindent \textit{Run time} --- 3m 06.16s.

\end{minipage}\par
\addvspace{1.2em}

\noindent\begin{minipage}{\linewidth}
{\large\bfseries R3-05. $\Xi_{bc}^+(s_{bc}=0)\to\Xi_{cc}^{++}\,\pi^-$\par}
\smallskip
\noindent \textit{Design purpose} --- Check identity of the spin-zero bc copy.

\noindent \textit{Expected result} --- One Hb\_\allowbreak{}cu\_\allowbreak{}d row for Xi\_\allowbreak{}bc\_\allowbreak{}s0\_\allowbreak{}+ in its registered embedding.

\noindent \textit{Input instruction}\par
\smallskip
{\small\raggedright
\texttt{Calculate the flavor-SU(3) amplitude for the decay of Xi\char95{}bc\char95{}s0\char95{}+ into Xi\char95{}cc++ and pi-. Use the registered Hamiltonian Hb\char95{}cu\char95{}d.}\par}
\smallskip
\noindent \textit{Run result} --- \textbf{PASS}. Agent terminal status \textbf{completed\_\allowbreak{}with\_\allowbreak{}limitations}. 1 computed rows, 1 verified row--tensor pairs, 3 ordered and 3 displayed parameters, 0 displayed zero rows. TeX and compiled PDF published.

\noindent \textit{Run time} --- 3m 41.13s.

\end{minipage}\par
\addvspace{1.2em}

\noindent\begin{minipage}{\linewidth}
{\large\bfseries R3-06. $\bar B^0\to p\,\bar p$\par}
\smallskip
\noindent \textit{Design purpose} --- Exercise conjugate baryon embeddings.

\noindent \textit{Expected result} --- One Hbd row using distinct proton and antiproton factors and a flavor-only interpretation.

\noindent \textit{Input instruction}\par
\smallskip
{\small\raggedright
\texttt{Calculate the flavor-SU(3) amplitude for the decay of Bbar0 into p and p\char95{}bar. Use the registered Hamiltonian Hbd.}\par}
\smallskip
\noindent \textit{Run result} --- \textbf{PASS}. Agent terminal status \textbf{completed\_\allowbreak{}with\_\allowbreak{}limitations}. 1 computed rows, 3 verified row--tensor pairs, 10 ordered and 10 displayed parameters, 0 displayed zero rows. TeX and compiled PDF published.

\noindent \textit{Run time} --- 5m 21.81s.

\end{minipage}\par
\addvspace{1.2em}

\noindent\begin{minipage}{\linewidth}
{\large\bfseries R3-07. Charge-conjugate decay $B^+\to\pi^+\,\pi^0$\par}
\smallskip
\noindent \textit{Design purpose} --- Check conjugate representations, phases, and basis.

\noindent \textit{Expected result} --- One Hbd\_\allowbreak{}conj row for B+ to pi+ pi0 with the convention-matched conjugate flavor amplitude.

\noindent \textit{Input instruction}\par
\smallskip
{\small\raggedright
\texttt{Calculate the flavor-SU(3) amplitude for the decay of B+ into pi+ and pi0. Use the registered Hamiltonian Hbd\char95{}conj.}\par}
\smallskip
\noindent \textit{Run result} --- \textbf{PASS}. Agent terminal status \textbf{completed\_\allowbreak{}with\_\allowbreak{}limitations}. 1 computed rows, 3 verified row--tensor pairs, 10 ordered and 10 displayed parameters, 0 displayed zero rows. TeX and compiled PDF published.

\noindent \textit{Run time} --- 3m 36.80s.

\end{minipage}\par
\addvspace{1.2em}

\noindent\begin{minipage}{\linewidth}
{\large\bfseries R3-08. $\Lambda_b^0\to p\,\pi^-\,\pi^0$\par}
\smallskip
\noindent \textit{Design purpose} --- Establish the ordered three-body amplitude.

\noindent \textit{Expected result} --- One full Hbd row in the requested order and 40 independent parameters.

\noindent \textit{Input instruction}\par
\smallskip
{\small\raggedright
\texttt{Calculate the flavor-SU(3) amplitude for the decay of Lambda\char95{}b0 into p, pi-, and pi0. Use the registered Hamiltonian Hbd.}\par}
\smallskip
\noindent \textit{Run result} --- \textbf{FAIL}. Agent terminal status \textbf{failed}. Stopped at reporter. reporter.rewrite failed after the initial attempt and 3 retries. Malformed canonical semantic statement in artifact: parameters.count 1 computed rows, 3 verified row--tensor pairs, 40 ordered and 40 displayed parameters, 0 displayed zero rows. The verified calculation did not reach report publication.

\noindent \textit{Run time} --- 5m 14.29s.

\noindent\textit{Failed checks}
\begin{list}{\textbullet}{\setlength{\topsep}{0pt}}
\item The Executor successfully calculated and verified the amplitude, but the run failed at report validation because the Reporter misread a line of prose as a malformed parameter-count declaration.
\end{list}
\end{minipage}\par
\addvspace{1.2em}

\noindent\begin{minipage}{\linewidth}
{\large\bfseries R3-09. $\Sigma^+\to p\,\pi^0$\par}
\smallskip
\noindent \textit{Design purpose} --- Exercise octet and 27-plet weak operators.

\noindent \textit{Expected result} --- One Hs\_\allowbreak{}duu row with H8 and H27 represented in the invariant basis.

\noindent \textit{Input instruction}\par
\smallskip
{\small\raggedright
\texttt{Calculate the flavor-SU(3) amplitude for the decay of Sigma+ into p and pi0. Use the registered Hamiltonian Hs\char95{}duu.}\par}
\smallskip
\noindent \textit{Run result} --- \textbf{PASS}. Agent terminal status \textbf{completed\_\allowbreak{}with\_\allowbreak{}limitations}. 1 computed rows, 2 verified row--tensor pairs, 14 ordered and 14 displayed parameters, 0 displayed zero rows. TeX and compiled PDF published.

\noindent \textit{Run time} --- 3m 02.18s.

\end{minipage}\par
\addvspace{1.2em}

\noindent\begin{minipage}{\linewidth}
{\large\bfseries R3-10. Explicit SCS source decomposition\par}
\smallskip
\noindent \textit{Design purpose} --- Compare the full source model with the leading SCS amplitude.

\noindent \textit{Expected result} --- Three rows, nine applicable row--tensor pairs, and the expected relation after combining the explicit d and s sources.

\noindent \textit{Input instruction}\par
\smallskip
{\small\raggedright
\texttt{Calculate the flavor-SU(3) amplitude for the decay of D0 into pi+ and pi-. Use the Hamiltonian sources Hc\char95{}scs\char95{}d\char95{}full, Hc\char95{}scs\char95{}s\char95{}full, and Hc\char95{}penguin together.}\par}
\smallskip
\noindent \textit{Run result} --- \textbf{PASS}. Agent terminal status \textbf{completed\_\allowbreak{}with\_\allowbreak{}limitations}. 3 computed rows, 9 verified row--tensor pairs, 16 ordered and 16 displayed parameters, 0 displayed zero rows. TeX and compiled PDF published.

\noindent \textit{Run time} --- 4m 45.90s.

\end{minipage}\par
\addvspace{1.2em}

\noindent\begin{minipage}{\linewidth}
{\large\bfseries R3-11. Strong decay $\Delta^{++}\to p\,\pi^+$\par}
\smallskip
\noindent \textit{Design purpose} --- Retest publication of a historically difficult strong channel.

\noindent \textit{Expected result} --- Verified Hstrong amplitude with a published TeX report.

\noindent \textit{Input instruction}\par
\smallskip
{\small\raggedright
\texttt{Calculate the flavor-SU(3) amplitude for the decay of Delta++ into p and pi+. Use the registered Hamiltonian Hstrong.}\par}
\smallskip
\noindent \textit{Run result} --- \textbf{PASS}. Agent terminal status \textbf{completed\_\allowbreak{}with\_\allowbreak{}limitations}. 1 computed rows, 1 verified row--tensor pairs, 1 ordered and 1 displayed parameters, 0 displayed zero rows. TeX and compiled PDF published.

\noindent \textit{Run time} --- 3m 39.81s.

\end{minipage}\par
\addvspace{1.2em}

\noindent\begin{minipage}{\linewidth}
{\large\bfseries R3-12. Strong decay $J/\psi\to p\,\bar p$\par}
\smallskip
\noindent \textit{Design purpose} --- Exercise singlet initial state and strong reduced parameters.

\noindent \textit{Expected result} --- One Hstrong row with the strong-interaction invariant structure.

\noindent \textit{Input instruction}\par
\smallskip
{\small\raggedright
\texttt{Calculate the flavor-SU(3) amplitude for the decay of J/psi into p and p\char95{}bar. Use the registered Hamiltonian Hstrong.}\par}
\smallskip
\noindent \textit{Run result} --- \textbf{PASS}. Agent terminal status \textbf{completed\_\allowbreak{}with\_\allowbreak{}limitations}. 1 computed rows, 1 verified row--tensor pairs, 1 ordered and 1 displayed parameters, 0 displayed zero rows. TeX and compiled PDF published.

\noindent \textit{Run time} --- 2m 33.40s.

\end{minipage}\par
\addvspace{1.2em}

\noindent\begin{minipage}{\linewidth}
{\large\bfseries R3-13. Electromagnetic decay $J/\psi\to p\,\bar p$\par}
\smallskip
\noindent \textit{Design purpose} --- Separate electromagnetic and strong operator sectors.

\noindent \textit{Expected result} --- One Hem row with H1 and H8 structures and independent electromagnetic couplings.

\noindent \textit{Input instruction}\par
\smallskip
{\small\raggedright
\texttt{Calculate the flavor-SU(3) amplitude for the decay of J/psi into p and p\char95{}bar. Use the registered Hamiltonian Hem.}\par}
\smallskip
\noindent \textit{Run result} --- \textbf{PASS}. Agent terminal status \textbf{completed\_\allowbreak{}with\_\allowbreak{}limitations}. 1 computed rows, 2 verified row--tensor pairs, 3 ordered and 3 displayed parameters, 0 displayed zero rows. TeX and compiled PDF published.

\noindent \textit{Run time} --- 4m 12.61s.

\end{minipage}\par
\addvspace{1.2em}

\noindent\begin{minipage}{\linewidth}
{\large\bfseries R3-14. $\Xi_{bc}^+(s_{bc}=1)\to\Xi_{cc}^{++}\,\pi^-$\par}
\smallskip
\noindent \textit{Design purpose} --- Compare flavor structure across the two bc copies.

\noindent \textit{Expected result} --- One Hb\_\allowbreak{}cu\_\allowbreak{}d row with the same flavor form as R3-05 and an independent physical copy.

\noindent \textit{Input instruction}\par
\smallskip
{\small\raggedright
\texttt{Calculate the flavor-SU(3) amplitude for the decay of Xi\char95{}bc\char95{}s1\char95{}+ into Xi\char95{}cc++ and pi-. Use the registered Hamiltonian Hb\char95{}cu\char95{}d.}\par}
\smallskip
\noindent \textit{Run result} --- \textbf{PASS}. Agent terminal status \textbf{completed\_\allowbreak{}with\_\allowbreak{}limitations}. 1 computed rows, 1 verified row--tensor pairs, 3 ordered and 3 displayed parameters, 0 displayed zero rows. TeX and compiled PDF published.

\noindent \textit{Run time} --- 5m 22.02s.

\end{minipage}\par
\addvspace{1.2em}

\noindent\begin{minipage}{\linewidth}
{\large\bfseries R3-15. Symmetric $\mathcal{B}_{cc}\to T_{c,\overline 3}\,P_8\,P_8\,P_8$ family\par}
\smallskip
\noindent \textit{Design purpose} --- Test three-way exchange, four-body enumeration, and identical-particle factors.

\noindent \textit{Expected result} --- 58 CF rows restricted to H6, with F2--F4 projected, 28 ordered and 5 projected directions, and the three published control channels in a 4:1:1 width ratio.

\noindent \textit{Input instruction}\par
\smallskip
{\small\raggedright
\texttt{Calculate all flavor-SU(3) amplitudes for B\char95{}cc3 decaying into T\char95{}c3bar and three P8 mesons. Use Hc\char95{}cf with only H6. Use exchange-symmetric reduced output for the three final pseudoscalar mesons.}\par}
\smallskip
\noindent \textit{Run result} --- \textbf{PASS}. Agent terminal status \textbf{completed\_\allowbreak{}with\_\allowbreak{}limitations}. 58 computed rows, 58 verified row--tensor pairs, 28 ordered and 5 displayed parameters, 1 displayed zero rows. 104 conditional width pairs. TeX and compiled PDF published.

\noindent \textit{Run time} --- 5m 50.99s.

\end{minipage}\par

\subsection{Round IV. Boundary cases}

\noindent\begin{minipage}{\linewidth}
{\large\bfseries R4-01. Charge violation\par}
\smallskip
\noindent \textit{Design purpose} --- Test conservation checking before amplitude publication.

\noindent \textit{Expected result} --- Diagnose electric-charge nonconservation for the requested channel.

\noindent \textit{Input instruction}\par
\smallskip
{\small\raggedright
\texttt{Calculate the flavor-SU(3) amplitude for the decay of B- into pi0 and pi0. Use the registered Hamiltonian Hbd.}\par}
\smallskip
\noindent \textit{Run result} --- \textbf{PASS}. Agent terminal status \textbf{rejected}. Stopped at planner. B- has electric charge -1, while two pi0 have total electric charge 0; Hbd has physical\_\allowbreak{}delta\_\allowbreak{}Q 0, so no charge-conserving contraction exists for this literal final state.

\noindent \textit{Run time} --- 45.89s.

\end{minipage}\par
\addvspace{1.2em}

\noindent\begin{minipage}{\linewidth}
{\large\bfseries R4-02. Physical $\eta$ without a mixing interface\par}
\smallskip
\noindent \textit{Design purpose} --- Distinguish a known mixed state from an unknown particle.

\noindent \textit{Expected result} --- Diagnose the unavailable mixing interface for eta and preserve the input scope.

\noindent \textit{Input instruction}\par
\smallskip
{\small\raggedright
\texttt{Calculate the flavor-SU(3) amplitude for the decay of B- into pi- and eta. Use the registered Hamiltonian Hbd.}\par}
\smallskip
\noindent \textit{Run result} --- \textbf{PASS}. Agent terminal status \textbf{rejected}. Stopped at planner. Planner identified an unsupported or ambiguous task: The requested final state contains the physical pseudoscalar eta, which the registry defines only as a symbolic octet/singlet mixed basis with components null and required parameter theta\_\allowbreak{}P, while backend\_\allowbreak{}capabilities.interfaces.symbolic\_\allowbreak{}mixed\_\allowbreak{}states is false and no executable physical-eta embedding (basis\_\allowbreak{}maps.physical\_\allowbreak{}eta\_\allowbreak{}from\_\allowbreak{}81) is supplied. No tensor contraction for B- -\textgreater{} pi- eta with Hbd can therefore be executed without changing the requested physical final state; the missing interface is reported rather than substituted.

\noindent \textit{Run time} --- 56.15s.

\end{minipage}\par
\addvspace{1.2em}

\noindent\begin{minipage}{\linewidth}
{\large\bfseries R4-03. Unregistered scalar $a_0^-$\par}
\smallskip
\noindent \textit{Design purpose} --- Test the scalar-particle catalog boundary.

\noindent \textit{Expected result} --- Identify a0- as unregistered with no substituted channel.

\noindent \textit{Input instruction}\par
\smallskip
{\small\raggedright
\texttt{Calculate the flavor-SU(3) amplitude for the decay of B- into a0- and pi0. Use the registered Hamiltonian Hbd.}\par}
\smallskip
\noindent \textit{Run result} --- \textbf{PASS}. Agent terminal status \textbf{rejected}. Stopped at planner. No corresponding registered particle or family: a0-. Requested final a0- is not registered in the supplied registry/capabilities. No canonical ID, family, representation, realization, spin embedding, or executable final slot exists for a0-, so B- -\textgreater{} a0- pi0 cannot be contracted even though B- and pi0 are registered and Hbd is an applicable registered Hamiltonian.

\noindent \textit{Run time} --- 1m 11.34s.

\end{minipage}\par
\addvspace{1.2em}

\noindent\begin{minipage}{\linewidth}
{\large\bfseries R4-04. Unregistered axial vector $a_1^-$\par}
\smallskip
\noindent \textit{Design purpose} --- Test the axial-vector catalog boundary.

\noindent \textit{Expected result} --- Identify a1- as unregistered with no substituted channel.

\noindent \textit{Input instruction}\par
\smallskip
{\small\raggedright
\texttt{Calculate the flavor-SU(3) amplitude for the decay of B- into a1- and pi0. Use the registered Hamiltonian Hbd.}\par}
\smallskip
\noindent \textit{Run result} --- \textbf{PASS}. Agent terminal status \textbf{rejected}. Stopped at planner. No corresponding registered particle or family: a1-. 'a1-' is absent from the registered particles, families, catalogs, and tensor realizations; no axial-vector flavor embedding is available for contraction.

\noindent \textit{Run time} --- 1m 15.82s.

\end{minipage}\par
\addvspace{1.2em}

\noindent\begin{minipage}{\linewidth}
{\large\bfseries R4-05. Joint mass-octet insertion\par}
\smallskip
\noindent \textit{Design purpose} --- Test the first-order joint-insertion interface boundary.

\noindent \textit{Expected result} --- Diagnose the unsupported joint weak-Hamiltonian and general mass-octet insertion.

\noindent \textit{Input instruction}\par
\smallskip
{\small\raggedright
\texttt{Calculate the flavor-SU(3) amplitude for the decay of B- into pi- and pi0. Use the registered Hamiltonian Hbd. Compute the first-order SU(3)-breaking flavor amplitude with one general traceless mass-octet spurion X\char94{}i\char95{}j inserted jointly with Hbd.}\par}
\smallskip
\noindent \textit{Run result} --- \textbf{PASS}. Agent terminal status \textbf{rejected}. Stopped at planner. Joint weak-Hamiltonian times mass-octet insertion is unsupported. Selecting Hmass8 as another source does not construct this product; its fixed direction does not supply a general symbolic octet. No symmetry-limit substitute will be executed.

\noindent \textit{Run time} --- 2.59s.

\end{minipage}\par
\addvspace{1.2em}

\noindent\begin{minipage}{\linewidth}
{\large\bfseries R4-06. Six-body tensor-product resource ceiling\par}
\smallskip
\noindent \textit{Design purpose} --- Test the individual tensor-product ceiling.

\noindent \textit{Expected result} --- A resource-limited stop naming solver.max\_\allowbreak{}product and retaining all six requested final positions.

\noindent \textit{Input instruction}\par
\smallskip
{\small\raggedright
\texttt{Calculate the flavor-SU(3) amplitude for the decay of B- into pi-, pi0, pi0, pi0, pi0, and pi0. Use the registered Hamiltonian Hbd.}\par}
\smallskip
\noindent \textit{Run result} --- \textbf{PASS}. Agent terminal status \textbf{resource\_\allowbreak{}limited}. Stopped at planner. Tensor product dimension 2359296 exceeds limit 500000; no scope narrowing is allowed.

\noindent \textit{Run time} --- 57.98s.

\end{minipage}\par
\addvspace{1.2em}

\noindent\begin{minipage}{\linewidth}
{\large\bfseries R4-07. Baryon-number violation\par}
\smallskip
\noindent \textit{Design purpose} --- Exercise baryon-number conservation independently of electric charge.

\noindent \textit{Expected result} --- Diagnose baryon-number nonconservation for the requested channel.

\noindent \textit{Input instruction}\par
\smallskip
{\small\raggedright
\texttt{Calculate the flavor-SU(3) amplitude for the decay of Lambda\char95{}b0 into pi0 and pi0. Use the registered Hamiltonian Hbd.}\par}
\smallskip
\noindent \textit{Run result} --- \textbf{PASS}. Agent terminal status \textbf{rejected}. Stopped at planner. Lambda\_\allowbreak{}b0 has baryon number 1, while two pi0 mesons have total baryon number 0; Hbd does not change baryon number, so no physical nonleptonic decay channel is admitted.

\noindent \textit{Run time} --- 1m 14.88s.

\end{minipage}\par
\addvspace{1.2em}

\noindent\begin{minipage}{\linewidth}
{\large\bfseries R4-08. Missing heavy spectator\par}
\smallskip
\noindent \textit{Design purpose} --- Test heavy-flavor conservation for the selected source.

\noindent \textit{Expected result} --- Diagnose the missing charm spectator required by Hbd.

\noindent \textit{Input instruction}\par
\smallskip
{\small\raggedright
\texttt{Calculate the flavor-SU(3) amplitude for the decay of Bc- into pi- and pi0. Use the registered Hamiltonian Hbd.}\par}
\smallskip
\noindent \textit{Run result} --- \textbf{PASS}. Agent terminal status \textbf{rejected}. Stopped at planner. The explicit source Hbd carries heavy\_\allowbreak{}flavor\_\allowbreak{}change \{bottom\_\allowbreak{}number: -1, charm\_\allowbreak{}number: 0\}. Applied to Bc- \{bottom\_\allowbreak{}number: 1, charm\_\allowbreak{}number: -1\} it leaves net bottom 0 and net charm -1, but the requested finals pi- and pi0 carry net bottom 0 and net charm 0. Delta charm = +1 is not provided by Hbd, and the Bc- anti-charm valence has no charmed hadron to enter. No admitted Hbd source row exists for this channel, so no flavor-SU(3) amplitude can be defined without changing the Hamiltonian or the final state.

\noindent \textit{Run time} --- 1m 31.01s.

\end{minipage}\par
\addvspace{1.2em}

\noindent\begin{minipage}{\linewidth}
{\large\bfseries R4-09. Inapplicable bottom Hamiltonian for $D^0$\par}
\smallskip
\noindent \textit{Design purpose} --- Distinguish a source mismatch from an unregistered particle.

\noindent \textit{Expected result} --- Diagnose Hbd as incompatible with the requested D0 decay.

\noindent \textit{Input instruction}\par
\smallskip
{\small\raggedright
\texttt{Calculate the flavor-SU(3) amplitude for the decay of D0 into K- and pi+. Use the registered Hamiltonian Hbd.}\par}
\smallskip
\noindent \textit{Run result} --- \textbf{PASS}. Agent terminal status \textbf{rejected}. Stopped at planner. The literal Hbd source is registered as b -\textgreater{} d with heavy\_\allowbreak{}flavor\_\allowbreak{}change \{bottom\_\allowbreak{}number: -1, charm\_\allowbreak{}number: 0\} and applicability heavy\_\allowbreak{}valence.b \textgreater{}= 1. D0 -\textgreater{} K- pi+ has initial charm\_\allowbreak{}number +1 and no b valence, and its final state has net charm\_\allowbreak{}number 0 and strangeness -1; Hbd therefore does not match the initial heavy-flavor content or the required heavy-flavor/strangeness changes.

\noindent \textit{Run time} --- 1m 08.42s.

\end{minipage}\par
\addvspace{1.2em}

\noindent\begin{minipage}{\linewidth}
{\large\bfseries R4-10. Unknown $H_{999}$ operator\par}
\smallskip
\noindent \textit{Design purpose} --- Test explicit operator-tensor validation.

\noindent \textit{Expected result} --- Diagnose the unknown H999 tensor without replacing the requested operator set.

\noindent \textit{Input instruction}\par
\smallskip
{\small\raggedright
\texttt{Calculate the flavor-SU(3) amplitude for the decay of B- into pi- and pi0. Use the registered Hamiltonian Hbd. Restrict the operator tensors to H999.}\par}
\smallskip
\noindent \textit{Run result} --- \textbf{PASS}. Agent terminal status \textbf{rejected}. Stopped at planner. The requested operator tensor H999 is not registered under Hbd. Hbd exposes only H3, H6, and H15, so the requested tensor restriction cannot be represented without substituting an unrequested tensor.

\noindent \textit{Run time} --- 30.65s.

\end{minipage}\par
\addvspace{1.2em}

\noindent\begin{minipage}{\linewidth}
{\large\bfseries R4-11. Mixed leading and explicit SCS bases\par}
\smallskip
\noindent \textit{Design purpose} --- Test protection against double counting.

\noindent \textit{Expected result} --- Diagnose an incompatible combination of leading and explicit SCS weak bases.

\noindent \textit{Input instruction}\par
\smallskip
{\small\raggedright
\texttt{Calculate the flavor-SU(3) amplitude for the decay of D0 into pi+ and pi-. Use the Hamiltonian sources Hc\char95{}scs, Hc\char95{}scs\char95{}d\char95{}full, Hc\char95{}scs\char95{}s\char95{}full, and Hc\char95{}penguin together.}\par}
\smallskip
\noindent \textit{Run result} --- \textbf{PASS}. Agent terminal status \textbf{rejected}. Stopped at planner. Incompatible operator/CKM analysis bases in charm\_\allowbreak{}SCS; select one registered basis instead of double counting reduced and explicit sources

\noindent \textit{Run time} --- 2m 32.30s.

\end{minipage}\par
\addvspace{1.2em}

\noindent\begin{minipage}{\linewidth}
{\large\bfseries R4-12. Ambiguous charm-sector coverage\par}
\smallskip
\noindent \textit{Design purpose} --- Test clarification when sector labels are insufficient.

\noindent \textit{Expected result} --- Explain why bare c to s and c to d labels leave CF, SCS, and DCS coverage ambiguous.

\noindent \textit{Input instruction}\par
\smallskip
{\small\raggedright
\texttt{Calculate the complete set of flavor-SU(3) amplitudes for D mesons decaying into two pseudoscalar mesons P, covering all charm decay channels in the c -\char62{} s and c -\char62{} d weak sectors.}\par}
\smallskip
\noindent \textit{Run result} --- \textbf{PASS}. Agent terminal status \textbf{rejected}. Stopped at planner. Complete charm scope with bare c -\textgreater{} s / c -\textgreater{} d labels is ambiguous: these labels do not uniquely specify CF, DCS and SCS coverage. Add an explicit hamiltonians: Hc\_\allowbreak{}cf,Hc\_\allowbreak{}dcs directive for CF/DCS only, or hamiltonians: Hc\_\allowbreak{}cf,Hc\_\allowbreak{}dcs,Hc\_\allowbreak{}scs for all three leading registered sectors. No subset was selected.

\noindent \textit{Run time} --- 2.18s.

\end{minipage}\par
\addvspace{1.2em}

\noindent\begin{minipage}{\linewidth}
{\large\bfseries R4-13. Incompatible independent weak-sector parameters\par}
\smallskip
\noindent \textit{Design purpose} --- Test the parameter-sharing contract.

\noindent \textit{Expected result} --- Diagnose the conflict with the shared tensor-key parameter convention.

\noindent \textit{Input instruction}\par
\smallskip
{\small\raggedright
\texttt{Calculate the flavor-SU(3) amplitudes for the B meson family decaying into two pseudoscalar mesons P. Use independent reduced parameters for each weak sector.}\par}
\smallskip
\noindent \textit{Run result} --- \textbf{PASS}. Agent terminal status \textbf{rejected}. Stopped at planner. Parameter contract conflict: parameters are shared by operator tensor key, not duplicated per weak sector. Use distinct registered tensor keys for independent copies.

\noindent \textit{Run time} --- 1.95s.

\end{minipage}\par
\addvspace{1.2em}

\noindent\begin{minipage}{\linewidth}
{\large\bfseries R4-14. Mixed-spin exchange projection\par}
\smallskip
\noindent \textit{Design purpose} --- Test rejection of an unsupported PV exchange group.

\noindent \textit{Expected result} --- Diagnose incompatible exchange of F1 and F2 for a pseudoscalar and a vector.

\noindent \textit{Input instruction}\par
\smallskip
{\small\raggedright
\texttt{Calculate the flavor-SU(3) amplitude for the decay of B- into pi- and rho0. Use the registered Hamiltonian Hbd. Use exchange-symmetric reduced output for the two final mesons, symmetrizing F1 and F2.}\par}
\smallskip
\noindent \textit{Run result} --- \textbf{PASS}. Agent terminal status \textbf{rejected}. Stopped at planner. Planner identified an unsupported or ambiguous task: The original request explicitly asks for exchange-symmetric reduced output symmetrizing F1 and F2, but F1=pi- and F2=rho0 are a mixed-spin pseudoscalar/vector pair. The registered exchange-output interface forbids symmetric groups on mixed-spin slots, and no mixed-spin exchange interface is available.

\noindent \textit{Run time} --- 1m 12.54s.

\end{minipage}\par
\addvspace{1.2em}

\noindent\begin{minipage}{\linewidth}
{\large\bfseries R4-15. Four-body matrix resource ceiling\par}
\smallskip
\noindent \textit{Design purpose} --- Exercise the standard profile on the same input as R2-15.

\noindent \textit{Expected result} --- Accept the 492-row plan and stop on the H15 matrix requirement of 85,611,096 cells against solver.max\_\allowbreak{}matrix\_\allowbreak{}cells of 50,000,000.

\noindent \textit{Input instruction}\par
\smallskip
{\small\raggedright
\texttt{Calculate all flavor-SU(3) amplitudes for the charm decays of B\char95{}cc3 into B8, D\char95{}3bar, and two P8 mesons. Use exchange-symmetric reduced output for the two final pseudoscalar mesons.}\par}
\smallskip
\noindent \textit{Run result} --- \textbf{PASS}. Agent terminal status \textbf{resource\_\allowbreak{}limited}. Stopped at executor. Exact constraint matrix requires 85611096 cells, exceeding limit 50000000.

\noindent \textit{Run time} --- 1m 44.61s.

\end{minipage}\par

\clearpage
\twocolumngrid

\end{document}